\documentclass[reqno]{amsart}
\usepackage{amssymb}
\usepackage{float}
\usepackage{hyperref}

\newtheorem{theorem}{Theorem}[section]
\newtheorem{proposition}[theorem]{Proposition}
\newtheorem{lemma}[theorem]{Lemma}
\newtheorem{corollary}[theorem]{Corollary}

\theoremstyle{definition}

\theoremstyle{remark}
\newtheorem{remark}{Remark}[section]
\newtheorem*{note}{Note}

\numberwithin{equation}{section}

\newcommand{\tbin}[2]{\genfrac{[}{]}{0pt}{}{#1}{#2}}
\newcommand{\Wo}{W_0}

\begin{document}

\title[On-shell Bethe Ansatz scalar products]
{On-shell Bethe Ansatz scalar products in open quantum particle models and hyperoctahedral Hall--Littlewood polynomials}

\author{Jan Felipe  van Diejen}

\address{
Instituto de Matem\'aticas, Universidad de Talca,
Casilla 747, Talca, Chile}

\email{diejen@utalca.cl}


\thanks{This work was supported in part by the Agencia Nacional de Investigaci\'on y Desarrollo (ANID), through
FONDECYT Grant \# 1250427.}

\date{November 2026}

\begin{abstract}
Evaluated on the Bethe roots of an open $q$-boson model with integrable boundary interactions at both ends of a finite lattice, Macdonald's hyperoctahedral Hall--Littlewood polynomials constitute a basis of Bethe-Ansatz eigenfunctions for this model and---by conjugation of partitions---for an open $q$-difference Toda chain. We prove an affine analog of Macdonald's orthogonality relation for the polynomials in question, in which the integral over the torus is replaced by a finite sum over the Bethe roots. This establishes the orthogonality of the eigenbases of both models for all repulsive parameter values and all lattice sizes, together with a Gaudin-type determinantal formula for their quadratic norms. The proof relies on a Poisson summation formula pulled back along the Bethe map, rather than on the algebraic Bethe Ansatz. In a continuum limit, we arrive at the orthogonality and the norm formulas for the Bethe-Ansatz eigenfunctions of open Lieb--Liniger models on a finite interval with boundary conditions of order zero (Dirichlet), one (Robin) or two at the walls, thus confirming several norm formulas conjectured in the literature. For second-order boundary conditions, the eigenfunctions are orthogonal with respect to an inner product carrying masses on the faces of the configuration space. We show that these masses are precisely those for which the boundary value problem defines a nonnegative self-adjoint operator with compact resolvent, and prove that the Bethe-Ansatz eigenfunctions form a complete orthogonal system of eigenvectors for this operator.
\end{abstract}

\maketitle

\section{Introduction}\label{sec1}
In \cite{die:gaudin} an affine analog was established of the standard orthogonality relation for the Hall--Littlewood polynomials, in which the integral over the torus is replaced by a finite sum over the Bethe roots of the discrete Lieb--Liniger/$q$-boson model on the periodic lattice. The corresponding orthogonality weights are given by a Gaudin-type determinantal formula (cf.\ \cite{gau:bethe,kor:calculations}), so that the affine orthogonality relation encodes at once the orthogonality of the Bethe-Ansatz eigenfunctions of the periodic $q$-boson model and their quadratic norms.

The aim of the present work is to adapt the methods of \cite{die:gaudin} to an open discrete Lieb--Liniger/$q$-boson model on a finite lattice---endowed with two-parameter tunable boundary interactions at each
end---that has been diagonalized previously in \cite{die-ems-zur:completeness}. Here the Bethe-Ansatz eigenfunctions are given by Macdonald's hyperoctahedral Hall--Littlewood polynomials associated with the root system $BC_n$ \cite[\S 10]{mac:orthogonal}, evaluated at Bethe roots that are the minima of a corresponding family of strictly convex Yang--Yang-type Morse functions
(cf.\ \cite{yan-yan:thermodynamics}). To this end we establish an affine analog of Macdonald's orthogonality relation for the hyperoctahedral Hall--Littlewood polynomials
(see Theorem \ref{affine-HL-orthogonality:thm} below): the orthogonality weights are given by Macdonald's weight function divided by the determinant of the Hessian of the Morse function evaluated at the Bethe roots, while the dual weights differ from Macdonald's only by a factor that depends on the two boundary parameters at the affine wall of the lattice through their product. This proves the orthogonality of the Bethe-Ansatz eigenbasis of \cite{die-ems-zur:completeness} (which was conjectured there and established in \cite{die-ems:orthogonality} when at each side one of the boundary parameters vanishes, and more generally in
 \cite{die:harmonic} for lattices that are sufficiently large compared with the number of particles), and it additionally provides the quadratic norms of the eigenfunctions in the form of a Gaudin-type determinantal formula.

For the open $XXX$ and $XXZ$ spin chains with diagonal boundary fields, determinantal formulas of Gaudin--Korepin type for the norms of the Bethe states were obtained by means of the algebraic Bethe Ansatz \cite{tsu:determinant,wan:scalar,kit-koz-mai-nic-sla-ter:correlation-I} (cf.\ also \cite{kor:calculations,kor:quantum,skl:boundary,sla:algebraic} for the origins and versatility of the methods in question). The present work, on the other hand, does not employ the algebraic Bethe Ansatz. Rather, we follow the direct approach of \cite{die:gaudin}: the Poisson summation formula on the torus, pulled back along the Bethe map (i.e.\ the gradient of the Morse function), converts the sum over the Bethe roots into a series of twisted torus integrals of products of hyperoctahedral Hall--Littlewood polynomials. A degree count reveals that only finitely many of these twisted integrals are nonzero; the surviving ones are evaluated by means of Macdonald's standard orthogonality relation in fewer variables, and the total of these contributions is collected in product form with the aid of the $q$-binomial theorem.

By conjugation of partitions, the open $q$-boson model of \cite{die-ems-zur:completeness} is equivalent to the open relativistic (or $q$-difference) Toda chain on the finite integer lattice from \cite{die:spectral}, which is diagonalized by the same Bethe-Ansatz eigenfunctions. Our results thus establish the orthogonality and the norm formulas for the Bethe-Ansatz eigenbasis of the latter model as well.

In a continuum limit, we arrive at the orthogonality and the norm formulas for the Bethe-Ansatz eigenfunctions of an open Lieb--Liniger model on a finite interval, with two-parameter boundary conditions of second order at each wall (see Theorem \ref{open-Lieb-Liniger-orthogonality:thm}). When the second-order normal derivative is eliminated by means of the eigenvalue equation, these boundary conditions can be rewritten as first-order conditions that depend on the energy. For a single particle, this amounts to a Robin condition with an energy-dependent coupling parameter, i.e.\ a zero-range potential with a one-dimensional internal structure \cite{pav:model,kur:zero-range} or, equivalently, an energy-dependent pointlike interaction in the sense of \cite{gra:regularization}; such point interactions fall outside the four-parameter family of standard self-adjoint point interactions \cite{alb-ges-hoe-hol:solvable,alb-fei-kur:point} (see Section \ref{n1:sec}).  The $n$-particle eigenfunctions turn out to be orthogonal with respect to an inner product that carries masses on the faces of the configuration space. We show that---in the corresponding Hilbert space---the boundary value problem defines a nonnegative self-adjoint operator with compact resolvent. The Bethe-Ansatz wave functions evaluated at the Bethe roots are eigenvectors of this operator (Theorem \ref{selfadjoint:thm}) that constitute an orthogonal basis for the Hilbert space in question (Theorem \ref{completeness:thm}). Moreover, the masses on the faces are precisely those that make the boundary value problem self-adjoint. Through parameter degeneration---by sending one or both of the coupling parameters at a wall to infinity---the boundary condition at that wall becomes a Robin condition or a Dirichlet condition, respectively. In the case of Dirichlet conditions at both walls, one recovers Gaudin's Bose gas on a finite interval with reflecting barriers from the pioneering paper \cite{gau:boundary}. In particular, our results confirm---in the repulsive parameter regime---the norm formulas conjectured in \cite{per-dup:reunion,baa-fis:metrology} for Dirichlet conditions at both walls, in \cite{per-dup:reunion} for Robin conditions at both walls, and in \cite{den-kra-led-thi:delta-bose} for a Robin condition at one wall and a Dirichlet condition at the other. Notice that in the case of Robin boundary conditions with equal parameters on both sides,
the norm formula in question covers a special case of the Gaudin-type norm conjecture in Eq.~(11) of \cite{ems:completeness} corresponding to the root system of type $C_n$
(cf.\ \cite[Section~4.3]{bus-die-maz:norm} and \cite[Section~13]{die-ems:orthogonality}).

The paper is organized as follows. Section \ref{sec2} presents the affine orthogonality relation for the hyperoctahedral Hall--Littlewood polynomials (Theorem \ref{affine-HL-orthogonality:thm}), together with its consequences concerning the on-shell scalar products for the open $q$-boson model and the open relativistic Toda chain, and Section \ref{sec3} contains its proof. In Section \ref{sec4} we formulate the orthogonality relation and the norm formula for the open Lieb--Liniger models with boundary fields (Theorem \ref{open-Lieb-Liniger-orthogonality:thm}), which are derived in Section \ref{sec5} from the affine orthogonality relation by means of a continuum limit. Finally, Section \ref{sec6} establishes the self-adjointness of the underlying boundary value problem (Theorem \ref{selfadjoint:thm})
and the completeness of the eigenfunctions (Theorem \ref{completeness:thm}).

\section{Affine orthogonality relation for hyperoctahedral Hall--Littlewood polynomials}\label{sec2}

\begin{note}
Throughout, $\mathbb{N}$ and $ \mathbb{N}_0$ denote the \emph{positive} integers and the \emph{nonnegative} integers, respectively; empty products are equal to $1$ and empty sums are equal to $0$. Following Macdonald \cite{mac:symmetric}, the Hall--Littlewood parameter is denoted by $t$; here it plays the role of deformation parameter regulating the $q$-boson interaction between the particles (so our $t$ is the parameter $q$ of the $q$-boson model while $q$ itself survives here in names of the model and of standard basic hypergeometric identities).
The two additional parameters of the hyperoctahedral Hall--Littlewood polynomials---denoted here by $t_0$ and $t_1$---regulate the boundary field at the origin, whereas the corresponding  tilded parameters $\tilde t_0, \tilde t_1$ govern the boundary field at the affine wall
and enter only through the Bethe equations and the normalization of the eigenfunctions.
\end{note}

\subsection{Hyperoctahedral Hall--Littlewood polynomials}
Let $n,m\in\mathbb{N}$. We denote by $\Lambda^{(n)}$ the set of partitions $\lambda=(\lambda_1,\lambda_2,\ldots )$ of length $\ell(\lambda)\leq n$, which we identify with dominant vectors $(\lambda_1,\ldots ,\lambda_n)\in\mathbb{Z}^n$ (i.e.\ $\lambda_1\geq\cdots\geq\lambda_n\geq 0$), and
\begin{equation}
\Lambda^{(n,m)}:=\{\lambda\in\Lambda^{(n)}\mid \lambda_1\leq m\}
\end{equation}
denotes the partitions in the $n\times m$ box. The multiplicities of the parts are counted as $\mathrm{m}_i(\lambda):=|\{1\leq j\leq n\mid \lambda_j=i\}|$, $i\in\mathbb{N}_0$ (so $\mathrm{m}_0(\lambda)=n-\ell(\lambda)$). We write $[k]:=\frac{1-t^k}{1-t}$ and $[k]!:=[1][2]\cdots[k]$ for the $t$-integers and $t$-factorials, and
\begin{equation}
(x;t)_k:=\prod_{0\leq l<k}(1-xt^l)\qquad (k\in\mathbb{N}_0)
\end{equation}
for the $t$-shifted factorials.

The hyperoctahedral group of signed permutations $\Wo\cong S_n\ltimes\{1,-1\}^n$ (of order $2^nn!$) acts on $z=(z_1,\ldots ,z_n)\in(\mathbb{C}^*)^n$ by permuting and inverting the coordinates: for $w=(\sigma,\epsilon)\in \Wo$ we write $(wz)_j:=z_{\sigma(j)}^{\epsilon_j}$ ($1\leq j\leq n$), where $\sigma=\bigl(\begin{smallmatrix}1&2&\cdots&n\\ \sigma(1)&\sigma(2)&\cdots&\sigma(n)\end{smallmatrix}\bigr)\in S_n$ and $\epsilon=(\epsilon_1,\ldots,\epsilon_n)\in\{1,-1\}^n$. Given parameters
\begin{equation}\label{parameters}
-1<t,t_0,t_1<1,
\end{equation}
we define the hyperoctahedral Hall--Littlewood polynomial $R_\lambda$ as the $\Wo$-invariant Laurent polynomial
\begin{subequations}
\begin{equation}\label{BCHL}
R_\lambda(z)=R_\lambda(z;t;t_0,t_1):=\sum_{w\in \Wo}C(wz;t;t_0,t_1)\,(wz)^\lambda\qquad (\lambda\in\Lambda^{(n)}),
\end{equation}
where $z^\lambda:=z_1^{\lambda_1}\cdots z_n^{\lambda_n}$ and
\begin{multline}\label{C}
C(z)=C(z;t;t_0,t_1):=\prod_{1\leq j\leq n}\frac{(1-t_0z_j^{-1})(1-t_1z_j^{-1})}{1-z_j^{-2}}\\
\times\prod_{1\leq j<k\leq n}\frac{(1-tz_j^{-1}z_k)(1-tz_j^{-1}z_k^{-1})}{(1-z_j^{-1}z_k)(1-z_j^{-1}z_k^{-1})} .
\end{multline}
\end{subequations}
The $\Wo$-invariance implies in particular that
\begin{equation}\label{inversion}
R_\lambda(z^{-1})=R_\lambda(z)\qquad (z^{-1}:=(z_1^{-1},\ldots ,z_n^{-1})).
\end{equation}
The standard orthogonality relation for these polynomials reads  \cite[\S 10]{mac:orthogonal}:
\begin{subequations}
\begin{equation}\label{BC-orthogonality}
\forall\lambda,\kappa\in\Lambda^{(n)}:\qquad \frac{1}{(2\pi)^n\, 2^nn!}\int_{[0,2\pi]^n}R_\lambda (e^{\mathrm{i}\xi} )\,
R_\kappa (e^{-\mathrm{i}\xi} )\,\Delta (e^{\mathrm{i}\xi} )\,\mathrm{d}\xi=\frac{\delta_{\lambda,\kappa}}{\hat{\Delta}_\lambda} ,
\end{equation}
where $e^{\mathrm{i}\xi} := \bigl( e^{\mathrm{i}\xi_1},\ldots ,e^{\mathrm{i}\xi_n}\bigr)$, $\mathrm{d}\xi:=\mathrm{d}\xi_1\cdots\mathrm{d}\xi_n$,
\begin{equation}\label{wfs}
 \Delta(z):=\frac{1}{C(z)C(z^{-1})}\quad\text{and}\quad \hat{\Delta}_\lambda :=  \frac{1}{ (t_0t_1;t)_{\mathrm{m}_0(\lambda)}\prod_{i\in\mathbb{N}_0} [\mathrm{m}_i(\lambda)]!} .
\end{equation}
\end{subequations}

Since the parameters are real, $\overline{R_\lambda(e^{\mathrm{i}\xi})}=R_\lambda(e^{-\mathrm{i}\xi})=R_\lambda(e^{\mathrm{i}\xi})$ for $\xi\in\mathbb{R}^n$ by \eqref{inversion}, so the polynomials $R_\lambda(e^{\mathrm{i}\xi})$ are real-valued on $\mathbb{R}^n$, and $\Delta(e^{\mathrm{i}\xi})=|C(e^{\mathrm{i}\xi})|^{-2}\geq 0$ with equality iff $\xi_j\pm \xi_k\in 2\pi\mathbb{Z}$ for some $j\neq k$ or $2\xi_j\in 2\pi\mathbb{Z}$ for some $j$.

\begin{remark}\label{normalization:rem}
Up to normalization the polynomial $R_\lambda$ \eqref{BCHL} is Macdonald's spherical function associated with the root system $BC_n$, cf.\ \cite[\S 10]{mac:orthogonal}. Macdonald normalizes the polynomials to be monic (the coefficient of $z^\lambda$ is $1$), whereas $R_\lambda$ has leading coefficient $1/\hat\Delta_\lambda$ (cf.\ \eqref{wfs} and \cite[Remark 3.4]{die-ems-zur:completeness}). This leading coefficient
$1/\hat\Delta_\lambda=(t_0t_1;t)_{\mathrm{m}_0(\lambda)}\prod_{i\in\mathbb{N}_0}[\mathrm{m}_i(\lambda)]!$ is the three-parameter Poincar\'e series $\sum_{w\in\Wo,\,w\lambda=\lambda}t_w$ of the stabilizer of $\lambda$ in $\Wo$, with respect to the multiplicative length function $t_w:=t^{\ell_1(w)}(-t_0t_1)^{\ell_2(w)}$, where $\ell_1(w)$ and $\ell_2(w)$ count the simple reflections $z_j\leftrightarrow z_{j+1}$ ($1\leq j<n$) and the simple reflection $z_n\leftrightarrow z_n^{-1}$, respectively, in a reduced expression for $w$.
\end{remark}

\subsection{Morse function, Hessian, and critical points}
From now on we fix five parameters in the repulsive regime
\begin{equation}\label{parameters-all}
-1<t,t_0,t_1,\tilde t_0,\tilde t_1<1 .
\end{equation}
The hyperoctahedral Hall--Littlewood polynomials below are always taken with the parameters $(t;t_0,t_1)$, i.e.\ $R_\lambda(z):=R_\lambda(z;t;t_0,t_1)$, $C(z):=C(z;t;t_0,t_1)$, $\Delta(z):=1/(C(z)C(z^{-1}))$ and $\hat\Delta_\lambda:=1/\bigl((t_0t_1;t)_{\mathrm{m}_0(\lambda)}\prod_{i\in\mathbb{N}_0}[\mathrm{m}_i(\lambda)]!\bigr)$.

For $-1<a<1$ let
\begin{subequations}
\begin{equation}\label{v}
v_a(\theta):=\int_0^\theta \frac{1-a^2}{1+a^2-2a\cos\vartheta}\, \mathrm{d}\vartheta ,
\end{equation}
which is an odd, increasing function of $\theta\in\mathbb{R}$ satisfying $v_a(\theta+2\pi)=v_a(\theta)+2\pi$ and
\begin{equation}\label{exp-v}
e^{\mathrm{i}v_a(\theta)}=\frac{e^{\mathrm{i}\theta}-a}{1-ae^{\mathrm{i}\theta}}=e^{\mathrm{i}\theta}\,\frac{1-ae^{-\mathrm{i}\theta}}{1-ae^{\mathrm{i}\theta}} .
\end{equation}
\end{subequations}
For any $\mu\in\Lambda^{(n,m)}$, the Morse function $V_\mu:\mathbb{R}^n\to\mathbb{R}$ of \cite[Eq.~(3.5)]{die-ems-zur:completeness} is given by
\begin{subequations}
\begin{multline}\label{Morse}
V_\mu (\xi):=\sum_{1\le j<k\le n}\Bigl(\int_0^{\xi_j+\xi_k}v_t (\theta)\,\mathrm{d}\theta+\int_0^{\xi_j-\xi_k}v_t (\theta)\,\mathrm{d}\theta\Bigr)\\
+\sum_{1\le j\le n}\Bigl(m\xi_j^2-2\pi(\rho_j+\mu_j)\xi_j+\int_0^{\xi_j} v_\partial(\theta)\,\mathrm{d}\theta\Bigr),
\end{multline}
where
\begin{equation}\label{vpartial-rho}
v_\partial(\theta):=\sum_{b\in\{t_0,t_1,\tilde t_0,\tilde t_1\}}v_b(\theta)\qquad\text{and}\qquad \rho_j:=n+1-j .
\end{equation}
\end{subequations}
Its critical equations read
\begin{equation}\label{crit}
2m\xi_j+v_\partial(\xi_j)+\sum_{\substack{1\leq k\leq n\\ k\neq j}}\bigl(v_t(\xi_j+\xi_k)+v_t(\xi_j-\xi_k)\bigr)=2\pi(\rho_j+\mu_j)\qquad (1\leq j\leq n),
\end{equation}
and the matrix elements $H_{jk}(\xi):=\frac{\partial^2V_\mu(\xi)}{\partial\xi_j\partial\xi_k}$ of the Hessian $H=H(\xi)$ are given by
\begin{subequations}
\begin{multline}\label{Hess}
H_{jk}(\xi)=\Bigl(2m+v_\partial'(\xi_j)+\sum_{\substack{1\leq l\leq n\\ l\neq j}}\bigl(v'_t(\xi_j+\xi_l)+v'_t(\xi_j-\xi_l)\bigr)\Bigr)\delta_{jk}\\
+(1-\delta_{jk})\bigl( v'_t(\xi_j+\xi_k)-v'_t(\xi_j-\xi_k)\bigr) ,
\end{multline}
with
\begin{equation}\label{vprime}
  v_a'(\vartheta)=\frac{1-a^2}{1+a^2-2a\cos\vartheta}>0 .
\end{equation}
\end{subequations}
In terms of the standard basis $e_1,\ldots ,e_n$ of $\mathbb{R}^n$, the Hessian decomposes as
\begin{multline}\label{Hess-decomp}
H=\mathrm{diag}\Bigl(2m+v_\partial'(\xi_1),\ldots ,2m+v_\partial'(\xi_n)\Bigr)\\
+\sum_{j<k}\Bigl(v_t'(\xi_j+\xi_k)(e_j+e_k)(e_j+e_k)^T+v_t'(\xi_j-\xi_k)(e_j-e_k)(e_j-e_k)^T\Bigr),
\end{multline}
so $H(\xi)\geq 2m\,\mathrm{Id}$ is positive definite, and $V_\mu$ is strictly convex. Since $\int_0^\theta v_a(\vartheta)\mathrm{d}\vartheta\geq 0$, one has $V_\mu(\xi)\geq m\langle\xi,\xi\rangle-2\pi\langle\rho+\mu,\xi\rangle$, so $V_\mu$ is also radially unbounded.

\begin{proposition}[{\cite[Remark 3.5]{die-ems-zur:completeness}}]\label{nodes:prp}
The function $V_\mu (\xi)$ \eqref{Morse} is a smooth, strictly convex and radially unbounded Morse function on $\mathbb{R}^n$; hence the critical equations \eqref{crit} have a unique solution $\xi=\xi_\mu$, given by the global minimizer of $V_\mu$.
\end{proposition}

Upon exponentiation with the aid of \eqref{exp-v} and converting back to $z=e^{\mathrm{i}\xi}$, the critical equations \eqref{crit} become the Bethe equations of the open $q$-boson system (cf.\ \cite[Eq.~(9.6)]{die-ems-zur:completeness}):
\begin{equation}\label{bethe-eqs}
z_j^{2m}\prod_{b\in\{t_0,t_1,\tilde t_0,\tilde t_1\}}\frac{z_j-b}{1-bz_j}\prod_{\substack{1\leq k\leq n\\ k\neq j}}\frac{(z_jz_k-t)(z_j-tz_k)}{(1-tz_jz_k)(z_k-tz_j)}=1\qquad(1\leq j\leq n) .
\end{equation}

\begin{remark}\label{nodes-bounds:rem}
As shown in \cite[Remark 3.5]{die-ems-zur:completeness}, it follows from the critical equations \eqref{crit} that
\begin{equation*}
\frac{\pi(\rho_j+\mu_j)}{m+\kappa_-}\leq \xi_{\mu,j}\leq \frac{\pi(\rho_j+\mu_j)}{m+\kappa_+}\quad (1\leq j\leq n)
\end{equation*}
and (upon subtracting the $k$th equation from the $j$th equation)
\begin{equation*}
\frac{\pi(\rho_j-\rho_k+\mu_j-\mu_k)}{m+\kappa_-}\leq \xi_{\mu,j}-\xi_{\mu,k}\leq \frac{\pi(\rho_j-\rho_k+\mu_j-\mu_k)}{m+\kappa_+}\quad (1\leq j<k\leq n),
\end{equation*}
where
\begin{equation*}
\kappa_\pm:=\frac{(n-1)(1-t^2)}{(1\pm|t|)^2}+\frac12\sum_{b\in\{t_0,t_1,\tilde t_0,\tilde t_1\}}\frac{1-b^2}{(1\pm|b|)^2} .
\end{equation*}
Here one uses that $v_a$ is odd and that $\frac{1-a^2}{(1+|a|)^2}\leq v_a'(\vartheta)\leq\frac{1-a^2}{(1-|a|)^2}$ \eqref{vprime}. Since moreover $v_a(\theta+2\pi)=v_a(\theta)+2\pi$, the critical equations also imply that $\xi_{\mu,1}<\pi$. Hence, for any $\mu\in\Lambda^{(n,m)}$ the critical point $\xi_\mu$ lies in $2\pi\mathcal{A}$, where
\begin{equation}\label{alcove}
\mathcal{A}:=\{x\in\mathbb{R}^n\mid \tfrac12>x_1>x_2>\cdots>x_n>0\}
\end{equation}
denotes the open hyperoctahedral Weyl alcove.
\end{remark}

\subsection{Affine orthogonality relation}
From now on the nodes
 $\xi_\mu$, $\mu\in\Lambda^{(n,m)}$, refer to the unique global minima of $V_\mu$ \eqref{Morse} in Proposition \ref{nodes:prp}, and $H(\xi)$ refers
to the positive definite Hessian \eqref{Hess}, \eqref{vprime}.

\begin{theorem}[Affine Orthogonality Relation]\label{affine-HL-orthogonality:thm}
Hyperoctahedral Hall--Littlewood polynomials $R_\lambda (z)=R_\lambda(z;t;t_0,t_1)$ \eqref{BCHL}, \eqref{C} satisfy the following orthogonality relation
\begin{subequations}
\begin{equation}\label{orthogonality-affine}
\forall \lambda,\kappa\in \Lambda^{(n,m)}:  \qquad \sum_{\nu\in\Lambda^{(n,m)}} R_\lambda( e^{\mathrm{i} \xi_\nu})   R_\kappa( e^{-\mathrm{i} \xi_\nu}) \Delta^{\mathrm{aff}} (\xi_\nu) =\frac{\delta_{\lambda,\kappa}}{\hat{\Delta}^{\mathrm{aff}}_\lambda}  ,
\end{equation}
with
\begin{equation}\label{wf-affine}
 \Delta^{\mathrm{aff}} (\xi )  :=\frac{\Delta(e^{\mathrm{i}\xi})}{\det H(\xi)}
\end{equation}
and
\begin{equation}\label{dual-wf-affine}
\hat{\Delta}^{\mathrm{aff}}_\lambda :=  \frac{1}{ (t_0t_1;t)_{\mathrm{m}_0(\lambda)}\,(\tilde t_0\tilde t_1;t)_{\mathrm{m}_m(\lambda)}\prod_{0\leq i\leq m} [\mathrm{m}_i(\lambda)]!}
=\frac{\hat\Delta_\lambda}{(\tilde t_0\tilde t_1;t)_{\mathrm{m}_m(\lambda)}} .
\end{equation}
\end{subequations}
\end{theorem}

Notice that $\hat{\Delta}^{\mathrm{aff}}_\lambda=\hat{\Delta}_\lambda$ \eqref{wfs} for all $\lambda\in\Lambda^{(n,m)}$ with $\lambda_1<m$, and that the boundary parameters $\tilde t_0,\tilde t_1$ at the affine wall enter the dual weights only through their product $\tilde t_0\tilde t_1$ (whereas the nodes $\xi_\nu$ and the Hessian depend on $\tilde t_0$ and $\tilde t_1$ separately). In analogy with Remark \ref{normalization:rem}, $1/\hat\Delta^{\mathrm{aff}}_\lambda$ is the Poincar\'e series of the stabilizer of $\lambda$ in the affine Weyl group of type $C_n^{(1)}$, with the weight $-\tilde t_0\tilde t_1$ attached to the affine simple reflection (cf.\ \cite[Eqs.~(C.3), (C.4)]{die-ems-zur:completeness}).

Since $\Delta(e^{\mathrm{i}\xi})\geq 0$ and $\det H(\xi)>0$, one has $\Delta^{\mathrm{aff}}(\xi_\nu)\geq 0$, while $\hat{\Delta}^{\mathrm{aff}}_\lambda>0$ by \eqref{parameters-all}. As the functions involved are real-valued, Theorem \ref{affine-HL-orthogonality:thm} thus states that the rows of the real $|\Lambda^{(n,m)}|\times|\Lambda^{(n,m)}|$ matrix
$\bigl[\, R_\lambda(e^{\mathrm{i}\xi_\nu})\sqrt{\Delta^{\mathrm{aff}}(\xi_\nu)\,\hat{\Delta}^{\mathrm{aff}}_\lambda}\ \bigr]_{\lambda,\nu}$ are orthonormal. The matrix is therefore orthogonal, so its columns are orthonormal as well. In particular, no column vanishes, whence $\Delta^{\mathrm{aff}}(\xi_\nu)>0$, and the nodes $\xi_\nu$, $\nu\in\Lambda^{(n,m)}$, are pairwise distinct.

\begin{corollary}[Dual Affine Orthogonality Relation]\label{dual-affine-HL-orthogonality:cor}
The hyperoctahedral Hall--Littlewood polynomials $R_\lambda (z)=R_\lambda(z;t;t_0,t_1)$ \eqref{BCHL}, \eqref{C} satisfy the following dual orthogonality relation
\begin{equation} \label{dual-orthogonality-affine}
\begin{split}
\forall \mu,\nu\in \Lambda^{(n,m)}:\qquad \sum_{\lambda\in\Lambda^{(n,m)}} R_\lambda( e^{\mathrm{i} \xi_\mu})   R_\lambda( e^{-\mathrm{i} \xi_\nu}) \hat{\Delta}^{\mathrm{aff}}_\lambda
&=\frac{\delta_{\mu,\nu}}{\Delta^{\mathrm{aff}} (\xi_\mu)}  \\
& =\delta_{\mu,\nu}\,\frac{\det H(\xi_\mu)}{\Delta(e^{\mathrm{i}\xi_\mu})} .
\end{split}
\end{equation}
\end{corollary}

\begin{remark}\label{t=0:rem}
If all parameters $t,t_0,t_1,\tilde t_0,\tilde t_1$ vanish, then $R_\lambda(e^{\mathrm{i}\xi})$ reduces---by Weyl's character formula---to the irreducible character
\begin{equation*}
\mathrm{sp}_\lambda(\xi)=\frac{\det\bigl[\sin\bigl((\rho_k+\lambda_k)\xi_j\bigr)\bigr]_{1\leq j,k\leq n}}{\det\bigl[\sin(\rho_k\xi_j)\bigr]_{1\leq j,k\leq n}}
\end{equation*}
of the compact symplectic group $Sp(n)$ with highest weight $\lambda$ (cf.\ \cite[Remark 2.1]{die:harmonic}), $\hat\Delta^{\mathrm{aff}}_\lambda=\hat\Delta_\lambda=1$, and $\Delta(e^{\mathrm{i}\xi})$ becomes the density of the Haar measure of $Sp(n)$ on the torus:
\begin{equation*}
\Delta(e^{\mathrm{i}\xi})=\prod_{1\leq j\leq n}|1-e^{2\mathrm{i}\xi_j}|^2\prod_{1\leq j<k\leq n}|1-e^{\mathrm{i}(\xi_j+\xi_k)}|^2|1-e^{\mathrm{i}(\xi_j-\xi_k)}|^2 .
\end{equation*}
Moreover, since $v_0(\theta)=\theta$, the critical equations \eqref{crit} become linear, $2(m+n+1)\xi_j=2\pi(\rho_j+\mu_j)$, so the nodes are the equidistant points $\xi_\mu=\frac{\pi(\rho+\mu)}{m+n+1}$ and $\det H=\bigl(2(m+n+1)\bigr)^n$. In this situation Theorem \ref{affine-HL-orthogonality:thm} reduces to the well-known orthogonality relation
\begin{equation*}
\forall\lambda,\kappa\in\Lambda^{(n,m)}:\qquad \frac{1}{2^n(m+n+1)^n}\sum_{\nu\in\Lambda^{(n,m)}}\mathrm{sp}_\lambda(\xi_\nu)\,\mathrm{sp}_\kappa(\xi_\nu)\,\Delta(e^{\mathrm{i}\xi_\nu})=\delta_{\lambda,\kappa}
\end{equation*}
(with $\xi_\nu=\frac{\pi(\rho+\nu)}{m+n+1}$)
for the symplectic characters at the elements of finite order, which amounts to the unitarity of the Kac--Peterson $S$-matrix for $C_n^{(1)}$ at level $m$ \cite[Theorem 13.8 and (13.8.6)]{kac:infinite-dimensional} (cf.\ also \cite{moo:cubature}). Similarly, in the limit $\tilde t_0\to -1$ (with $t=t_0=t_1=\tilde t_1=0$) one has $v_\partial(\theta)=3\theta$ for $0<\theta<\pi$, so the nodes become $\xi_\nu=\frac{2\pi(\rho+\nu)}{2m+2n+1}$ and $\det H=(2m+2n+1)^n$; the above orthogonality relation then holds with $2(m+n+1)$ replaced by $2m+2n+1$, which amounts to the unitarity of the Kac--Peterson $S$-matrix for $A_{2n}^{(2)}$ at level $2m$ \cite[Theorem 13.8 and (13.8.6)]{kac:infinite-dimensional}. For $t=0$ with nonvanishing boundary parameters, on the other hand, the critical equations \eqref{crit} remain nonlinear and the nodes are no longer equidistant. In the latter case the orthogonality relation in Theorem \ref{affine-HL-orthogonality:thm} boils down to the one in \cite[Remark 3.2]{die-ems:discrete}.
\end{remark}

\begin{remark}\label{DEZ:rem}
The functions $\psi_\mu(\lambda):=R_\lambda(e^{\mathrm{i}\xi_\mu})$, $\lambda\in\Lambda^{(n,m)}$, constitute the Bethe-Ansatz eigenbasis of the open $q$-boson Hamiltonian in \cite[Theorem 3.1]{die-ems-zur:completeness}, and the weights of the inner product $(\cdot,\cdot)_{n,m}$ of the corresponding $n$-particle Hilbert space are given by $\hat\Delta^{\mathrm{aff}}_\lambda$ \cite[Eq.~(2.3b)]{die-ems-zur:completeness} (where $t$ is denoted by $q$ and $(t_0,t_1,\tilde t_0,\tilde t_1)$ by $(a_-,\hat a_-,a_+,\hat a_+)$). Corollary \ref{dual-affine-HL-orthogonality:cor} thus states that this eigenbasis is orthogonal, with quadratic norms given by a Gaudin-type determinantal formula:
\begin{equation}\label{DEZ-norm}
(\psi_\mu,\psi_\nu)_{n,m}=\delta_{\mu,\nu}\,\frac{\det H(\xi_\mu)}{\Delta(e^{\mathrm{i}\xi_\mu})}\qquad(\mu,\nu\in\Lambda^{(n,m)}) .
\end{equation}
In particular, the $\psi_\mu$ are linearly independent, so the completeness of the Bethe Ansatz in \cite[Theorem 3.1]{die-ems-zur:completeness}, established there for nonvanishing parameters, persists throughout the domain \eqref{parameters-all}.

In \cite[Theorem 2.2]{die:harmonic} the orthogonality relation \eqref{orthogonality-affine} was established for levels $m\geq 2n$, with orthogonality weights given only implicitly as the reciprocals of the quadratic norms $\hat\delta_\nu:=\sum_{\lambda\in\Lambda^{(n,m)}}R_\lambda(e^{\mathrm{i}\xi_\nu})^2\,\hat\Delta^{\mathrm{aff}}_\lambda$, and it was conjectured that the relation persists for all $m\geq 1$ \cite[Section 5.7]{die:harmonic}. Theorem \ref{affine-HL-orthogonality:thm} confirms this conjecture and evaluates these norms explicitly:
\begin{equation*}
\hat\delta_\nu=\frac{\det H(\xi_\nu)}{\Delta(e^{\mathrm{i}\xi_\nu})}\qquad (\nu\in\Lambda^{(n,m)},\ m\geq 1).
\end{equation*}
Consequently, the cubature rule for the Haar measure of $Sp(n)$ and the Verlinde formula for the associated deformation of the fusion ring of type $C_n^{(1)}$ in \cite[Sections 3.1 and 3.2]{die:harmonic} hold for all levels $m\geq 1$, with Christoffel weights $1/\hat\delta_\nu=\Delta^{\mathrm{aff}}(\xi_\nu)$. Earlier special cases of the orthogonality relation \eqref{DEZ-norm}
are covered, for $t_1=\tilde t_1=0$ and $\mu\neq\nu$, by \cite[Section 11.4]{die-ems:orthogonality},
and for $t=0$ by \cite{die-ems:discrete} (cf.\ Remark \ref{t=0:rem} above).
\end{remark}

\begin{remark}\label{Toda:rem}
By conjugation of partitions, the open $q$-boson system is equivalent to the open $q$-difference Toda chain of \cite{die:spectral}, whose Bethe-Ansatz eigenfunctions are $\psi_{\xi_\kappa}(\lambda)=R_{\lambda'}(e^{\mathrm{i}\xi_\kappa})$, $\lambda\in\Lambda^{(m,n)}$, with $\lambda'\in\Lambda^{(n,m)}$ the conjugate of $\lambda$, and whose Hilbert space $\ell^2(\Lambda^{(m,n)},\Delta)$ carries the weights $\Delta_\lambda=[n]!\,\hat\Delta^{\mathrm{aff}}_{\lambda'}$ \cite[Eq.~(4.9)]{die:spectral} (in \cite{die:spectral} the roles of $m$ and $n$ are interchanged, $t$ is denoted by $q$, and $(t_0,t_1,\tilde t_0,\tilde t_1)$ by $(p_+,q_+,p_-,q_-)$). The dual orthogonality relation \eqref{dual-orthogonality-affine} therefore becomes
\begin{equation*}
\langle\psi_{\xi_\kappa},\psi_{\xi_\mu}\rangle=\sum_{\lambda\in\Lambda^{(m,n)}}\psi_{\xi_\kappa}(\lambda)\psi_{\xi_\mu}(\lambda)\Delta_\lambda=\delta_{\kappa,\mu}\,[n]!\,\frac{\det H(\xi_\kappa)}{\Delta(e^{\mathrm{i}\xi_\kappa})}\qquad (\kappa,\mu\in\Lambda^{(n,m)}),
\end{equation*}
which---apart from supplying the pertinent norm formulas---confirms the orthogonality anticipated in \cite[Remark 4.5]{die:spectral} for all parameters in the domain \eqref{parameters-all} and all lattice sizes, and extends the completeness of the eigenbasis in \cite[Theorem 4.3]{die:spectral} to this domain.
\end{remark}

\section{Proof of Theorem \ref{affine-HL-orthogonality:thm}}\label{sec3}
Throughout this section $\langle\cdot ,\cdot\rangle$ denotes the standard inner product on $\mathbb{R}^n$, $|x|:=x_1+\cdots +x_n$ for $x\in\mathbb{R}^n$, and $\Wo$ acts linearly on $\mathbb{R}^n$ by signed permutations of the coordinates, $(wx)_j:=\epsilon_j x_{\sigma (j)}$, compatibly with the action on $(\mathbb{C}^*)^n$ from Section \ref{sec2} (so $w(e^{\mathrm{i}\xi})=e^{\mathrm{i}w\xi}$). We call $x\in\mathbb{R}^n$ \emph{dominant} if $x_1\geq x_2\geq\cdots \geq x_n\geq 0$; every $\Wo$-orbit in $\mathbb{R}^n$ contains exactly one dominant vector.

\subsection{Preliminaries}\label{prelim:sec}
For a Laurent series $F(z)=\sum_{\beta\in\mathbb{Z}^n}F_\beta z^\beta$ that converges absolutely on the unit torus $\mathbb{T}:=\{z\in\mathbb{C}^n \mid |z_1|=\cdots =|z_n|=1\}$,
we define its \emph{mean} as the constant term
\begin{equation}\label{CT}
\Bigl\langle F(z) \Bigr\rangle :=F_0=\frac{1}{(2\pi)^n}\int_{[0,2\pi]^n}F(e^{\mathrm{i}\xi})\,\mathrm{d}\xi .
\end{equation}
For $|t|,|t_0|,|t_1|,|\tilde t_0|,|\tilde t_1|<1$ the rational functions $1/C(z^{\pm1})$ (and hence $\Delta(z)$), $R_\lambda(z^{\pm 1})$, and the twisting factors $A_\alpha(z)$ \eqref{Ep} below are regular within a neighborhood of $\mathbb{T}$, so polynomial expressions in these building blocks are identified with their absolutely convergent Laurent expansions. In this notation, the standard orthogonality relation \eqref{BC-orthogonality}, \eqref{wfs} reads:

\begin{lemma}[Standard Orthogonality Relation]\label{Mac-T:lem}
For $\lambda,\kappa\in\Lambda^{(n)}$:
\begin{equation}
\frac{1}{2^nn!} \Bigl\langle R_\lambda(z)\,R_\kappa(z^{-1})\,\Delta(z) \Bigr\rangle = \frac{\delta_{\lambda,\kappa}}{\hat{\Delta}_\lambda}.
\end{equation}
\end{lemma}

We will also need two classical facts concerning the type $A$ Hall--Littlewood polynomials in $r$ variables: with
\begin{subequations}\label{A-weight}
\begin{gather}
C^A(z):=\prod_{1\le j<k\le r}\frac{1-t z_j^{-1}z_k}{1-z_j^{-1}z_k}\quad\text{and}\nonumber\\
\Delta^A(z):=\frac{1}{C^A(z)C^A(z^{-1})}=\prod_{1\leq j\neq k\leq r}\frac{1-z_j^{-1}z_k}{1-tz_j^{-1}z_k},
\end{gather}
\end{subequations}
one has
\begin{equation}\label{A-facts}
\sum_{\sigma\in S_r}C^A(z_{\sigma(1)},\ldots ,z_{\sigma(r)})=[r]!\qquad\text{and}\qquad \Bigl\langle \Delta^A(z)\Bigr\rangle=\frac{r!}{[r]!} .
\end{equation}
The first identity is \cite[Chapter III, Eq.~(1.4)]{mac:symmetric}. The second identity is the $\lambda=\kappa=\emptyset$ specialization
of the orthogonality relation
\begin{equation*}
\frac{1}{r!}\langle R^A_\lambda(z)R^A_\kappa(z^{-1})\Delta^A(z)\rangle=\delta_{\lambda,\kappa}\prod_{i\in\mathbb{N}_0}[\mathrm{m}_i(\lambda)]!
\end{equation*}
for the type $A$ counterparts $R^A_\lambda(z):=\sum_{\sigma\in S_r}C^A(\sigma z)(\sigma z)^\lambda$ of \eqref{BCHL} (cf., e.g., \cite[Theorem 2]{ven:vanishing}),
where $R^A_\emptyset=[r]!$ by the first identity.

\subsection{Poisson summation along the Bethe map}
Let $\Phi:\mathbb{R}^n\to\mathbb{R}^n$ be given by
\begin{equation}\label{Phi}
\Phi(\xi)_j:=\frac{1}{2\pi}\Bigl(2m\xi_j+v_\partial(\xi_j)+\sum_{\substack{1\leq k\leq n\\ k\neq j}}\bigl(v_t(\xi_j+\xi_k)+v_t(\xi_j-\xi_k)\bigr)\Bigr)\qquad (1\leq j\leq n),
\end{equation}
with $\rho=(n,n-1,\ldots ,1)$ as in \eqref{vpartial-rho}. The critical equations \eqref{crit} read $\Phi(\xi)=\rho+\mu$, i.e.
\begin{equation}\label{node}
\xi_\mu=\Phi^{-1}(\rho+\mu)\qquad(\mu\in\Lambda^{(n,m)}),
\end{equation}
where $\Phi^{-1}$ makes sense by part (i) of the lemma below. Throughout we put
\begin{equation}\label{L}
\boxed{L:=2(m+n+1)}
\end{equation}
and we call $x\in\mathbb{Z}^n$ \emph{$L$-regular} if $x_j\not\equiv \pm x_k\pmod L$ for all $j\neq k$ and $2x_j\not\equiv 0\pmod L$ for all $j$.

The following lemma shows that the Bethe map $\Phi$ is a diffeomorphism of $\mathbb{R}^n$ intertwining the action of the affine hyperoctahedral group $\Wo\ltimes\mathbb{Z}^n$ at level $2\pi$ on its domain, $\xi\mapsto w\xi+2\pi\alpha$, with the action at level $L$ on its range, $x\mapsto wx+L\alpha$ ($w\in\Wo$, $\alpha\in\mathbb{Z}^n$). The preimages of the lattice points $x\in\mathbb{Z}^n$ that fail to be $L$-regular lie on the zero locus of $\Delta(e^{\mathrm{i}\xi})$, whereas the preimages of the $L$-regular lattice points lie in the orbits of the Bethe roots $\xi_\nu$, $\nu\in\Lambda^{(n,m)}$.

\begin{lemma}[Bethe Map]\label{Phi:lem}
The map $\Phi$ \eqref{Phi} enjoys the following properties.
\begin{enumerate}
\item[(i)] $\Phi$ is a diffeomorphism of $\mathbb{R}^n$, with Jacobian $\det D\Phi(\xi)=\det H(\xi)/(2\pi)^n$.
\item[(ii)] $\Phi(w\xi)=w\Phi(\xi)$ for $w\in \Wo$, and $\Phi(\xi+2\pi \alpha)=\Phi(\xi)+L\alpha$ for $\alpha\in\mathbb{Z}^n$.
\item[(iii)] For $x\in\mathbb{Z}^n$, one has $\Delta(e^{\mathrm{i}\xi})=0$ at $\xi=\Phi^{-1}(x)$ iff $x$ is not $L$-regular.
\item[(iv)] For every $L$-regular $x\in\mathbb{Z}^n$ there is a unique pair $(w,\nu)\in \Wo\times\Lambda^{(n,m)}$ with $x\in w(\rho+\nu)+L\mathbb{Z}^n$, and thus $\Phi^{-1}(x)\in w\xi_\nu+2\pi \mathbb{Z}^n$.
\end{enumerate}
\end{lemma}
\begin{proof}
(i) $2\pi\Phi$ is the gradient of the function $U(\xi):=V_\mu(\xi)+2\pi\langle\rho+\mu,\xi\rangle$ (which does not depend on $\mu$), whose Hessian is $H$ \eqref{Hess}, \eqref{Hess-decomp}. For any $b\in\mathbb{R}^n$, the function $U(\xi)-2\pi\langle b,\xi\rangle$ is strictly convex (its Hessian being $H\geq 2m\,\mathrm{Id}$) and radially unbounded (as $U(\xi)\geq m\langle\xi,\xi\rangle$), so it has exactly one critical point. Hence $\Phi(\xi)=b$ has exactly one solution for every $b$, and $\Phi$ is a diffeomorphism by the inverse function theorem, with $D\Phi=\frac{1}{2\pi}H$.

(ii) Since $v_t$ is odd, the expression $v_t(\xi_j+\xi_k)+v_t(\xi_j-\xi_k)$ is odd in $\xi_j$ and even in $\xi_k$; together with the oddness of $v_\partial$ this gives $\Phi(w\xi)=w\Phi(\xi)$ for the sign changes, while the invariance under permutations is immediate from \eqref{Phi}. For the quasi-periodicity one uses $v_a(\theta+2\pi k)=v_a(\theta)+2\pi k$, $k\in\mathbb{Z}$, which shows that for $\alpha\in\mathbb{Z}^n$ the $j$th component of $\Phi(\xi+2\pi\alpha)-\Phi(\xi)$ equals
\begin{equation*}
2m\alpha_j+4\alpha_j+\sum_{\substack{1\leq k\leq n\\ k\neq j}}\bigl((\alpha_j+\alpha_k)+(\alpha_j-\alpha_k)\bigr)=2\bigl(m+2+(n-1)\bigr)\alpha_j= L\alpha_j.
\end{equation*}

(iii) As observed below \eqref{wfs}, Macdonald's weight function $\Delta(e^{\mathrm{i}\xi})$ vanishes iff $\xi_j-\xi_k\in2\pi\mathbb{Z}$ or $\xi_j+\xi_k\in 2\pi\mathbb{Z}$ for some $j\neq k$, or $2\xi_j\in2\pi\mathbb{Z}$ for some $j$. Let $\xi:=\Phi^{-1}(x)$. 
If $x$ is not $L$-regular, then at least one of the following alternatives holds: a)  $x_j-x_k=Lr$ (for some $1\leq j\neq k\leq n$ and $r\in\mathbb{Z}$),  b)  $x_j+x_k=Lr$ (for some $1\leq j\neq k\leq n$ and $r\in\mathbb{Z}$), or c) $2x_j=Lr$ (for some $1\leq j\leq n$ and $r\in\mathbb{Z}$).
In case a),  let $\tau\in \Wo$ be the transposition of the $j$th and $k$th coordinates and $\alpha:=r(e_j-e_k)$. Then $\tau x+L\alpha=x$, so by (ii) $\Phi(\tau\xi+2\pi\alpha)=\tau x+L\alpha=x=\Phi(\xi)$, whence $\tau\xi+2\pi\alpha=\xi$, i.e.\ $\xi_j-\xi_k=2\pi r$ so  $\Delta(e^{\mathrm{i}\xi})$ vanishes. 
The cases b) and c)  are handled in a similar way, with $\tau$ the signed permutation $x_j\mapsto -x_k$, $x_k\mapsto -x_j$ and $\alpha=r(e_j+e_k)$ in the former case, and $\tau$ the sign change $x_j\mapsto -x_j$ and $\alpha=re_j$ in the latter case.  One obtains $\xi_j+\xi_k=2\pi r$ or  $2\xi_j=2\pi r$, respectively, so again  $\Delta(e^{\mathrm{i}\xi})$ vanishes in both cases. 
Conversely, if $\Delta(e^{\mathrm{i}\xi})=0$ then $\tau\xi+2\pi\alpha=\xi$ for one of the three types of pairs $(\tau,\alpha)$ just described, and applying $\Phi$ yields $\tau x+L\alpha=x$ by (ii), i.e.\ $x_j-x_k=Lr$, $x_j+x_k=Lr$, or $2x_j=Lr$, respectively. In each case $x$ thus fails to be $L$-regular.

(iv) Let $x$ be $L$-regular and let $r_j\in(-L/2,L/2]$ be the residue of $x_j$ modulo $L$. By $L$-regularity, $r_j\notin\{0,L/2\}$ and $|r_1|,\ldots ,|r_n|$ are pairwise distinct elements of $\{1,\ldots ,L/2-1\}=\{1,\ldots ,m+n\}$. Hence there is a unique $w\in\Wo$ such that $y:=w^{-1}(r_1,\ldots ,r_n)$ satisfies $m+n\geq y_1>y_2>\cdots >y_n\geq 1$, i.e.\
 $\nu:=y-\rho \in\Lambda^{(n,m)}$ (because $\nu_1\leq m$). By construction,  $x\in w(\rho+\nu)+L\mathbb{Z}^n$ and $(w,\nu)\in \Wo\times\Lambda^{(n,m)}$, which confirms the asserted existence. As for uniqueness: if also $x\in \tilde w(\rho+\tilde\nu)+L\mathbb{Z}^n$ with $(\tilde w,\tilde\nu)\in\Wo\times\Lambda^{(n,m)}$, then $\tilde w(\rho+\tilde\nu)=(r_1,\ldots,r_n)$, since the entries of both vectors lie in $(-L/2,L/2)$. Hence $\tilde w^{-1}(r_1,\ldots,r_n)=\rho+\tilde\nu$ is strictly decreasing with positive entries, so $\tilde w=w$ and $\tilde\nu=\nu$ by the uniqueness of $w$ above.
 The last assertion follows now from \eqref{node} and (ii).
\end{proof}

By pulling back the Poisson summation formula on the torus $\mathbb{R}^n/L\mathbb{Z}^n$ along the Bethe map $\Phi$,
the next proposition rewrites the affine inner product of Theorem \ref{affine-HL-orthogonality:thm} as an absolutely convergent sum of twisted Macdonald inner products.

\begin{proposition}[Poisson Summation Expansion]\label{poisson:prp}
For $\lambda,\kappa\in\Lambda^{(n,m)}$:
\begin{subequations}
\begin{equation}\label{poisson}
\begin{split}
&\sum_{\nu\in\Lambda^{(n,m)}} R_\lambda( e^{\mathrm{i} \xi_\nu})   R_\kappa( e^{-\mathrm{i} \xi_\nu}) \Delta^{\mathrm{aff}} (\xi_\nu)\\
&\qquad=\frac{1}{2^nn!}\sum_{\alpha\in \mathbb{Z}^n}\Bigl\langle R_\lambda(z)\,R_\kappa(z^{-1})\,\Delta(z)\,E_\alpha(z)\Bigr\rangle ,
\end{split}
\end{equation}
where $E_\alpha(z):=z^{-L\alpha}A_\alpha(z)$ with
\begin{multline}\label{Ep}
 A_\alpha(z):=\prod_{1\leq j\leq n}\ \prod_{b\in\{t_0,t_1,\tilde t_0,\tilde t_1\}}\Bigl(\frac{1-bz_j}{1-bz_j^{-1}}\Bigr)^{\alpha_j}\\
 \times\prod_{1\leq j<k\leq n}\Bigl(\frac{1-tz_jz_k^{-1}}{1-tz_j^{-1}z_k}\Bigr)^{\alpha_j-\alpha_k}\Bigl(\frac{1-tz_jz_k}{1-tz_j^{-1}z_k^{-1}}\Bigr)^{\alpha_j+\alpha_k} .
\end{multline}
The sum on the right-hand side is absolutely convergent, and for $\xi\in\mathbb{R}^n$ and $w\in \Wo$ one has
\begin{equation}\label{Ep-Bethe}
E_\alpha(e^{\mathrm{i}\xi})=e^{-2\pi\mathrm{i}\langle \alpha,\Phi(\xi)\rangle}\quad \text{and}\quad
E_{w \alpha}(e^{\mathrm{i}\xi})=E_\alpha(e^{\mathrm{i}w^{-1}\xi}).
\end{equation}
\end{subequations}
\end{proposition}

\begin{proof}
Let $g(\xi):=R_\lambda(e^{\mathrm{i}\xi})R_\kappa(e^{-\mathrm{i}\xi})\Delta(e^{\mathrm{i}\xi})$ and $h:=(g/\det D\Phi)\circ\Phi^{-1}$. By Lemma \ref{Phi:lem} (i), (ii), $g$ is invariant under the action of $\Wo\ltimes 2\pi\mathbb{Z}^n$ and $h$ is invariant under the action of $\Wo\ltimes L\mathbb{Z}^n$ (indeed $D\Phi(w\xi+2\pi\alpha)=P_wD\Phi(\xi)P_w^{-1}$ with $P_w$ the signed permutation matrix of $w$, so $\det D\Phi$ is invariant). Thus $h$ descends to a smooth function on the torus $\mathbb{R}^n/L\mathbb{Z}^n$, with absolutely convergent Fourier series
\begin{equation*}
h(x)=\sum_{\zeta\in L^{-1}\mathbb{Z}^n}\hat h_\zeta\,e^{2\pi\mathrm{i}\langle\zeta,x\rangle},\qquad
\hat h_\zeta:=\frac{1}{L^n}\int_{\mathbb{R}^n/L\mathbb{Z}^n}h(x)\,e^{-2\pi\mathrm{i}\langle\zeta,x\rangle}\,\mathrm{d}x .
\end{equation*}
Summing over $x\in\mathbb{Z}^n/L\mathbb{Z}^n$ and using that $\sum_{x\in\mathbb{Z}^n/L\mathbb{Z}^n}e^{2\pi\mathrm{i}\langle\zeta,x\rangle}$ equals $L^n$ if $\zeta\in\mathbb{Z}^n$ and vanishes otherwise (by the Schur orthogonality of the characters of the finite abelian group $\mathbb{Z}^n/L\mathbb{Z}^n$), we arrive at the Poisson summation formula
\begin{align*}
\sum_{x\in\mathbb{Z}^n/L\mathbb{Z}^n}h(x)&=\sum_{\alpha\in\mathbb{Z}^n}\int_{\mathbb{R}^n/L\mathbb{Z}^n}h(x)e^{-2\pi\mathrm{i}\langle \alpha,x\rangle}\mathrm{d}x
\stackrel{(*)}{=}\sum_{\alpha\in\mathbb{Z}^n}\int_{\mathbb{R}^n/2\pi \mathbb{Z}^n}g(\xi)E_\alpha(e^{\mathrm{i}\xi})\,\mathrm{d}\xi\\
&=(2\pi)^n\sum_{\alpha\in\mathbb{Z}^n} \Bigl\langle R_\lambda(z)\,R_\kappa(z^{-1})\,\Delta(z)\,E_\alpha(z)\Bigr\rangle ,
\end{align*}
where $(*)$ follows by substituting $x=\Phi(\xi)$ (so that $\mathrm{d}x=\det D\Phi\,\mathrm{d}\xi$) and invoking the first identity in \eqref{Ep-Bethe}, while the last step is \eqref{CT}.
On the other hand, by Lemma \ref{Phi:lem} (iii), (iv): the classes of the $x$ that fail to be $L$-regular contribute zero to the sum on the left (as $g$ vanishes at $\Phi^{-1}(x)$), while the classes of the $L$-regular $x$ are in bijection with the pairs $(w,\nu)\in \Wo\times\Lambda^{(n,m)}$ such that $\Phi^{-1}(x)\in w\xi_\nu+2\pi\mathbb{Z}^n$. The $\Wo$-invariance of $g$ and of $\det D\Phi$ thus gives
\begin{align*}
&\sum_{x\in\mathbb{Z}^n/L\mathbb{Z}^n}h(x)=2^nn!\sum_{\nu\in\Lambda^{(n,m)}}\frac{g(\xi_\nu)}{\det D\Phi(\xi_\nu)}=2^nn!\,(2\pi)^n\sum_{\nu\in\Lambda^{(n,m)}}\frac{g(\xi_\nu)}{\det H(\xi_\nu)}\\
&\stackrel{\eqref{wf-affine}}{=}2^nn!\,(2\pi)^n
\sum_{\nu\in\Lambda^{(n,m)}} R_\lambda(e^{\mathrm{i}\xi_\nu})R_\kappa(e^{-\mathrm{i}\xi_\nu})  \Delta^{\mathrm{aff}} (\xi_\nu ).
\end{align*}
Comparison of both evaluations of $\sum_{x\in\mathbb{Z}^n/L\mathbb{Z}^n}h(x)$ yields \eqref{poisson}.

Finally, to verify the first identity in \eqref{Ep-Bethe}, we use the oddness of $v_t$ to write
\begin{align*}
&2\pi\langle \alpha,\Phi(\xi)\rangle=2m\langle \alpha,\xi\rangle\\
&+\sum_{1\leq j\leq n}\alpha_jv_\partial(\xi_j)+\sum_{1\leq j<k\leq n}\Bigl((\alpha_j+\alpha_k)v_t(\xi_j+\xi_k)+(\alpha_j-\alpha_k)v_t(\xi_j-\xi_k)\Bigr) .
\end{align*}
By \eqref{exp-v}, $e^{-\mathrm{i}cv_a(\theta)}=e^{-\mathrm{i}c\theta}\bigl(\frac{1-ae^{\mathrm{i}\theta}}{1-ae^{-\mathrm{i}\theta}}\bigr)^c$ for $c\in\mathbb{Z}$. Hence, at $z=e^{\mathrm{i}\xi}$, $e^{-2\pi\mathrm{i}\langle\alpha,\Phi(\xi)\rangle}$ equals $A_\alpha(z)$ times the monomial
\begin{align*}
z^{-2m\alpha} & \prod_{1\leq j\leq n} z_j^{-4\alpha_j}\prod_{1\leq j<k\leq n}(z_jz_k)^{-(\alpha_j+\alpha_k)}(z_jz_k^{-1})^{-(\alpha_j-\alpha_k)} \\
=&\prod_{1\leq j\leq n} z_j^{-(2m+4+2(n-1))\alpha_j}=z^{-L\alpha}, 
\end{align*}
which proves $E_\alpha(e^{\mathrm{i}\xi})=e^{-2\pi\mathrm{i}\langle\alpha,\Phi(\xi)\rangle}$. The covariance $E_{w\alpha}(e^{\mathrm{i}\xi})=E_\alpha(e^{\mathrm{i}w^{-1}\xi})$ then follows from Lemma \ref{Phi:lem} (ii), since $\langle w\alpha,\Phi(\xi)\rangle=\langle\alpha,w^{-1}\Phi(\xi)\rangle=\langle\alpha,\Phi(w^{-1}\xi)\rangle$.
\end{proof}

\subsection{Graded Laurent series}\label{graded:sec}
By Lemma \ref{Mac-T:lem}, the term with $\alpha=0$ on the right-hand side of \eqref{poisson} equals $\delta_{\lambda,\kappa}/\hat{\Delta}_\lambda$. To evaluate the remaining terms we grade, for a given $\alpha\in\mathbb{Z}^n$, the terms of a Laurent series $F(z)=\sum_{\beta\in\mathbb{Z}^n} F_\beta z^\beta$ by the degree $\deg_\alpha z^\beta:=\langle\beta,\alpha\rangle$, and we write
\begin{equation*}
F(z)_{\alpha;d}:=\sum_{\substack{\beta\in\mathbb{Z}^n\\ \langle\beta,\alpha\rangle=d}}F_\beta z^\beta
\end{equation*}
for the component of degree $d\in\mathbb{Z}$ and
\begin{equation*}
\deg_\alpha F(z):=\sup\{\langle\beta,\alpha\rangle\mid F_\beta\neq 0\}\in\mathbb{Z}\cup\{\pm\infty\}. 
\end{equation*}
If $F$ and $G$ are Laurent series converging absolutely on a neighborhood of $\mathbb{T}$ (cf.\ Section \ref{prelim:sec}) with $\deg_\alpha F\leq d_F$ and $\deg_\alpha G\leq d_G$ for some $d_F,d_G\in\mathbb{Z}$, then $\deg_\alpha(FG)\leq d_F+d_G$ and $(FG)_{\alpha;d_F+d_G}=F_{\alpha;d_F}G_{\alpha;d_G}$. 

Since the monomial $z^{L\alpha}$ has degree $L\langle\alpha,\alpha\rangle$, one has (cf.\ \eqref{CT}, \eqref{Ep})
\begin{equation}\label{top-mean}
\Bigl\langle R_\lambda(z)R_\kappa(z^{-1})\Delta(z)E_\alpha(z)\Bigr\rangle=F_{L\alpha}=\Bigl\langle F(z)_{\alpha;L\langle \alpha,\alpha\rangle}\,z^{-L\alpha}\Bigr\rangle ,
\end{equation}
with $F(z):=R_\lambda(z)R_\kappa(z^{-1})\Delta(z)A_\alpha(z)$,
which vanishes if $\deg_\alpha F(z)<L\langle\alpha,\alpha\rangle$.
By the covariance in \eqref{Ep-Bethe} and the $\Wo$-invariance of $R_\lambda(z)R_\kappa(z^{-1})\Delta(z)$ and of the mean, the terms of \eqref{poisson} are constant along $\Wo$-orbits, so it suffices to consider dominant $\alpha$.
A special role will be played by the fundamental weights (of type $C_n$)
\begin{equation}\label{pa}
\omega_r:=(\underbrace{1,\ldots ,1}_{r},\underbrace{0,\ldots ,0}_{n-r})\qquad (1\leq r\leq n),
\end{equation}
to which we associate the index sets  $I_+:=\{1,\ldots ,r\}$ and $I_0:=\{r+1,\ldots ,n\}$. For $I\subset\{1,\ldots ,n\}$ and a vector $v=(v_1,\ldots ,v_n)$ we write $v_I:=(v_j)_{j\in I}$ (in increasing order of $j$); this convention is used throughout. For $c\in\mathbb{Z}$ we moreover write $(z_I)^c:=\prod_{j\in I}z_j^c$. Moreover, $R_\mu(z_{I_0})$ and $\Delta_{I_0}(z_{I_0})$ denote the hyperoctahedral Hall--Littlewood polynomial \eqref{BCHL}, \eqref{C} (with parameters $t;t_0,t_1$) and the weight function \eqref{wfs} in the $n-r$ variables $z_j$, $j\in I_0$ (where $\mu$ is a partition of length at most $n-r$), while $\Delta^A_{I_+}(z_{I_+})$ denotes the type $A$ weight function \eqref{A-weight} in the $r$ variables $z_j$, $j\in I_+$. If $r=n$, then $I_0=\emptyset$ and the corresponding factors are to be read as $1$.

The following two lemmas bound the degrees of the factors constituting the twisted Macdonald inner products for $\alpha$ dominant, and compute the pertinent leading components
in case $\alpha$ is a fundamental weight.

\begin{lemma}[Twisted Weight Functions]\label{weight-top:lem}
Let $\alpha\in\mathbb{Z}^n$ be dominant. Then
\begin{subequations}
\begin{equation}\label{weight-deg}
\deg_\alpha\bigl(\Delta(z)A_\alpha(z)\bigr)\leq 2(n+1)\langle \alpha,\alpha\rangle ,
\end{equation}
and for $\alpha=\omega_r$ \eqref{pa} the component of degree $2(n+1)\langle\omega_r,\omega_r\rangle=2(n+1)r$ is given by
\begin{equation}\label{weight-top}
\bigl(\Delta(z)A_{\omega_r}(z)\bigr)_{\omega_r;2(n+1)r}=(-\tilde t_0\tilde t_1)^{r}\,t^{\binom{r}{2}}\,(z_{I_+})^{2(n+1)}\,\Delta^A_{I_+}(z_{I_+})\,\Delta_{I_0}(z_{I_0}) .
\end{equation}
\end{subequations}
\end{lemma}
\begin{proof}
By \eqref{wfs}, \eqref{C} and \eqref{Ep}:
\begin{equation*}
\Delta(z)A_\alpha(z)=\prod_{1\leq j\leq n}\psi_j(z)\prod_{1\leq j<k\leq n}\phi^-_{jk}(z)\phi^+_{jk}(z)
\end{equation*}
 with
\begin{align*}
\psi_j(z)&:=(1-z_j^2)(1-z_j^{-2})\prod_{b\in\{t_0,t_1\}}\frac{(1-bz_j)^{\alpha_j-1}}{(1-bz_j^{-1})^{\alpha_j+1}}\prod_{b\in\{\tilde t_0,\tilde t_1\}}\frac{(1-bz_j)^{\alpha_j}}{(1-bz_j^{-1})^{\alpha_j}},\\
\phi^-_{jk}(z)&:=(1-z_jz_k^{-1})(1-z_j^{-1}z_k)\frac{(1-tz_jz_k^{-1})^{c^-_{jk}-1}}{(1-tz_j^{-1}z_k)^{c^-_{jk}+1}},\qquad c^-_{jk}:=\alpha_j-\alpha_k\geq 0,\\
\phi^+_{jk}(z)&:=(1-z_jz_k)(1-z_j^{-1}z_k^{-1})\frac{(1-tz_jz_k)^{c^+_{jk}-1}}{(1-tz_j^{-1}z_k^{-1})^{c^+_{jk}+1}},\qquad c^+_{jk}:=\alpha_j+\alpha_k\geq 0 .
\end{align*}
If $c^-_{jk}=0$ then all monomials of $\phi^-_{jk}$ have degree $0$, while if $c^-_{jk}\geq 1$ then $\phi^-_{jk}$ is the product of a polynomial of degree $c^-_{jk}$ in $u=z_jz_k^{-1}$ (where $\deg_\alpha u=c^-_{jk}$) with leading coefficient $(-1)^{c^-_{jk}}t^{c^-_{jk}-1}$ and a power series in $u^{-1}$ with constant term $1$. Hence $\deg_\alpha\phi^-_{jk}\leq (c^-_{jk})^2$, with component of degree $(c^-_{jk})^2$ equal to $\phi^-_{jk}$ itself if $c^-_{jk}=0$ and to $(-1)^{c^-_{jk}}t^{c^-_{jk}-1}(z_jz_k^{-1})^{c^-_{jk}}$ if $c^-_{jk}\geq 1$. The same holds for $\phi^+_{jk}$ with $u=z_jz_k$ and $c^-_{jk}\to c^+_{jk}$. Similarly, if $\alpha_j=0$ then all monomials of $\psi_j$ have degree $0$, while if $\alpha_j\geq 1$ then $\psi_j$ is the product of the polynomial $(1-z_j^2)\prod_{b\in\{t_0,t_1\}}(1-bz_j)^{\alpha_j-1}\prod_{b\in\{\tilde t_0,\tilde t_1\}}(1-bz_j)^{\alpha_j}$ of degree $4\alpha_j$ in $z_j$ (where $\deg_\alpha z_j=\alpha_j$), with leading coefficient $-(t_0t_1)^{\alpha_j-1}(\tilde t_0\tilde t_1)^{\alpha_j}$, and a power series in $z_j^{-1}$ with constant term $1$. So $\deg_\alpha\psi_j\leq 4\alpha_j^2$, with component of degree $4\alpha_j^2$ equal to $\psi_j$ if $\alpha_j=0$ and to $-(t_0t_1)^{\alpha_j-1}(\tilde t_0\tilde t_1)^{\alpha_j}z_j^{4\alpha_j}$ if $\alpha_j\geq 1$. Summing the degrees of all factors yields \eqref{weight-deg}:
\begin{equation*}
\sum_j4\alpha_j^2+\sum_{j<k}\bigl((\alpha_j-\alpha_k)^2+(\alpha_j+\alpha_k)^2\bigr)=\bigl(4+2(n-1)\bigr)\langle\alpha,\alpha\rangle=2(n+1)\langle \alpha,\alpha\rangle .
\end{equation*}

For $\alpha=\omega_r$ one has: $\alpha_j=1$ for $j\in I_+$ and $\alpha_j=0$ for $j\in I_0$. Hence, $(c^-_{jk},c^+_{jk})=(0,2)$ for $j<k$ in $I_+$; $(c^-_{jk},c^+_{jk})=(1,1)$ for $j\in I_+$, $k\in I_0$; and $(c^-_{jk},c^+_{jk})=(0,0)$ for $j<k$ in $I_0$. The component of degree $2(n+1)r$ of the product is obtained by multiplying the components just computed:
\begin{multline*}
\prod_{j\in I_+}(-\tilde t_0\tilde t_1z_j^4)\prod_{\substack{j<k\\ j,k\in I_+}}\phi^-_{jk}(z)\,tz_j^2z_k^2\prod_{\substack{j\in I_+\\ k\in I_0}}z_j^2\prod_{j\in I_0}\psi_j(z)\prod_{\substack{j<k\\ j,k\in I_0}}\phi^-_{jk}(z)\phi^+_{jk}(z)\\
\stackrel{(*)}{=}(-\tilde t_0\tilde t_1)^rt^{\binom r2}(z_{I_+})^{4+2(r-1)+2(n-r)}\Delta^A_{I_+}(z_{I_+})\Delta_{I_0}(z_{I_0}),
\end{multline*}
where $(*)$ hinges on the observation that for $\alpha_j=\alpha_k=0$ the factors $\psi_j$ and $\phi^\pm_{jk}$ reproduce the factors of $\Delta_{I_0}$, while $\prod_{\substack{j,k\in I_+\\ j<k}}\phi^-_{jk}=\Delta^A_{I_+}$ when $c^-_{jk}=0$.
\end{proof}

\begin{lemma}[Hyperoctahedral Hall--Littlewood Polynomials]\label{HL-top:lem}
Let $\lambda\in\Lambda^{(n,m)}$, $A:=\mathrm{m}_m(\lambda)$, and let $\tbin{A}{r}:=\frac{[A]!}{[r]!\,[A-r]!}$ ($0\leq r\leq A$) denote the $t$-binomial coefficient.
\begin{subequations}
\begin{enumerate}
\item[(i)] For $\alpha\in\mathbb{Z}^n$ dominant:
\begin{equation}
\deg_\alpha R_\lambda(z)\leq \langle\lambda,\alpha\rangle\leq m|\alpha| .
\end{equation}
\item[(ii)] For $1\leq r\leq n$, one has that
\begin{equation}
\begin{cases}
\deg_{\omega_r} R_\lambda(z)=mr&\text{if}\ r\leq  A,\\
\deg_{\omega_r} R_\lambda(z)<mr&\text{if}\ r>A,
\end{cases}
\end{equation}
and
\begin{equation}\label{HL-top}
R_\lambda(z)_{\omega_r;mr} =c_r(\lambda)\,(z_{I_+})^{m}R_\gamma(z_{I_0}),
\end{equation}
where $\gamma:=(\lambda_{r+1},\ldots ,\lambda_{n})$ (a partition of length $\leq n-r$) and
\begin{equation}\label{cr}
c_r(\lambda):=\tbin{A}{r}[r]! .
\end{equation}
\end{enumerate}
\end{subequations}
\end{lemma}
\begin{proof}
Let $\alpha\in\mathbb{Z}^n$ be dominant and $s>1$, and substitute $z_j\mapsto z_js^{\alpha_j}$ in \eqref{BCHL}, \eqref{C}, where $z$ is fixed on the torus $\mathbb{T}$ with $\Delta(z)\neq 0$. Notice that this guarantees that none of the denominators of $C(wzs^\alpha)$ vanish for $s\geq 1$ for any $w\in\Wo$. Indeed, a factor  of the form $1-u s^{\deg_\alpha u}$ with $u$ a monomial of modulus one can only vanish if $\deg_\alpha u=0$ and $u=1$, a situation that is excluded here by the regularity of $z$. For $w=(\sigma,\epsilon)\in\Wo$ the monomial $(wz)^\lambda=\prod_{1\leq j\leq n} z_{\sigma(j)}^{\epsilon_j\lambda_j}$ gets multiplied through this substitution by $s^{d_w}$ with
\begin{equation}\label{dw}
d_w:=\sum_{1\leq j\leq n}\epsilon_j\lambda_j\alpha_{\sigma(j)}\leq\sum_{1\leq j\leq n}\lambda_j\alpha_{\sigma(j)}\leq \langle\lambda,\alpha\rangle\leq m|\alpha|
\end{equation}
(the second inequality being the rearrangement inequality for the dominant vectors $\lambda$ and $\alpha$). The coefficient $C(wz)$, on the other hand, is a product of factors of the form $\frac{1-tu}{1-u}$ ($u=(wz)_j^{-1}(wz)_k^{\pm 1}$, $j<k$) and $\frac{(1-t_0u)(1-t_1u)}{1-u^2}$ ($u=(wz)_j^{-1}$), where $u$ is a monomial in $z$ which gets multiplied by $s^{\deg_\alpha u}$. As $s\to\infty$, such a factor tends to itself if $\deg_\alpha u=0$, to $1$ if $\deg_\alpha u<0$, and to $t$, respectively $t_0t_1$, if $\deg_\alpha u>0$. Since $R_\lambda(zs^\alpha)=\sum_{d}s^dR_\lambda(z)_{\alpha;d}$ is a Laurent polynomial in $s$ (because $R_\lambda(z)$ is a Laurent polynomial in $z$), the coefficient of its top power $s^D$ is recovered as $\lim_{s\to\infty}s^{-D}R_\lambda(zs^\alpha)$, while for each $w$ the term $s^{d_w-D}C(wzs^\alpha)(wz)^\lambda$ tends to $0$ if $d_w<D$ and to $\lim_{s\to\infty}C(wzs^\alpha)\,(wz)^\lambda$ if $d_w=D$.
The upshot is that
\begin{equation}\label{HL-limit}
\deg_\alpha R_\lambda(z)\leq D:=\max_wd_w \quad\text{and}\quad
R_\lambda(z)_{\alpha;D} = \lim_{s\to\infty} \sum_{\substack{w\in \Wo \\ d_w=D}} (wz)^\lambda C(wz s^{\alpha}) ,
\end{equation}
which combined with \eqref{dw} in particular proves (i).

(ii) For $\alpha=\omega_r$, put $S_+:=\sigma^{-1}(I_+)$ and $S_0:=\sigma^{-1}(I_0)$. Then \eqref{dw} becomes
\begin{equation*}
d_w=\sum_{j\in S_+}\epsilon_j\lambda_j\leq mr, 
\end{equation*}
with equality iff $S_+\subset J_m:=\{1,\ldots ,A\}$ and $\epsilon_j=1$ for all $j\in S_+$, which is possible iff $r\leq A$. This proves that $\deg_{\omega_r}R_\lambda(z)<mr$ for $r>A$, in which case \eqref{HL-top} holds trivially, both sides being zero (as $\tbin{A}{r}=0$ for $r>A$).
For $r\leq A$, on the other hand, we have that $D=mr$, and we compute the limits of $C(wzs^{\omega_r})$ in \eqref{HL-limit} (with $\alpha=\omega_r$). Let us write $y:=wz$ (so $y_j=z_{\sigma(j)}^{\epsilon_j}$ is multiplied by $s$ for $j\in S_+$, whereas $y_j$ is unaffected for $j\in S_0$).  The behaviour of the factors of $C(y)$ then splits up as follows. Firstly, $\frac{1-ty_j^{-1}y_k}{1-y_j^{-1}y_k}$ ($j<k$) tends to itself if $j,k\in S_+$ or $j,k\in S_0$, to $1$ if $j\in S_+$, $k\in S_0$, and to $t$ if $j\in S_0$, $k\in S_+$; secondly, $\frac{1-ty_j^{-1}y_k^{-1}}{1-y_j^{-1}y_k^{-1}}$ tends to itself if $j,k\in S_0$ and to $1$ otherwise; and finally, $\frac{(1-t_0y_j^{-1})(1-t_1y_j^{-1})}{1-y_j^{-2}}$ tends to itself if $j\in S_0$ and to $1$ if $j\in S_+$. Hence
\begin{equation*}
\lim_{s\to\infty}C(wzs^{\omega_r})=t^{\operatorname{inv}(S_+)}\,C^A\bigl((z_{\sigma (j)})_{j\in S_+}\bigr)\,C\bigl((z_{\sigma (j)}^{\epsilon_j})_{j\in S_0}\bigr),
\end{equation*}
with $\operatorname{inv}(S_+):=\#\{j<k\mid j\notin S_+,\, k\in S_+\}$, where $C^A$ is the type $A$ Hall--Littlewood coefficient \eqref{A-weight} in $r$ variables and the last factor is the hyperoctahedral Hall--Littlewood coefficient \eqref{C} in $n-r$ variables. Moreover, $(wz)^\lambda=(z_{I_+})^m\prod_{j\in S_0}z_{\sigma(j)}^{\epsilon_j\lambda_j}$, because $\lambda_j=m$ for $j\in S_+\subset J_m$. By parametrizing the $w$ in the sum \eqref{HL-limit} by the $r$-element subset $S_+\subset J_m$, the bijection $\sigma_+:=\sigma|_{S_+}:S_+\to I_+$, and the signed bijection $w_0:=(\sigma,\epsilon)|_{S_0}:S_0\to I_0$, we arrive at
\begin{multline*}
R_\lambda(z)_{\omega_r;mr}= \\
(z_{I_+})^m\sum_{\substack{S_+\subset J_m\\ |S_+|=r}}t^{\operatorname{inv}(S_+)}\Bigl(\sum_{\sigma_+}C^A\bigl((z_{\sigma(j)})_{j\in S_+}\bigr)\Bigr)
\Bigl(\sum_{w_0}C\bigl((z_{\sigma(j)}^{\epsilon_j})_{j\in S_0}\bigr)\prod_{j\in S_0}z_{\sigma(j)}^{\epsilon_j\lambda_j}\Bigr) .
\end{multline*}
Upon labeling $S_+=\{j_1<\cdots<j_r\}$, the bijections $\sigma_+$ correspond to the permutations of the variables $z_{I_+}$, so the inner sum over $\sigma_+$ equals $[r]!$ by the first identity in \eqref{A-facts}. Similarly, upon labeling $S_0=\{k_1<\cdots<k_{n-r}\}$, the signed bijections $w_0$ correspond to the elements of the hyperoctahedral group acting on $z_{I_0}$, so by \eqref{BCHL} the inner sum over $w_0$ equals $R_\gamma(z_{I_0})$ with
\begin{equation*}
\gamma:=(\lambda_{k_1},\ldots,\lambda_{k_{n-r}})=(m^{A-r},\lambda_{A+1},\ldots ,\lambda_n)=(\lambda_{r+1},\ldots ,\lambda_n)
\end{equation*}
(as $\lambda$ is constant on $J_m$); in particular, neither of these inner sums depends on $S_+$, so the outer sum over $S_+$ factors out. Finally, since $k\in S_+\subset J_m$ forces $j<k\leq A$ in the definition of $\operatorname{inv}(S_+)$, this outer sum is the generating function, by number of inversions, of the $0$-$1$ words $\chi_{S_+}\in\{0,1\}^A$ with $r$ ones given by the characteristic functions of the subsets $S_+$ in $J_m$. Hence, this sum equals $\tbin{A}{r}$ by the special case of MacMahon's theorem for words in two letters, cf.\ \cite[Proposition 1.7.1]{sta:enumerative}. This completes the proof of  \eqref{HL-top}, \eqref{cr}; the resulting polynomial is nonzero (as $R_\gamma\neq 0$ by Lemma \ref{Mac-T:lem}, since $\hat\Delta_\gamma\neq 0$), so $\deg_{\omega_r}R_\lambda(z)=mr$.
\end{proof}

\subsection{Collecting surviving terms}\label{completion:sec}
Let $\lambda,\kappa\in\Lambda^{(n,m)}$, $A:=\mathrm{m}_m(\lambda)$, $A':=\mathrm{m}_m(\kappa)$, and let us adopt the notational conventions established above.
Since the terms  of \eqref{poisson} are constant on $\Wo$-orbits of $\alpha$,
grouping them according to the dominant representatives and evaluating the term with $\alpha=0$ by Lemma \ref{Mac-T:lem} yields:
\begin{multline}\label{orbits}
\sum_{\nu\in\Lambda^{(n,m)}} R_\lambda( e^{\mathrm{i} \xi_\nu})   R_\kappa( e^{-\mathrm{i} \xi_\nu}) \Delta^{\mathrm{aff}} (\xi_\nu)
=\frac{\delta_{\lambda,\kappa}}{\hat{\Delta}_\lambda}\\
+\sum_{\substack{\alpha\in \mathbb{Z}^n\setminus\{0\}\\ \text{dominant}}}\frac{1}{|\{w\in \Wo\mid w \alpha=\alpha\}|}\Bigl\langle R_\lambda(z)\,R_\kappa(z^{-1})\,\Delta(z)\,E_\alpha(z)\Bigr\rangle .
\end{multline}

The following lemma clarifies that on the second line of \eqref{orbits} only the terms stemming from the fundamental weights can be nonzero, and identifies the precise structure of these nonvanishing terms.

\begin{lemma}[Surviving and Vanishing Terms]\label{surviving:lem}
For $\alpha\in\mathbb{Z}^n\setminus\{0\}$ dominant, the mean $\bigl\langle R_\lambda(z)\,R_\kappa(z^{-1})\,\Delta(z)\,E_{\alpha}(z)\bigr\rangle$ equals
\begin{equation*}
(-\tilde t_0\tilde t_1)^rt^{\binom r2}c_r(\lambda)c_r(\kappa)\Bigl\langle R_\gamma(z_{I_0})R_{\gamma'}(z_{I_0}^{-1})\,\Delta^A_{I_+}(z_{I_+})\,\Delta_{I_0}(z_{I_0})\Bigr\rangle
\end{equation*}
if $\alpha=\omega_r$ with $r\leq\min(A,A')$, and it vanishes otherwise. Here $\gamma:=(\lambda_{r+1},\ldots ,\lambda_{n})$, $\gamma':=(\kappa_{r+1},\ldots ,\kappa_{n})$, and $c_r$ is given by \eqref{cr}.
\end{lemma}

\begin{proof}
For $F(z)$ as in \eqref{top-mean}, Lemmas \ref{weight-top:lem} and \ref{HL-top:lem} (i) (applied to $R_\lambda(z)$ and to $R_\kappa(z^{-1})=R_\kappa(z)$, cf.\ \eqref{inversion}) give
\begin{equation*}
\deg_\alpha F(z)\leq 2m|\alpha|+2(n+1)\langle \alpha,\alpha\rangle .
\end{equation*}
Since $L\langle\alpha,\alpha\rangle=2m\langle\alpha,\alpha\rangle+2(n+1)\langle\alpha,\alpha\rangle$, the mean vanishes by \eqref{top-mean} unless $|\alpha|\geq\langle\alpha,\alpha\rangle$, i.e.\ unless $\sum_j\alpha_j(\alpha_j-1)\leq 0$. As $\alpha$ is dominant with nonnegative integer entries, this forces $\alpha_j\in\{0,1\}$ for all $j$, i.e.\ $\alpha=\omega_r$ with $r=|\alpha|$. For $\alpha=\omega_r$ one has $L\langle \omega_r,\omega_r\rangle=Lr=mr+mr+2(n+1)r$, so by the product rule for top-degree components from Section \ref{graded:sec}
\begin{equation*}
F(z)_{\omega_r;Lr}=R_\lambda(z)_{\omega_r;mr}\,R_\kappa(z)_{\omega_r;mr}\,\bigl(\Delta(z)A_{\omega_r}(z)\bigr)_{\omega_r;2(n+1)r} ,
\end{equation*}
which vanishes unless $r\leq\min(A,A')$ by Lemma \ref{HL-top:lem} (ii). In the latter case, \eqref{weight-top} and \eqref{HL-top} reveal that
\begin{multline*}
F(z)_{\omega_r;Lr}=(-\tilde t_0\tilde t_1)^rt^{\binom r2}c_r(\lambda)c_r(\kappa)\\
\times(z_{I_+})^{2m+2(n+1)}R_\gamma(z_{I_0})R_{\gamma'}(z_{I_0})\Delta^A_{I_+}(z_{I_+})\Delta_{I_0}(z_{I_0}),
\end{multline*}
and since $(z_{I_+})^{2m+2(n+1)}=(z_{I_+})^{L}=z^{L\omega_r}$, the asserted formula follows from \eqref{top-mean} (where we have used \eqref{inversion} once more to write $R_{\gamma'}(z_{I_0})=R_{\gamma'}(z_{I_0}^{-1})$).
\end{proof}

The mean on the right-hand side of Lemma \ref{surviving:lem} factorizes over the two blocks of variables $z_{I_+}$ and $z_{I_0}$, cf.\ \eqref{CT}. By the second identity in \eqref{A-facts} and by Lemma \ref{Mac-T:lem} in $n-r$ variables (with $\lambda=\gamma$ and $\kappa=\gamma'$), the block means are given by
\begin{equation*}
\Bigl\langle\Delta^A_{I_+}(z_{I_+})\Bigr\rangle=\frac{r!}{[r]!}\qquad\text{and}\qquad
\Bigl\langle R_\gamma(z_{I_0})R_{\gamma'}(z_{I_0}^{-1})\Delta_{I_0}(z_{I_0})\Bigr\rangle=\frac{2^{n-r}(n-r)!\,\delta_{\gamma,\gamma'}}{\hat{\Delta}_\gamma} ,
\end{equation*}
where the multiplicities in $\hat\Delta_\gamma$ are counted among the $n-r$ parts $\gamma_1,\ldots ,\gamma_{n-r}$, so $\mathrm{m}_m(\gamma)=A-r$ and $\mathrm{m}_i(\gamma)=\mathrm{m}_i(\lambda)$ for $0\leq i<m$ (with the convention that $\gamma=\gamma'=\emptyset$ and $\hat\Delta_\gamma=1$ if $r=n$). Since $|\{w\in\Wo\mid w\omega_r=\omega_r\}|=r!\,2^{n-r}(n-r)!$, the term of \eqref{orbits} labeled by $\omega_r$ is thus evaluated as
\begin{align*}
\frac{(-\tilde t_0\tilde t_1)^rt^{\binom r2}c_r(\lambda)c_r(\kappa)}{[r]!}\,\frac{\delta_{\gamma,\gamma'}}{\hat{\Delta}_\gamma}
&=\frac{\delta_{\lambda,\kappa}}{\hat{\Delta}_\lambda}\,(-\tilde t_0\tilde t_1)^rt^{\binom r2}\tbin{A}{r}^2[r]!\,\frac{[A-r]!}{[A]!}\\
&=\frac{\delta_{\lambda,\kappa}}{\hat{\Delta}_\lambda}\,(-\tilde t_0\tilde t_1)^rt^{\binom r2}\tbin{A}{r} ,
\end{align*}
where we used that $\gamma=\gamma'$ iff $\lambda=\kappa$ (both being equal to $(m^r,\gamma)$ when $r\leq\min(A,A')$), as well as $\hat{\Delta}_\lambda/\hat{\Delta}_\gamma=[A-r]!/[A]!$ \eqref{wfs}. Upon substituting in \eqref{orbits} and invoking the $q$-binomial theorem $\sum_{r=0}^{A}(-x)^rt^{\binom r2}\tbin{A}{r}=(x;t)_A$ \cite[Eq.~(1.87)]{sta:enumerative}, we finally arrive at
\begin{align*}
\sum_{\nu\in\Lambda^{(n,m)}} R_\lambda( e^{\mathrm{i} \xi_\nu})   R_\kappa( e^{-\mathrm{i} \xi_\nu}) \Delta^{\mathrm{aff}} (\xi_\nu)
&=\frac{\delta_{\lambda,\kappa}}{\hat{\Delta}_\lambda}\sum_{r=0}^{A}(-\tilde t_0\tilde t_1)^rt^{\binom r2}\tbin{A}{r}\\
&=\frac{\delta_{\lambda,\kappa}}{\hat{\Delta}_\lambda}\,(\tilde t_0\tilde t_1;t)_{A}\stackrel{ \eqref{dual-wf-affine}}{=}\frac{\delta_{\lambda,\kappa}}{\hat{\Delta}^{\mathrm{aff}}_\lambda} ,
\end{align*}
which completes the proof of Theorem \ref{affine-HL-orthogonality:thm}.\qed

\begin{remark}\label{special:rem}
For $t=0$ the factors $t^{\binom r2}$ kill all terms with $r\geq 2$, and for $\tilde t_0\tilde t_1=0$ only the term $r=0$ survives, in agreement with $(\tilde t_0\tilde t_1;0)_A=1-\tilde t_0\tilde t_1$ (for $A\geq 1$) and $(0;t)_A=1$, respectively. In the latter case $\hat\Delta^{\mathrm{aff}}_\lambda=\hat\Delta_\lambda$: when $\tilde t_0\tilde t_1=0$ the affine wall does not modify the dual orthogonality weights at all, even though the Bethe roots still depend on the (possibly nonvanishing) remaining parameter among $\tilde t_0,\tilde t_1$ through the Morse function \eqref{Morse}.
\end{remark}

\section{Orthogonality relation for open Lieb--Liniger models with boundary fields}\label{sec4}
In this section we formulate the orthogonality relation and the Gaudin-type norm formula for the Bethe-Ansatz eigenfunctions of an open Lieb--Liniger model on a finite interval, with boundary conditions of order zero (Dirichlet), one (Robin) or two at the two walls. Its proof, by means of a continuum limit of the dual affine orthogonality relation in Corollary \ref{dual-affine-HL-orthogonality:cor}, is relegated to Section \ref{sec5}.

\subsection{Bethe-Ansatz solution of the boundary value problem}
The configuration space of the model is the hyperoctahedral Weyl alcove $\mathcal{A}$ \eqref{alcove}, and the Laplacian $\nabla^2=\partial_{x_1}^2+\cdots+\partial_{x_n}^2$ will be endowed with a one-parameter Robin condition at the interior walls $x_j=x_{j+1}$ and with boundary conditions involving up to two parameters at each of the exterior walls $x_n=0$ and $x_1=\tfrac12$. These boundary conditions are encoded by the following data: subsets $S,\tilde S\subset\{0,1\}$, with $p:=|S|$ and $\tilde p:=|\tilde S|$, and coupling parameters
\begin{equation}\label{couplings}
 g>0, \ g_s>0\  (s\in S)\quad \text{and}\quad  \tilde g_s>0\ (s\in \tilde S). 
\end{equation}
The model arises from the hyperoctahedral Hall--Littlewood polynomials of Section \ref{sec2} in the continuum limit $m\to\infty$ (see Section \ref{sec5}), with the parameters of Section \ref{sec2} coupled to the level $m$ via
\begin{equation}\label{scaling5}
t=e^{-\frac{g}{2m}},\qquad t_s=\begin{cases}e^{-g_s/2m}&s\in S\\ 0&s\notin S\end{cases},\qquad \tilde t_s=\begin{cases}e^{-\tilde g_s/2m}&s\in \tilde S\\ 0&s\notin \tilde S\end{cases}
\end{equation}
(a parameter kept at a fixed value in $(-1,1)$ instead of $0$ drops out of the limit, so nothing is lost by this normalization).

We call the spectral parameter $\xi\in\mathbb{R}^n$ \emph{regular} if
\begin{equation*}
\xi\in \mathbb{R}_{\text{reg}}^n:=\{ \xi\in\mathbb{R}^n\mid \xi_j\neq 0\ (1\leq j\leq n),\ \xi_j\pm \xi_k\neq 0\ (1\leq j<k\leq n) \} ,
\end{equation*}
and define for such regular $\xi$ and $x\in\mathbb{R}^n$ the Bethe-Ansatz wave function
\begin{subequations}\label{psi5}
\begin{gather}
\psi(\xi,x):=\sum_{w\in\Wo}C^{(\infty)}(w\xi)\,e^{\mathrm{i}\langle w\xi,x\rangle},\\
C^{(\infty)}(\xi):=\prod_{1\leq j\leq n}c^{(\infty)}_\partial(\xi_j)\prod_{1\leq j<k\leq n}c^{(\infty)}(\xi_j,\xi_k),\\
\intertext{where}
c^{(\infty)}_\partial(\theta):=\mathrm{i}^{p-1}\frac{\prod_{s\in S}(\theta-\mathrm{i}g_s)}{\theta},\\
c^{(\infty)}(\theta_1,\theta_2):=\frac{(\theta_1+\theta_2-\mathrm{i}g)(\theta_1-\theta_2-\mathrm{i}g)}{(\theta_1+\theta_2)(\theta_1-\theta_2)} .
\end{gather}
\end{subequations}
Because of the symmetries $c^{(\infty)}_\partial(-\theta)=\overline{c^{(\infty)}_\partial(\theta)}$ and $c^{(\infty)}(-\theta_1,-\theta_2)=\overline{c^{(\infty)}(\theta_1,\theta_2)}$ for real $\theta,\theta_1,\theta_2$, our Bethe-Ansatz wave function $\psi(\xi,x)$ is a real function of $(\xi,x)\in\mathbb{R}^n_{\text{reg}}\times\mathbb{R}^n$.
We say that the spectral parameter $\xi\in\mathbb{R}_{\text{reg}}^n$ satisfies the \emph{algebraic Bethe equations} if for $1\leq j\leq n$:
\begin{multline}\label{bethe5-alg}
e^{\mathrm{i}\xi_j}\,c^{(\infty)}_\partial(\xi_j)\,\tilde c^{(\infty)}_\partial(\xi_j)\prod_{\substack{1\leq k\leq n\\ k\neq j}}c^{(\infty)}(\xi_j,\xi_k)\\
=c^{(\infty)}_\partial(-\xi_j)\,\tilde c^{(\infty)}_\partial(-\xi_j)\prod_{\substack{1\leq k\leq n\\ k\neq j}}c^{(\infty)}(-\xi_j,\xi_k),
\end{multline}
where $\tilde c^{(\infty)}_\partial(\theta):=\mathrm{i}^{\tilde p-1}\prod_{s\in \tilde S}(\theta-\mathrm{i}\tilde g_s)/\theta$.

\begin{proposition}[Boundary Value Problem]\label{bc5:prp}
For $\xi\in\mathbb{R}_{\text{reg}}^n$ the Bethe-Ansatz wave function $\psi:=\psi(\xi,x)$ is a smooth function of $x\in\mathbb{R}^n$ that solves the following boundary value problem
on $\mathcal{A}$:
\begin{subequations}
\begin{enumerate}
\item[(i)] $-\nabla^2\psi=\langle \xi,\xi\rangle\psi$,
\item[(ii)] with Robin conditions at the interior walls:
\begin{equation*}
(\partial_{x_j}-\partial_{x_{j+1}}-g)\,\psi\big|_{x_j-x_{j+1}=0}=0\qquad(1\leq j<n),
\end{equation*}
\item[(iii)] and with a boundary condition of order $p$ at the wall $x_n=0$:
\begin{equation}\label{bc5}
\prod_{s\in S}(\partial_{x_n}-g_s)\,\psi\Big|_{x_n=0}=0 ,
\end{equation}
i.e.\ $\psi|_{x_n=0}=0$ if $p=0$, $(\partial_{x_n}-g_s)\psi|_{x_n=0}=0$ if $S=\{s\}\subset\{ 0,1\}$ (so $p=1$), and $\bigl(\partial_{x_n}^2-(g_0+g_1)\partial_{x_n}+g_0g_1\bigr)\psi|_{x_n=0}=0$ if $p=2$.
\item[(iv)] Moreover if $\xi\in\mathbb{R}^n_{\text{reg}}$ satisfies the algebraic Bethe equations \eqref{bethe5-alg}, then $\psi$ also satisfies the following boundary condition of order $\tilde{p}$ at the wall $x_1=\tfrac12$:
\begin{equation}\label{bc5-affine}
\prod_{s\in \tilde S}(\partial_{x_1}+\tilde g_s)\,\psi\Big|_{x_1=1/2}=0 ,
\end{equation}
i.e.\ $\psi|_{x_1=1/2}=0$ if $\tilde p=0$, $(\partial_{x_1}+\tilde g_s)\psi|_{x_1=1/2}=0$ if $\tilde S=\{s\}\subset \{ 0,1\}$ (so $\tilde{p}=1$), and $\bigl(\partial_{x_1}^2+(\tilde g_0+\tilde g_1)\partial_{x_1}+\tilde g_0\tilde g_1\bigr)\psi|_{x_1=1/2}=0$ if $\tilde p=2$.
\end{enumerate}
\end{subequations}
\end{proposition}
\begin{proof}
As $\xi$ is regular, the orbit $\Wo\xi$ consists of $2^nn!$ distinct vectors. Hence $\psi(\xi,x)$ is a linear combination of smooth plane waves of the form $\sum_{\eta\in\Wo\xi}C^{(\infty)}(\eta)e^{\mathrm{i}\langle\eta,x\rangle}$, where all coefficients $C^{(\infty)}(\eta)$ are finite. Part (i) is thus immediate from the eigenvalue equation $-\nabla^2e^{\mathrm{i}\langle\eta,x\rangle}=\langle \eta,\eta\rangle e^{\mathrm{i}\langle\eta,x\rangle}$ for plane waves and the equality $\langle\eta,\eta\rangle=\langle\xi,\xi\rangle$ (as $\Wo$ acts by isometries). For (ii)--(iv) we use that for each of the reflections $r\in \Wo$ of $\mathbb{R}^n$ given by interchanging the coordinates $\eta_j$ and $\eta_{j+1}$ ($1\leq j<n$), by $\eta_n\to-\eta_n$, and by $\eta_1\to-\eta_1$, the map $\eta\mapsto r\eta$ is a fixed-point-free involution of $\Wo\xi$ (by regularity). Hence $\psi$ splits into a sum over the pairs $\{\eta,r\eta\}$, and it suffices to show that the contribution of each pair to the respective boundary condition vanishes. Here we use that the pair factors $c^{(\infty)}(\eta_k,\eta_l)$ ($k<l$) of $C^{(\infty)}(\eta)$ \eqref{psi5} are even in their second argument.

(ii) Let the reflection $r\in \Wo$ interchange $\eta_j$ and $\eta_{j+1}$, and put $\theta_1:=\eta_j$, $\theta_2:=\eta_{j+1}$. In passing from $C^{(\infty)}(\eta)$ to $C^{(\infty)}(r\eta)$ the factor $c^{(\infty)}(\theta_1,\theta_2)$ is replaced by $c^{(\infty)}(\theta_2,\theta_1)$, while all other factors are merely permuted among themselves (the pair factors involving exactly one of the indices $j,j+1$ are interchanged in pairs). Since $e^{\mathrm{i}\langle\eta,x\rangle}=e^{\mathrm{i}\langle r\eta,x\rangle}$ at $x_j=x_{j+1}$, the contribution of the pair to $(\partial_{x_j}-\partial_{x_{j+1}}-g)\psi|_{x_j=x_{j+1}}$ has a common factor of the form
\begin{multline*}
c^{(\infty)}(\theta_1,\theta_2)\bigl(\mathrm{i}(\theta_1-\theta_2)-g\bigr)+c^{(\infty)}(\theta_2,\theta_1)\bigl(\mathrm{i}(\theta_2-\theta_1)-g\bigr)\\
=\mathrm{i}\,\frac{\theta_1+\theta_2-\mathrm{i}g}{\theta_1+\theta_2}\Bigl(\frac{(\theta_1-\theta_2)^2+g^2}{\theta_1-\theta_2}+\frac{(\theta_2-\theta_1)^2+g^2}{\theta_2-\theta_1}\Bigr)=0 ,
\end{multline*}
where we used that $(\theta_1-\theta_2-\mathrm{i}g)\bigl(\mathrm{i}(\theta_1-\theta_2)-g\bigr)=\mathrm{i}\bigl((\theta_1-\theta_2)^2+g^2\bigr)$.

(iii) Let the reflection $r\in \Wo$ flip the sign of $\theta:=\eta_n$. In passing from $C^{(\infty)}(\eta)$ to $C^{(\infty)}(r\eta)$ only the factor $c^{(\infty)}_\partial(\theta)$ changes, into $c^{(\infty)}_\partial(-\theta)$, since the pair factors involving the index $n$ are of the form $c^{(\infty)}(\eta_k,\theta)$ and thus even in $\theta$. As $e^{\mathrm{i}\langle\eta,x\rangle}=e^{\mathrm{i}\langle r\eta,x\rangle}$ at $x_n=0$, the contribution of the pair to the left-hand side of \eqref{bc5} has a common factor of the form
\begin{equation*}
c^{(\infty)}_\partial(\theta)\prod_{s\in S}(\mathrm{i}\theta-g_s)+c^{(\infty)}_\partial(-\theta)\prod_{s\in S}(-\mathrm{i}\theta-g_s)
=\mathrm{i}^{p-1}\frac{\prod_{s\in S}(\theta^2+g_s^2)}{\theta}\bigl(\mathrm{i}^p-\mathrm{i}^p\bigr)=0 ,
\end{equation*}
by $\mathrm{i}\theta-g_s=\mathrm{i}(\theta+\mathrm{i}g_s)$ and $-\mathrm{i}\theta-g_s=-\mathrm{i}(\theta-\mathrm{i}g_s)$.

(iv) Let the reflection $r\in \Wo$ flip the sign of $\theta:=\eta_1$. Then $C^{(\infty)}(\eta)=c^{(\infty)}_\partial(\theta)Q(\theta)R$ and $C^{(\infty)}(r\eta)=c^{(\infty)}_\partial(-\theta)Q(-\theta)R$, with $Q(\theta):=\prod_{2\leq k\leq n}c^{(\infty)}(\theta,\eta_k)$ and $R$ depending only on $\eta_2,\ldots,\eta_n$. Since $\eta\in\Wo\xi$, we have $\theta=\epsilon_j\xi_j$ and
$\{\eta_2,\ldots,\eta_n\}=\{\epsilon_k\xi_k\mid 1\leq k\leq n\ \text{with}\ k\neq j\}$ (for some $\epsilon\in\{ 1,-1\}^n$ and $1\leq j\leq n$), so that $Q(\pm \theta)=\prod_{\substack{1\leq k\leq n\\ k \neq j}}c^{(\infty)}(\pm \theta,\xi_k)$ and \eqref{bethe5-alg} (or its equivalent version with $\xi_j\to-\xi_j$) yields
\begin{equation}\label{ba-affine}
c^{(\infty)}_\partial(-\theta)\,\tilde c^{(\infty)}_\partial(-\theta)\,Q(-\theta)=e^{\mathrm{i}\theta}\,c^{(\infty)}_\partial(\theta)\,\tilde c^{(\infty)}_\partial(\theta)\,Q(\theta) .
\end{equation}
As $e^{\mathrm{i}\langle\eta,x\rangle}=e^{\frac{\mathrm{i}}{2}\theta}E$ and $e^{\mathrm{i}\langle r\eta,x\rangle}=e^{-\frac{\mathrm{i}}{2}\theta}E$ at $x_1=\tfrac12$, with $E:=e^{\mathrm{i}(\eta_2x_2+\cdots+\eta_nx_n)}$, the contribution of the pair to the left-hand side of \eqref{bc5-affine} is $RE$ times
\begin{multline*}
c^{(\infty)}_\partial(\theta)Q(\theta)e^{\frac{\mathrm{i}}{2}\theta}\prod_{s\in \tilde S}(\mathrm{i}\theta+\tilde g_s)+c^{(\infty)}_\partial(-\theta)Q(-\theta)e^{-\frac{\mathrm{i}}{2}\theta}\prod_{s\in \tilde S}(-\mathrm{i}\theta+\tilde g_s)\\
\stackrel{\eqref{ba-affine}}{=}\frac{c^{(\infty)}_\partial(\theta)Q(\theta)e^{\frac{\mathrm{i}}{2}\theta}}{\tilde c^{(\infty)}_\partial(-\theta)}\Bigl(\tilde c^{(\infty)}_\partial(-\theta)\prod_{s\in \tilde S}(\mathrm{i}\theta+\tilde g_s)+\tilde c^{(\infty)}_\partial(\theta)\prod_{s\in \tilde S}(-\mathrm{i}\theta+\tilde g_s)\Bigr)=0 .
\end{multline*}
Here one uses that, by $\mathrm{i}\theta+\tilde g_s=\mathrm{i}(\theta-\mathrm{i}\tilde g_s)$ and $-\mathrm{i}\theta+\tilde g_s=-\mathrm{i}(\theta+\mathrm{i}\tilde g_s)$, the expression between the large parentheses equals $\mathrm{i}^{\tilde p-1}\prod_{s\in\tilde S}(\theta^2+\tilde g_s^2)\,\theta^{-1}\bigl(-(-\mathrm{i})^{\tilde p}+(-\mathrm{i})^{\tilde p}\bigr)=0$.
\end{proof}

The boundary value problem in Proposition \ref{bc5:prp} models the spectral problem for $n$ bosons on the interval $[0,\tfrac12]$ that interact pairwise via $\delta$-potentials of Lieb--Liniger type (with coupling constant $g$) subject to open-end boundary conditions at the ends of the interval: Dirichlet ($p=0$), Robin ($p=1$) or of second order ($p=2$) at $x=0$, and similarly (with $\tilde p$ replacing $p$) at $x=\tfrac12$. For $p=\tilde p=0$, Proposition \ref{bc5:prp} reproduces Gaudin's Bethe-Ansatz eigenfunctions for the Lieb--Liniger Bose gas between hard walls \cite{gau:boundary}; for $p=\tilde p=1$ one retrieves those between Robin walls in \cite[Eq.~(2.1)]{die-ems:orthogonality} (cf.\ also \cite{hal-lan:exact} for  the Lieb--Liniger Bose gas on the half-line with a single Robin wall at the origin); for $p=2$ or $\tilde p=2$ the boundary value problem will be analyzed further in Section \ref{faces:sec} below and in Section \ref{sec6}.

\subsection{Bethe roots}
Following \cite{yan-yan:thermodynamics}, the solutions of the algebraic Bethe equations \eqref{bethe5-alg} are readily constructed as the global minimizers of a family of
strictly convex Morse functions that are radially unbounded. To this end we define the functions
\begin{equation*}
v^{(\infty)}_a(\theta):=2\arctan(\theta/a)\quad (a>0)\quad \text{and} \quad v^{(\infty)}_\partial(\theta):=\sum_{s\in S}v^{(\infty)}_{g_s}(\theta)+\sum_{s\in \tilde S}v^{(\infty)}_{\tilde g_s}(\theta),
\end{equation*}
which are the constituents of the following smooth Morse function associated with  $\mu\in\Lambda^{(n)}$:
\begin{multline}\label{Morse5}
V^{(\infty)}_\mu(\xi):=\sum_{1\leq j\leq n}\Bigl(\tfrac12\xi_j^2-2\pi(\rho_j+\mu_j)\xi_j+\int_0^{\xi_j}v^{(\infty)}_\partial(\theta)\,\mathrm{d}\theta\Bigr)\\
+\sum_{1\leq j<k\leq n}\Bigl(\int_0^{\xi_j+\xi_k}v^{(\infty)}_g(\theta)\,\mathrm{d}\theta+\int_0^{\xi_j-\xi_k}v^{(\infty)}_g(\theta)\,\mathrm{d}\theta\Bigr) \qquad (\xi\in\mathbb{R}^n).
\end{multline}
Its Hessian $H^{(\infty)}(\xi)$ (which does not depend on $\mu$) has the matrix elements
\begin{multline}\label{Hess5}
H^{(\infty)}_{jk}(\xi)=\Bigl(1+(v^{(\infty)}_\partial)'(\xi_j)+\sum_{\substack{1\leq l\leq n\\ l\neq j}}\bigl((v^{(\infty)}_g)'(\xi_j+\xi_l)+(v^{(\infty)}_g)'(\xi_j-\xi_l)\bigr)\Bigr)\delta_{jk}\\
+(1-\delta_{jk})\bigl((v^{(\infty)}_g)'(\xi_j+\xi_k)-(v^{(\infty)}_g)'(\xi_j-\xi_k)\bigr),
\end{multline}
where $(v^{(\infty)}_a)'(\theta)=2a/(a^2+\theta^2)$.

Throughout it will be assumed that $\mu\in\Lambda^{(n)}$ and that the coupling parameters belong to the repulsive regime specified in \eqref{couplings}.

\begin{proposition}[Bethe Roots]\label{roots5:prp}
\begin{subequations}
\begin{enumerate}
\item[(i)] The Morse function $V^{(\infty)}_\mu$ is strictly convex and radially unbounded. Its unique minimizer $\xi_\mu$ is the unique solution $\xi\in\mathbb{R}^n$ of the (logarithmic)  Bethe equations
\begin{multline}\label{bethe5}
\xi_j+v^{(\infty)}_\partial(\xi_j)+\sum_{\substack{1\leq k\leq n\\ k\neq j}}\bigl(v^{(\infty)}_g(\xi_j+\xi_k)+v^{(\infty)}_g(\xi_j-\xi_k)\bigr)\\
=2\pi(\rho_j+\mu_j)\qquad(1\leq j\leq n).
\end{multline}
\item[(ii)] The Bethe root $\xi_\mu$ lies in the open Weyl chamber
\begin{equation}\label{Wchamber}
\mathcal{C}:=\{\xi\in\mathbb{R}^n\mid\xi_1>\xi_2>\cdots>\xi_n>0\}
\end{equation}
 (and is thus in particular regular), and it solves the algebraic Bethe equations \eqref{bethe5-alg}.
\item[(iii)] With the notational conventions $\xi_{n+1}=\mu_{n+1}:=0$ and
\begin{equation*}
\kappa_g:=2\sum_{s\in S} g_s^{-1}+2\sum_{s\in\tilde S} \tilde{g}_s^{-1}+ 4(n-1) g^{-1},
\end{equation*}
the components of $\xi=\xi_\mu$ satisfy the bounds
\begin{equation}\label{bounds5}
\begin{aligned}
\frac{2\pi(1+\mu_j-\mu_{j+1})}{1+\kappa_g}&\leq\xi_j-\xi_{j+1}\leq 2\pi(1+\mu_j-\mu_{j+1}) ,\\[1ex]
\frac{2\pi(\rho_j+\mu_j)}{1+\kappa_g}&\leq\xi_j\leq 2\pi(\rho_j+\mu_j)
\end{aligned}
\qquad (1\leq j\leq n)
\end{equation}
(with strict inequalities whenever $\kappa_g>0$).
\end{enumerate}
\end{subequations}
\end{proposition}
\begin{proof}
(i) Since $(v^{(\infty)}_a)'>0$, it follows from \eqref{Hess5} and the analogue of the decomposition \eqref{Hess-decomp} that $H^{(\infty)}(\xi)\geq\mathrm{Id}$, so $V^{(\infty)}_\mu$ is strictly convex. Since $v^{(\infty)}_a$ is odd and increasing, the integrals in \eqref{Morse5} are nonnegative. So $V^{(\infty)}_\mu(\xi)\geq\tfrac12\langle \xi,\xi\rangle-2\pi\langle\rho+\mu,\xi\rangle$, which implies that $V^{(\infty)}_\mu$ is radially unbounded. It therefore has a unique minimizer, which is its unique critical point. Since the $j$th component of $\nabla V^{(\infty)}_\mu(\xi)$ equals the difference of the two sides of \eqref{bethe5}, the critical points are precisely the solutions of \eqref{bethe5}.

(ii) That $\xi_\mu$ lies in the open Weyl chamber \eqref{Wchamber} follows from the lower bounds for $\xi_j-\xi_{j+1}$ ($1\leq j\leq n$, with $\xi_{n+1}:=0$) in \eqref{bounds5}, which are established in (iii) below directly from the Bethe equations \eqref{bethe5}. To see that $\xi=\xi_\mu$ solves the algebraic Bethe equations \eqref{bethe5-alg}, one notices that these are recovered from the logarithmic Bethe equations \eqref{bethe5} by means of
exponentiation with the aid of the elementary identities
\begin{equation*}
e^{\mathrm{i}v^{(\infty)}_a(\theta)}=\frac{a+\mathrm{i}\theta}{a-\mathrm{i}\theta}=-\frac{\theta-\mathrm{i}a}{\theta+\mathrm{i}a}\qquad (a>0,\ \theta\in\mathbb{R})
\end{equation*}
and\begin{gather*}
e^{\mathrm{i}v^{(\infty)}_g(\theta_1+\theta_2)}e^{\mathrm{i}v^{(\infty)}_g(\theta_1-\theta_2)}=\frac{c^{(\infty)}(\theta_1,\theta_2)}{c^{(\infty)}(-\theta_1,\theta_2)}, \\
\prod_{s\in S}e^{\mathrm{i}v^{(\infty)}_{g_s}(\theta) }=(-1)^{p}\prod_{s\in S}\frac{\theta-\mathrm{i}g_s}{\theta+\mathrm{i}g_s}=- \frac{c^{(\infty)}_\partial(\theta)}{c^{(\infty)}_\partial(-\theta)}
\end{gather*}
(and their counterpart for $\tilde c^{(\infty)}_\partial$), where the two minus signs stemming from the one-variable factors cancel.

(iii) Put $\xi_{n+1}:=0$. Subtracting the $(j+1)$th equation of \eqref{bethe5} from the $j$th one (for $j=n$: taking the $n$th equation itself) gives
\begin{equation}\label{diff-ba-eq}
(\xi_j-\xi_{j+1})+\Bigl(v^{(\infty)}_\partial(\xi_j)-v^{(\infty)}_\partial(\xi_{j+1})\Bigr)+\Sigma_j=2\pi(1+\mu_j-\mu_{j+1}),
\end{equation}
where $\Sigma_j$ collects the contributions of the pair terms. For $j<n$ one has
\begin{multline*}
\Sigma_j=2v^{(\infty)}_g(\xi_j-\xi_{j+1})\\
+\sum_{\substack{1\leq k\leq n \\ k \neq j,j+1}}\Bigl(v^{(\infty)}_g(\xi_j+\xi_k)-v^{(\infty)}_g(\xi_{j+1}+\xi_k)+v^{(\infty)}_g(\xi_j-\xi_k)-v^{(\infty)}_g(\xi_{j+1}-\xi_k)\Bigr),
\end{multline*}
and for $j=n$ this simplifies to $\Sigma_n=\sum_{1\leq k<n}\bigl(v^{(\infty)}_g(\xi_k+\xi_n)-v^{(\infty)}_g(\xi_k-\xi_n)\bigr)$. Note that $\xi_j\neq\xi_{j+1}$, since otherwise the left-hand side of \eqref{diff-ba-eq} would vanish. We now write each of the bracketed differences (as well as $2v^{(\infty)}_g(\xi_j-\xi_{j+1})$, since $v^{(\infty)}_g$ is odd) as the increment of its argument---which is $\xi_j-\xi_{j+1}$ (or $2\xi_n$ for the difference $v^{(\infty)}_g(\xi_k+\xi_n)-v^{(\infty)}_g(\xi_k-\xi_n)$)---times the average of the derivative over the corresponding interval. Since $0<(v^{(\infty)}_a)'(\theta)\leq 2/a$ with equality only at $\theta=0$, it follows that the left-hand side of \eqref{diff-ba-eq} equals $\xi_j-\xi_{j+1}$ times a factor in the interval $[1,1+\kappa_g]$, which lies in the open interval $(1,1+\kappa_g)$ whenever $\kappa_g>0$ (i.e.\ unless $n=1$ and $S=\tilde S=\emptyset$, in which case the factor equals $1$). This leads to the bounds for $\xi_j-\xi_{j+1}$ in \eqref{bounds5}, with strict inequalities whenever $\kappa_g>0$. The bounds for $\xi_j$ itself follow in turn by telescoping: $\xi_j=\sum_{j\leq i\leq n}(\xi_i-\xi_{i+1})$.
\end{proof}

From now on, $\xi_\mu$ ($\mu\in\Lambda^{(n)}$) refers to the Bethe root of Proposition \ref{roots5:prp} (rather than to the Bethe roots of Section \ref{sec2}, which will henceforth be denoted by $\xi^{(m)}_\mu$). By Propositions \ref{bc5:prp} and \ref{roots5:prp}, the wave functions $\psi(\xi_\mu,\cdot)$, $\mu\in\Lambda^{(n)}$, are eigenfunctions of $-\nabla^2$ on $\mathcal{A}$ with eigenvalues $\langle \xi_\mu,\xi_\mu\rangle$ satisfying all boundary conditions of Proposition \ref{bc5:prp}.

\subsection{Faces and masses}\label{faces:sec}
For $p,\tilde{p}\leq 1$, the boundary value problem in Proposition \ref{bc5:prp}  describes the spectral problem for an essentially self-adjoint operator in $L^2(\mathcal{A},\mathrm{d}x)$ (cf.\ \cite[Section 2]{die-ems:orthogonality}). If $\max(p,\tilde{p})=2$, then self-adjointness is achieved in a larger Hilbert space that carries masses on the faces of the configuration space lying on the wall(s) with a second-order boundary condition. To describe the pertinent inner product some additional notation is needed.

For $0\leq l,k$ with $l+k\leq n$ and $\mathring x\in\mathbb{R}^{n-l-k}$ we write
\begin{subequations}
\begin{equation}\label{face-coordinates}
\bigl((\tfrac12)^l,\mathring x,0^k\bigr):=(\underbrace{\tfrac12,\ldots,\tfrac12}_{l},\mathring x_1,\ldots,\mathring x_{n-l-k},\underbrace{0,\ldots,0}_{k})\in\mathbb{R}^n ,
\end{equation}
and let
\begin{equation}\label{face-Alk}
\mathcal{A}_{l,k}:=\bigl\{\bigl((\tfrac12)^l,\mathring x,0^k\bigr)\bigm| \mathring x\in\mathbb{R}^{n-l-k},\ \tfrac12>\mathring x_1>\cdots>\mathring x_{n-l-k}>0\bigr\},
\end{equation}
\end{subequations}
so $\mathring x=(x_{l+1},\ldots ,x_{n-k})$ are the free coordinates of the face, $\mathcal{A}_{0,0}=\mathcal{A}$, the faces $\mathcal{A}_{l,0}$ and $\mathcal{A}_{0,k}$ ($l,k\geq 1$) lie on the walls $x_1=\tfrac12$ and $x_n=0$, respectively, and $\mathcal{A}_{l,k}$ with $l,k\geq 1$ lies in their intersection.
We denote by
$\mathrm{d}\mathring x$ the Lebesgue measure on $\mathcal{A}_{l,k}$ (which---by convention---degenerates to the Dirac point mass at the vertex $\bigl((\tfrac12)^l,0^k\bigr)$ if $l+k=n$). Let 
\begin{equation*}
F_{p,\tilde p}:=\{ (l,k)\in\mathbb{N}_0^2 \mid l+k\leq n,\ l=0\ \text{if}\ \tilde{p}\leq 1,\  k=0\ \text{if}\ p\leq 1 \} 
\end{equation*}
(so $F_{p,\tilde p}=\{(0,0)\}$ if $p,\tilde p\leq 1$). The faces $\mathcal{A}_{l,k}$, $(l,k)\in F_{p,\tilde p}\setminus\{(0,0)\}$, are those that lie only on walls carrying two parameters. For $(l,k)\in F_{p,\tilde p}$ the face $\mathcal{A}_{l,k}$ will carry the mass $\tilde{\mathcal{M}}_l\mathcal{M}_k$, where
\begin{equation}\label{masses5}
\mathcal{M}_k:=\frac{1}{k!\,g^{k}\bigl(\frac{g_0+g_1}{g}\bigr)_k}\qquad\text{and}\qquad \tilde{\mathcal{M}}_l:=\frac{1}{l!\,g^{l}\bigl(\frac{\tilde g_0+\tilde g_1}{g}\bigr)_l},
\end{equation}
with $(a)_k:=a(a+1)\cdots(a+k-1)$ denoting the Pochhammer symbol (so $\mathcal{M}_0=\tilde{\mathcal{M}}_0=1$).

\subsection{Orthogonality relation}
The following orthogonality relation for the Bethe-Ansatz eigenfunctions from Propositions \ref{bc5:prp} and \ref{roots5:prp} is the main result of this section.

\begin{theorem}[Gaudin's Norm Formula with Face Masses, $p,\tilde p\leq 2$]\label{open-Lieb-Liniger-orthogonality:thm}
For all $S,\tilde S\subset\{0,1\}$, $g,g_s,\tilde g_s>0$ and $\mu,\nu\in\Lambda^{(n)}$:
\begin{multline}\label{unified}
\sum_{(l,k)\in F_{p,\tilde p}}\tilde{\mathcal{M}}_l\mathcal{M}_k\int_{\mathcal{A}_{l,k}}\psi(\xi_\mu,x)\psi(\xi_\nu,x)\,\mathrm{d}\mathring x\\
=\delta_{\mu,\nu}\,C^{(\infty)}(\xi_\mu)C^{(\infty)}(-\xi_\mu)\det H^{(\infty)}(\xi_\mu) ,
\end{multline}
with the masses $\tilde{\mathcal{M}}_l\mathcal{M}_k$ given by \eqref{masses5} and $H^{(\infty)}(\xi)$ given by \eqref{Hess5}.
\end{theorem}
In other words, the eigenfunctions $\psi(\xi_\mu,\cdot)$, $\mu\in\Lambda^{(n)}$, are orthogonal in the Hilbert space
\begin{subequations}
\begin{equation}\label{H5}
\mathcal{H}:=L^2(\bar{\mathcal{A}},\mathrm{d}m)=\bigoplus_{(l,k)\in F_{p,\tilde p}}L^2\bigl(\mathcal{A}_{l,k},\tilde{\mathcal{M}}_l\mathcal{M}_k\,\mathrm{d}\mathring x\bigr),
\end{equation}
where
\begin{equation}\label{dm}
\mathrm{d}m:=\sum_{(l,k)\in F_{p,\tilde p}}\tilde{\mathcal{M}}_l\mathcal{M}_k\,\mathrm{d}\mathring x|_{\mathcal{A}_{l,k}}
\end{equation}
\end{subequations}
is the measure on $\bar{\mathcal{A}}$ supported on the (pairwise disjoint) faces $\mathcal{A}_{l,k}$, $(l,k)\in F_{p,\tilde p}$, with quadratic norms $\|\psi(\xi_\mu,\cdot)\|^2_{\mathcal{H}}=|C^{(\infty)}(\xi_\mu)|^2\det H^{(\infty)}(\xi_\mu)$. The cases $p,\tilde p\leq 1$ and $(p,\tilde p)=(2,1)$ deserve to be stated separately.

\begin{corollary}[Gaudin's Norm Formula for the Robin Laplacian]\label{robin:cor}
Let $S=\tilde S=\{0\}$, so that $\psi(\xi,\cdot)$ is the Bethe-Ansatz eigenfunction \cite[Eq.~(2.1)]{die-ems:orthogonality} of the Laplacian on $\mathcal{A}$ with Robin boundary conditions at all walls (cf.\ Proposition \ref{bc5:prp}), and with $C^{(\infty)}(\xi)=\prod_j\frac{\xi_j-\mathrm{i}g_0}{\xi_j}\prod_{j<k}c^{(\infty)}(\xi_j,\xi_k)$. Then $\mathcal{H}=L^2(\mathcal{A},\mathrm{d}x)$ and
\begin{multline}\label{Gaudin-cont}
\int_{\mathcal{A}}\psi(\xi_\mu,x)\psi(\xi_\nu,x)\,\mathrm{d}x=\delta_{\mu,\nu}\det H^{(\infty)}(\xi)\prod_{j=1}^{n}\frac{\xi_{j}^2+g_0^2}{\xi_{j}^2}\\ \times\prod_{1\leq j<k\leq n}\frac{\bigl((\xi_{j}+\xi_{k})^2+g^2\bigr)\bigl((\xi_{j}-\xi_{k})^2+g^2\bigr)}{(\xi_{j}+\xi_{k})^2(\xi_{j}-\xi_{k})^2}\bigg|_{\xi=\xi_\mu}\! .
\end{multline}
The same holds with a Dirichlet condition at one or both walls ($S=\emptyset$ and/or $\tilde S=\emptyset$), upon the following modifications: the terms $v^{(\infty)}_{g_0}(\xi_j)$ and/or $v^{(\infty)}_{\tilde g_0}(\xi_j)$ are dropped from $v^{(\infty)}_\partial(\xi_j)$ in the Bethe equations \eqref{bethe5} and in the Hessian \eqref{Hess5}, and for $S=\emptyset$ the factors $(\xi_j-\mathrm{i}g_0)/\xi_j$ of $C^{(\infty)}(\xi)$ are replaced by $-\mathrm{i}/\xi_j$, so that the factors $(\xi_j^2+g_0^2)/\xi_j^2$ in \eqref{Gaudin-cont} become $1/\xi_j^2$.
\end{corollary}
This completes the orthogonality relation of \cite[Theorem 2.1]{die-ems:orthogonality} (which is recovered here independently as well) with the values of the quadratic norms; it is the $BC_n$-type counterpart of Gaudin's norm formula for the Lieb--Liniger model on the circle \cite{gau:bethe,kor:calculations}, which was retrieved in \cite{die:finite-dimensional,die:gaudin} in the same manner from the type $A$ affine orthogonality relation for the Hall--Littlewood polynomials. 

\begin{remark}\label{conjectures:rem}
Corollary \ref{robin:cor} confirms, albeit in the repulsive regime, several Gaudin-type norm formulas for open Lieb--Liniger models on a finite interval that were conjectured in the literature (in each case upon matching the conventions for the normalization of the wave function, the coupling constant and the length of the interval). For $S=\tilde S=\emptyset$, i.e.\ with Dirichlet conditions at both walls, $\psi(\xi_\mu,\cdot)$ is the Bethe-Ansatz eigenfunction of Gaudin's Bose gas on a finite interval \cite{gau:boundary}, and the corresponding norm formula was conjectured in \cite[Eq.~(4)]{per-dup:reunion} and in \cite[Eq.~(A.10)]{baa-fis:metrology}. For $S=\tilde S=\{0\}$, i.e.\ with Robin conditions at both walls, the norm formula was conjectured in \cite[Section 3.4]{per-dup:reunion} (model IV there, with the Robin parameters $\alpha_1=g_0$ at $x=0$ and $\alpha_N=-\tilde g_0$ at the other end; the boundary contributions $\alpha_1/(k_j^2+\alpha_1^2)$ and $-\alpha_N/(k_j^2+\alpha_N^2)$ to the diagonal of the Gaudin matrix there correspond to the terms $\frac12 (v^{(\infty)}_{g_0})'(\xi_j)$ and $\frac12 (v^{(\infty)}_{\tilde g_0})'(\xi_j)$ of $\frac12 H^{(\infty)}$). Finally, for $S=\{0\}$ and $\tilde S=\emptyset$ (or vice versa), i.e.\ with a Robin condition at one wall and a Dirichlet condition at the other, the norm formula was conjectured in \cite[Eq.~(120)]{den-kra-led-thi:delta-bose}: the Robin parameter $b$ at the wall $x=0$ there corresponds to $g_0$, the boundary kernel $K_b(\mu)=2b/(b^2+\mu^2)$ in the Gaudin matrix is the contribution $(v^{(\infty)}_{g_0})'(\xi_j)$ to $H^{(\infty)}$, and the factor $\prod_j(1+\mu_j^2/b^2)$ in the prefactor corresponds to $\prod_j(\xi_j^2+g_0^2)/\xi_j^2$ in \eqref{Gaudin-cont}, up to the normalization of the wave function. (In \cite{den-kra-led-thi:delta-bose} the formula was used for the attractive delta-Bose gas on a half-line, in the limit of infinite interval length.) Moreover, for $S=\tilde S=\{0\}$ with equal Robin parameters $g_0=\tilde g_0$ at both walls, Corollary \ref{robin:cor} covers the special case corresponding to the root system of type $C_n$ of the Gaudin-type norm conjecture in \cite[Eq.~(11)]{ems:completeness} (cf.\ \cite[Section~4.3]{bus-die-maz:norm} and \cite[Section~13]{die-ems:orthogonality}).
\end{remark}

\begin{corollary}[One Wall with a Second-Order Condition]\label{one:cor}
Let $S=\{0,1\}$ and $|\tilde S|\leq 1$, so $\psi(\xi_\mu,\cdot)$ satisfies $(\partial_{x_n}-g_0)(\partial_{x_n}-g_1)\psi|_{x_n=0}=0$, the Robin or Dirichlet condition at $x_1=\tfrac12$, and the Robin conditions at $x_j=x_{j+1}$. Then
\begin{multline}\label{Gaudin-one}
\int_{\mathcal{A}}\psi(\xi_\mu,x)\psi(\xi_\nu,x)\,\mathrm{d}x+\sum_{k=1}^n\mathcal{M}_k\int_{\mathcal{A}_{0,k}}\psi(\xi_\mu,x)\psi(\xi_\nu,x)\,\mathrm{d}\mathring x\\
=\delta_{\mu,\nu}\,C^{(\infty)}(\xi_\mu)C^{(\infty)}(-\xi_\mu)\det H^{(\infty)}(\xi_\mu),
\end{multline}
where $\mathcal{A}_{0,k}=\{(\mathring x,0^k)\mid \mathring x\in\mathbb{R}^{n-k},\ \tfrac12>\mathring x_1>\cdots>\mathring x_{n-k}>0\}$ and $\mathrm{d}\mathring x$ is the Lebesgue measure on $\mathcal{A}_{0,k}$ (yielding the evaluation at the vertex $(0^n)$ if $k=n$).
\end{corollary}

\begin{remark}\label{faces5:rem}
(i) The restriction of $\psi$ to the vertex $(0^n)$ is a constant: for $p=2$, $\psi(\xi,0)=\sum_w C^{(\infty)}(w\xi)=2^n/\mathcal{M}_n$ identically in $\xi$, which is the continuum limit, under the parameter scaling \eqref{scaling5}, of Macdonald's identity $R_{(0^n)}=\sum_wC(wz)=1/\hat\Delta_{(0^n)}=(t_0t_1;t)_n[n]!$ (cf.\ \eqref{wfs}). More generally, for $p=2$ the restriction of $\psi$ to $\mathcal{A}_{0,k}$ ($0\leq k\leq n$) is given explicitly by
\begin{equation*}
\psi\bigl(\xi,(\mathring x,0^k)\bigr)=\frac{2^k}{\mathcal{M}_k}\sum_{\substack{I\subset\{1,\ldots,n\}\\ |I|=n-k}}\mathring\psi_I(\xi_I,\mathring x),
\end{equation*}
with $\xi_I$ as in Section \ref{graded:sec} and
\begin{align*}
\mathring\psi_I(\eta,\mathring x)&:=\sum_{w\in W_0^{(n-k)}}\mathring C_I(w\eta)\,e^{\mathrm{i}\langle w\eta,\mathring x\rangle}, \\
\mathring C_I(\eta)&:=\prod_{1\leq i\leq n-k}\mathring c^{(\infty)}_{\partial,I}(\eta_i)\prod_{1\leq i<j\leq n-k}c^{(\infty)}(\eta_i,\eta_{j}),\\
\mathring c^{(\infty)}_{\partial,I}(\theta)&:=c^{(\infty)}_\partial(\theta)\prod_{j\notin I}c^{(\infty)}(\theta,\xi_j)
\end{align*}
(where $\theta\in\mathbb{R}$, $\eta,\mathring x\in\mathbb{R}^{n-k}$, and $W_0^{(n-k)}$ the hyperoctahedral group of rank $n-k$; notice that $\mathring c^{(\infty)}_{\partial,I}(\theta)$ depends also on $(\xi_j)_{j\notin I}$).
In other words, the term $\mathring\psi_I(\eta,\mathring x)$ amounts to the
$(n-k)$-particle wave function \eqref{psi5} dressed by the $k$ particles on the wall (i.e.\ with $c^{(\infty)}_\partial$ replaced by $\mathring c^{(\infty)}_{\partial,I}$). Indeed, writing $w\xi=(\eta,\zeta)$ with $\eta\in\mathbb{R}^{n-k}$ and $\zeta\in\mathbb{R}^k$, one has
\begin{equation*}
C^{(\infty)}(\eta,\zeta)=C^{(\infty)}(\eta)C^{(\infty)}(\zeta)\prod_{\substack{1\leq i\leq n-k\\ 1\leq j\leq k}}c^{(\infty)}(\eta_i,\zeta_j),
\end{equation*}
where the last product is invariant under the action of $W_0^{(k)}$ on $\zeta$ (as $c^{(\infty)}(\theta_1,\theta_2)$ is even in $\theta_2$), and the sum of $C^{(\infty)}(\zeta)$ over this action equals $2^k/\mathcal{M}_k$ by Proposition \ref{vertex:prp}. So the particles on the wall only contribute the constant $2^k/\mathcal{M}_k$ and the pair factors dressing the $(n-k)$-particle wave functions in the variables $\mathring x$.

(ii) Theorem \ref{open-Lieb-Liniger-orthogonality:thm} and its proof remain valid when $g_0,g_1$ (resp.\ $\tilde g_0,\tilde g_1$) form a complex-conjugate pair with positive real part, i.e.\ (via \eqref{scaling5}) $t_0=\bar t_1$ (resp.\ $\tilde t_0=\bar{\tilde t}_1$) inside the unit disk. Indeed, the polynomials, the Bethe equations and the weights stay real, and $\mathcal{M}_k>0$ (as $g_0+g_1=2\operatorname{Re}g_0>0$). 

(iii) For $\max(p,\tilde p)=2$ the face contributions in \eqref{unified} are not small: for $\mu\neq\nu$ the value of the integral over $\mathcal{A}$ is in general not close to zero, and orthogonality only holds for the full sum including the face terms.
\end{remark}

\subsection{Nature of the second-order boundary condition}\label{n1:sec}
The nature of the second-order boundary conditions reveals itself when specializing to the case $n=1$.
The orthogonality relation in Theorem \ref{open-Lieb-Liniger-orthogonality:thm} then states that for $\mu,\nu\in\mathbb{N}_0$:
\begin{multline}\label{n1-unified}
\int_0^{1/2}\psi_\mu\psi_\nu\,\mathrm{d}x+\frac{\delta_{p,2}}{g_0+g_1}\,\psi_\mu(0)\psi_\nu(0)+\frac{\delta_{\tilde p,2}}{\tilde g_0+\tilde g_1}\,\psi_\mu(\tfrac12)\psi_\nu(\tfrac12)\\
=\delta_{\mu,\nu}\,|c^{(\infty)}_\partial(\xi_\mu)|^2H^{(\infty)}(\xi_\mu),
\end{multline}
where
 $\psi_\mu:=\psi(\xi_\mu,\cdot)$  with $\psi(\xi,x)=  c^{(\infty)}_\partial(\xi) e^{\mathrm{i} \xi x} + c^{(\infty)}_\partial(-\xi) e^{-\mathrm{i} \xi x}$, $\xi_\mu$ solves the transcendental equation
 \begin{equation*}
 \xi+\sum_{s\in S}2\arctan(\xi/g_s)+\sum_{s\in \tilde S}2\arctan(\xi/\tilde g_s)=2\pi(\mu+1)\qquad (\mu\in\mathbb{N}_0),
 \end{equation*}
 and
 \begin{equation*}
 H^{(\infty)}(\xi)=1+\sum_{s\in S}\frac{2g_s}{g_s^2+\xi^2}+\sum_{s\in \tilde S}\frac{2\tilde g_s}{\tilde g_s^2+\xi^2}.
 \end{equation*}
 
 The wave functions $\psi_\mu$, $\mu\in\mathbb{N}_0$, solve the following Sturm--Liouville problem on the interval $[0,\frac{1}{2}]$:
 \begin{equation*}
 -\psi''= E\psi
 \end{equation*}
 with 
  \begin{equation*}
 \begin{cases}
 \psi (0)=0&\text{if}\ p=0,\\
 \psi'(0)-g_s\psi(0)=0&\text{if}\ p=1\ \text{with}\ S=\{s\},\\
 \psi''(0)-(g_0+g_1)\psi'(0)+g_0g_1\psi(0)=0&\text{if}\ p=2,
 \end{cases}
  \end{equation*}
 and
  \begin{equation*}
  \begin{cases}
 \psi (1/2)=0&\text{if}\ \tilde p=0,\\
 \psi'(1/2)+\tilde g_s\psi(1/2)=0&\text{if}\ \tilde p=1\ \text{with}\ \tilde S=\{s\},\\
 \psi''(1/2)+(\tilde g_0+\tilde g_1)\psi'(1/2)+\tilde g_0\tilde g_1\psi(1/2)=0&\text{if}\ \tilde p=2,
 \end{cases}
 \end{equation*}
 where $E=\xi_\mu^2$.

For $p=2$ the boundary condition at $x=0$ involves $\psi''$, and hence, on eigenfunctions, the eigenvalue $E$:
\begin{equation*}
\psi'(0)=\frac{g_0g_1-E}{g_0+g_1}\,\psi(0), 
\end{equation*}
i.e.\ $E\,\psi(0)=g_0g_1\psi(0)-(g_0+g_1)\psi'(0)$ (and similarly at $x=\tfrac12$ if $\tilde p=2$). The condition thus falls outside the standard four-parameter family of self-adjoint point interactions \cite{alb-ges-hoe-hol:solvable,alb-fei-kur:point}, whose reflection coefficients are M\"obius transformations of the momentum $\xi$, whereas here the reflection coefficient $c^{(\infty)}_\partial(-\xi)/c^{(\infty)}_\partial(\xi)=-\frac{(\xi+\mathrm{i}g_0)(\xi+\mathrm{i}g_1)}{(\xi-\mathrm{i}g_0)(\xi-\mathrm{i}g_1)}$ is of degree two in $\xi$. To accommodate the energy dependence, the boundary value $\psi(0)$ becomes an additional degree of freedom with mass $1/(g_0+g_1)$, as in \eqref{n1-unified}. Indeed, an end carrying two parameters is a zero-range potential with a one-dimensional internal structure in the sense of Pavlov \cite{pav:model}, in the half-line formulation of \cite[Theorem~1]{kur:zero-range} (with $\theta=1$, internal operator $A_{\mathrm{in}}=g_0g_1$, internal component $u_{\mathrm{in}}=\psi(0)/\sqrt{g_0+g_1}$ and $(a,b,c,d)=(-\sqrt{g_0+g_1},0,0,1/\sqrt{g_0+g_1})$), or equivalently, the energy-dependent $\delta$ interaction of \cite[Theorem~1]{gra:regularization} in the even sector (with $\lambda^2=2/(g_0+g_1)$ and $c=2g_0g_1/(g_0+g_1)$). On the interval, the operator $-\mathrm{d}^2/\mathrm{d}x^2$ with these boundary conditions is a Sturm--Liouville operator with the eigenvalue parameter in the boundary conditions, which is self-adjoint in $L^2(0,\tfrac12)\oplus\mathbb{C}^{\delta_{p,2}+\delta_{\tilde p,2}}$ with the inner product of \eqref{n1-unified}; the completeness of its eigenfunctions is classical in this situation \cite{wal:regular,ful:two-point}. Theorems \ref{selfadjoint:thm} and \ref{completeness:thm} in Section \ref{sec6} extend this picture to $n\geq 2$.

\section{Proof of Theorem \ref{open-Lieb-Liniger-orthogonality:thm}}\label{sec5}
Throughout this section we fix the data $S,\tilde S\subset\{0,1\}$, $g>0$, $g_s>0$ ($s\in S$) and $\tilde g_s>0$ ($s\in \tilde S$) of Section \ref{sec4}, and we couple the parameters of Section \ref{sec2} to the level $m$ via \eqref{scaling5}.
For $S=\tilde S=\{0\}$ the analysis amounts to the continuum limit of \cite[Section 12]{die-ems:orthogonality}, which was used there to retrieve the orthogonality in Corollary \ref{robin:cor} (without the quadratic norms). Below we apply the continuum limit to the dual affine orthogonality relation in Corollary \ref{dual-affine-HL-orthogonality:cor}, which yields the quadratic norms as well. The argument parallels \cite[Section 4.3]{die:finite-dimensional}, where the corresponding limit was carried out for the periodic Lieb--Liniger model.

\subsection{Convergence of the Bethe roots and the Bethe-Ansatz eigenfunctions}
We write $\xi^{(m)}_\mu$ for the nodes \eqref{node} at the parameter values \eqref{scaling5}, so as to make the dependence on $m$ explicit (here $\mu\in\Lambda^{(n)}$ and $m\geq\mu_1$, so that $\mu\in\Lambda^{(n,m)}$), and we define the scaling factor $N_m:=2(2m)^{p-1}$.

\begin{lemma}[Continuum Limit]\label{limit5:lem}
Let $\mu\in\Lambda^{(n)}$ and let $K\subset\mathbb{R}^n_{\mathrm{reg}}$ be compact.
\begin{enumerate}
\item[(i)] $\lim_{m\to\infty}2m\,\xi^{(m)}_\mu=\xi_\mu$ and $\lim_{m\to\infty}(2m)^{-n}\det H(\xi^{(m)}_\mu)=\det H^{(\infty)}(\xi_\mu)$.
\item[(ii)] $\lim_{m\to\infty}N_m^n\,C(e^{\mathrm{i}\xi/2m})=C^{(\infty)}(\xi)$, uniformly in $\xi$ on $K$.
\item[(iii)] Let $\lambda^{(m)}\in\Lambda^{(n,m)}$ and $\eta^{(m)}\in\mathbb{R}^n$ be sequences such that $\lambda^{(m)}/2m\to x\in\bar{\mathcal{A}}$ and $\eta^{(m)}\to\eta\in\mathbb{R}^n_{\mathrm{reg}}$ as $m\to\infty$. Then
\begin{subequations}
\begin{equation}\label{R-to-psi}
\lim_{m\to\infty}N_m^n\,R_{\lambda^{(m)}}\bigl(e^{\mathrm{i}\eta^{(m)}/2m}\bigr)=\psi(\eta,x).
\end{equation}
Moreover, there exist constants $m_K\in\mathbb{N}$ and $B_K>0$ such that
\begin{equation}\label{uniform-bound}
\bigl|N_m^n\,R_\lambda\bigl(e^{\mathrm{i}\xi/2m}\bigr)\bigr|\leq B_K,
\end{equation}
for all $\lambda\in\Lambda^{(n,m)}$, $\xi\in K$, and $m\geq m_K$.
\end{subequations}
\end{enumerate}
\end{lemma}

\begin{proof}
For $a>0$ and $b:=e^{-a/2m}$ one has
\begin{equation*}
\frac{1}{2m}\,v_b'\bigl(\tfrac{\theta}{2m}\bigr)=\frac{1}{2m}\,\frac{1-b^2}{(1-b)^2+4b\sin^2(\theta/4m)}\stackrel{m\to\infty}{\longrightarrow}\frac{2a}{a^2+\theta^2}=(v^{(\infty)}_a)'(\theta)
\end{equation*}
uniformly for $\theta$ in compacts, while $\frac{1}{2m}v_0'=\frac{1}{2m}\stackrel{m\to\infty}{\longrightarrow} 0$.
Indeed, the left-hand side extends continuously to $\frac{1}{2m}=0$ as a function of $(\frac{1}{2m},\theta)$ and is thus uniformly continuous on $[0,\frac{1}{2}]\times [-r,r]$ for any $r>0$, whence the uniformity on compacts of the convergence follows. Moreover, 
integration yields in turn that $v_b(\theta/2m)\to v^{(\infty)}_a(\theta)$ and $v_0(\theta/2m)=\theta/2m\to 0$ uniformly on compacts as $m\to\infty$.

(i) Put $V_m(\xi):=2m\,V_\mu(\xi/2m)$. By \eqref{Morse} and \eqref{scaling5}, the gradient $\nabla V_m(\xi)=(\nabla V_\mu)(\xi/2m)$ has the components
\begin{equation*}
\xi_j+v_\partial\Bigl(\frac{\xi_j}{2m}\Bigr)+\sum_{\substack{1\leq k\leq n\\ k\neq j}}\Bigl(v_t\Bigl(\frac{\xi_j+\xi_k}{2m}\Bigr)+v_t\Bigl(\frac{\xi_j-\xi_k}{2m}\Bigr)\Bigr)-2\pi(\rho_j+\mu_j), 
\end{equation*}
which---through the parameter correspondence \eqref{scaling5}---converge to the components of $\nabla V^{(\infty)}_\mu(\xi)$ \eqref{Morse5}, while the Hessian $(2m)^{-1}H(\xi/2m)$ of $V_m$ is seen to converge to $H^{(\infty)}(\xi)$ \eqref{Hess5}. In both cases the uniform convergence on compacts is inherited from the uniform limits for the individual terms detailed above. Moreover, from \eqref{Hess-decomp} it is clear that $(2m)^{-1}H\geq\mathrm{Id}$, so $V_m$ is strongly convex with modulus $1$, uniformly in $m$, and its unique critical point is $2m\,\xi^{(m)}_\mu$. Hence, by gradient monotonicity followed by Cauchy--Schwarz:
\begin{equation*}
\begin{split}
|2m\,\xi^{(m)}_\mu-\xi_\mu|^2&\leq\bigl\langle\nabla V_m(\xi_\mu)-\nabla V_m(2m\,\xi^{(m)}_\mu),\xi_\mu-2m\,\xi^{(m)}_\mu\bigr\rangle\\
&\leq|\nabla V_m(\xi_\mu)|\,|\xi_\mu-2m\,\xi^{(m)}_\mu| ,
\end{split}
\end{equation*}
so the asserted limit of the Bethe roots follows: $|2m\,\xi^{(m)}_\mu-\xi_\mu|\leq|\nabla V_m(\xi_\mu)|\stackrel{m\to\infty}{\longrightarrow} |\nabla V^{(\infty)}_\mu(\xi_\mu)|=0$ (by Proposition \ref{roots5:prp}). Since $(2m)^{-n}\det H(\xi^{(m)}_\mu)$ is the determinant of $(2m)^{-1}H(\xi/2m)$ at $\xi=2m\,\xi^{(m)}_\mu$,
the convergence $2m\xi^{(m)}_\mu\to\xi_\mu$ and the uniform convergence  $(2m)^{-1}H(\xi/2m)\to H^{(\infty)}(\xi)$ near 
$\xi_\mu$ (together with the continuity of $H^{(\infty)}(\xi)$) imply that $(2m)^{-n}\det H(\xi^{(m)}_\mu)\to\det H^{(\infty)}(\xi_\mu)$.

(ii) Since $\lim_{m\to\infty} 2m\bigl(1-e^{-u/2m}\bigr)=u$ uniformly for $u$ in compacts of $\mathbb{C}$, the following two limits hold uniformly on compacts within the domain of regularity:
\begin{gather*}
\lim_{m\to\infty} N_m\,\frac{\prod_{s\in \{0,1\}}\bigl(1-t_se^{-\mathrm{i}\theta/2m}\bigr)}{1-e^{-\mathrm{i}\theta/m}}\stackrel{\eqref{scaling5}}{=} 2\,\frac{\prod_{s\in S}\mathrm{i}(\theta-\mathrm{i}g_s)}{2\mathrm{i}\theta}=c^{(\infty)}_\partial(\theta),\\
\lim_{m\to\infty} \frac{1-t\,e^{-\mathrm{i}\theta/2m}}{1-e^{-\mathrm{i}\theta/2m}}\stackrel{\eqref{scaling5}}{=}\frac{\theta-\mathrm{i}g}{\theta} .
\end{gather*}
Upon taking $\theta=\xi_j$ in the first limit, $\theta=\xi_j-\xi_k$ and $\theta=\xi_j+\xi_k$ in the second, one sees that for $z=e^{\mathrm{i}\xi/2m}$ the factors of $N_m^nC(z)$ \eqref{C} converge to those of $C^{(\infty)}(\xi)$ \eqref{psi5}, uniformly on compacts of $\mathbb{R}^n_{\mathrm{reg}}$.

(iii) For $z=e^{\mathrm{i}\xi/2m}$ one has $(wz)^\lambda=e^{\mathrm{i}\langle w\xi,\lambda/2m\rangle}$ and $C(wz)=C(e^{\mathrm{i}w\xi/2m})$, so by \eqref{BCHL}
\begin{equation*}
N_m^nR_\lambda(e^{\mathrm{i}\xi/2m})=\sum_{w\in\Wo}N_m^nC(e^{\mathrm{i}w\xi/2m})\,e^{\mathrm{i}\langle w\xi,\lambda/2m\rangle},
\end{equation*}
whence $|N_m^nR_\lambda(e^{\mathrm{i}\xi/2m})|\leq\sum_{w\in\Wo}|N_m^nC(e^{\mathrm{i}w\xi/2m})|$. By (ii), applied to the compact set $\Wo K\subset\mathbb{R}^n_{\mathrm{reg}}$, the right-hand side of this bound converges uniformly in $\xi$ on $K$ to the continuous function $\sum_{w\in\Wo}|C^{(\infty)}(w\xi)|$ for $m\to\infty$. The continuity of the limit function guarantees that it remains bounded on $K$,  thus giving rise to the uniform bound \eqref{uniform-bound} for $m$ sufficiently large. Along the sequences $\lambda^{(m)}$, $\eta^{(m)}$ one has that
\begin{equation*}
\lim_{m\to\infty} N_m^nC(e^{\mathrm{i}w\eta^{(m)}/2m})=C^{(\infty)}(w\eta)\quad\text{and}\quad \lim_{m\to\infty}e^{\mathrm{i}\langle w\eta^{(m)},\lambda^{(m)}/2m\rangle}= e^{\mathrm{i}\langle w\eta,x\rangle},
\end{equation*}
the latter by construction, and the
former by (ii), applied on a closed ball around $w\eta$ in $\mathbb{R}^n_{\mathrm{reg}}$, while using the continuity of $C^{(\infty)}(\xi)$. Summing over $w\in\Wo$ and comparing with \eqref{psi5} yields the limit \eqref{R-to-psi}.
\end{proof}

It is immediate from Lemma \ref{limit5:lem} that (with the notation specified there) one has 
$\lim_{m\to \infty} N_m^nR_{\lambda^{(m)}}(e^{\mathrm{i}\xi^{(m)}_\mu})=\psi(\xi_\mu,x)$ whenever $\lambda^{(m)}/2m\to x\in\bar{\mathcal{A}}$. Indeed, take $\eta^{(m)}:=2m\,\xi^{(m)}_\mu$ in (iii), which tends to the regular point $\xi_\mu$ by (i) and Proposition \ref{roots5:prp}.

\subsection{Passage to the limit}
The orthogonality measure for the dual orthogonality relation in Corollary \ref{dual-affine-HL-orthogonality:cor} converges through the rescaling to the orthogonality measure for the orthogonality relation in
Theorem \ref{open-Lieb-Liniger-orthogonality:thm} in the following sense.

\begin{lemma}[Limit of the Orthogonality Measure]\label{weights5:lem}
Let $\Psi^{(m)}:\Lambda^{(n,m)}\to\mathbb{R}$ $(m\in\mathbb{N})$ and $\Psi:\bar{\mathcal{A}}\to\mathbb{R}$ be such that $\lim_{m\to\infty}\Psi^{(m)}(\lambda^{(m)})=\Psi(x)$ for any sequence $\lambda^{(m)}\in\Lambda^{(n,m)}$ with $\lambda^{(m)}/2m\to x\in\bar{\mathcal{A}}$. Then $\Psi$ is continuous on $\bar{\mathcal{A}}$, and
\begin{equation}\label{weights-limit}
\lim_{m\to\infty}(2m)^{-n}\sum_{\lambda\in\Lambda^{(n,m)}}\Psi^{(m)}(\lambda)\,\hat\Delta^{\mathrm{aff}}_\lambda=\sum_{(l,k)\in F_{p,\tilde p}}\tilde{\mathcal{M}}_l\mathcal{M}_k\int_{\mathcal{A}_{l,k}}\Psi\bigl((\tfrac12)^l,\mathring x,0^k\bigr)\,\mathrm{d}\mathring x .
\end{equation}
\end{lemma}

\begin{proof}
Let us split the sum over $\lambda\in\Lambda^{(n,m)}$ according to $l:=\mathrm{m}_m(\lambda)$ and $k:=\mathrm{m}_0(\lambda)$ by putting $\lambda=(m^l,\mathring\lambda,0^k)$. By \eqref{dual-wf-affine} and \eqref{scaling5} one has
\begin{subequations}
\begin{equation}\label{weights5}
\begin{split}
\hat\Delta^{\mathrm{aff}}_\lambda&=\frac{1}{(t_0t_1;t)_k[k]!\,(\tilde t_0\tilde t_1;t)_l[l]!\,\prod_{0<i<m}[\mathrm{m}_i(\lambda)]!},\\
(t_0t_1;t)_k&=\begin{cases}(2m)^{-k}(1+O(1/m))/(k!\,\mathcal{M}_k)&p=2,\\ 1&p\leq 1,\end{cases}
\end{split}
\end{equation}
(for $p\leq 1$ the product $t_0t_1$ vanishes), and likewise for $(\tilde t_0\tilde t_1;t)_l$, while
\begin{equation}\label{tfactorial-as}
[j]! = j! \, \bigl(1+O(1/m)\bigr)\quad \text{and}\quad [j]!\geq 1\ (\text{as}\ t>0).
\end{equation}
\end{subequations}

We first observe that 
\begin{equation*}
B:=\sup_{m\in\mathbb{N}} \sup_{\lambda\in\Lambda^{(n,m)}} |\Psi^{(m)}(\lambda)|<\infty.
\end{equation*}
 Indeed, otherwise there would exist levels $m_1<m_2<\cdots$ and points $\lambda^{(m_j)}\in\Lambda^{(n,m_j)}$ with $|\Psi^{(m_j)}(\lambda^{(m_j)})|\to\infty$ for $j\to\infty$. Passing to a subsequence, we may assume by the compactness of $\bar{\mathcal{A}}$ that $\lambda^{(m_j)}/2m_j\to x\in\bar{\mathcal{A}}$. Completing to a sequence $\lambda^{(m)}\in\Lambda^{(n,m)}$ ($m\in\mathbb{N}$) by putting $\lambda^{(m)}:=\lfloor 2mx\rfloor$ for the remaining values of $m$ (with the floor function taken componentwise),
 we have that $\lambda^{(m)}/2m\to x$, so the hypothesis gives
 \begin{equation*}
  \lim_{j\to\infty}\Psi^{(m_j)}(\lambda^{(m_j)})=\lim_{m\to\infty} \Psi^{(m)}(\lambda^{(m)})=\Psi(x)\in\mathbb{R}, 
  \end{equation*}
 which contradicts the divergence $|\Psi^{(m_j)}(\lambda^{(m_j)})|\to\infty$. By the same completion argument, it follows that $\Psi$ is continuous on $\bar{\mathcal{A}}$: if $x^{(j)}\to x$ in $\bar{\mathcal{A}}$, then the hypothesis applied at $x^{(j)}$ (e.g.\ along $\lfloor 2mx^{(j)}\rfloor$) allows us to pick levels $m_1<m_2<\cdots$ and points $\lambda^{(m_j)}\in\Lambda^{(n,m_j)}$ with $|\lambda^{(m_j)}/2m_j-x^{(j)}|<1/j$ and $|\Psi^{(m_j)}(\lambda^{(m_j)})-\Psi(x^{(j)})|<1/j$. Completing as above to a sequence with $\lambda^{(m)}/2m\to x$ gives
 \begin{equation*}
 \lim_{j\to\infty} \Psi(x^{(j)})= \lim_{j\to\infty} \Psi^{(m_j)}(\lambda^{(m_j)})=\Psi(x).
 \end{equation*}
 
 Next we notice that, within the layer $(l,k)$, the number of points $\mathring\lambda$ equals $\binom{m+n-l-k-2}{n-l-k}$ and the number of those with pairwise distinct parts equals $\binom{m-1}{n-l-k}$. Both quantities are of the form
\begin{equation*}
(2m)^{n-l-k}\,\mathrm{vol}(\mathcal{A}_{l,k})\bigl(1+O(1/m)\bigr),
\end{equation*}
so only $O((2m)^{n-l-k-1})$ points $\mathring\lambda$ have a repeated part. Since $\hat\Delta^{\mathrm{aff}}_\lambda=O((2m)^{k+l})$ uniformly by \eqref{weights5}, \eqref{tfactorial-as}, the latter contribute $O(1/m)$ to the left-hand side of \eqref{weights-limit}. For $\mathring\lambda$ with distinct parts, one finds on the other hand
\begin{equation*}
(2m)^{-n}\hat\Delta^{\mathrm{aff}}_\lambda=(2m)^{-(n-l-k)}\,\tilde{\mathcal{M}}_l\mathcal{M}_k\bigl(1+O(1/m)\bigr)
\end{equation*}
if $p=\tilde p=2$, with $(2m)^{k}\mathcal{M}_k$ replaced by $1/[k]!$ if $p\leq 1$ (and likewise for $l$). Hence the layer $(l,k)$ is $O((2m)^{-k})$ if $p\leq 1$ and $k\geq 1$, resp.\ $O((2m)^{-l})$ if $\tilde p\leq 1$ and $l\geq 1$, in accordance with $(l,k)\notin F_{p,\tilde p}$. 

Finally, let $(l,k)\in F_{p,\tilde p}$, put $d:=n-l-k$, and let $D_m$ denote the set of $\mathring\lambda\in\mathbb{Z}^d$ with $m>\mathring\lambda_1>\cdots>\mathring\lambda_d>0$. For $\mathring\lambda\in D_m$ the half-open cube
\begin{equation*}
Q_{\mathring\lambda}:=\{\mathring x\in\mathbb{R}^d\mid\lfloor 2m\mathring x\rfloor=\mathring\lambda\}
\end{equation*}
 has volume $(2m)^{-d}$ and lies in $\mathcal{A}_{l,k}$ (via $\mathring x\mapsto((\tfrac12)^l,\mathring x,0^k)$), and these cubes are pairwise disjoint. Hence, with the step function $\Psi_m:\mathcal{A}_{l,k}\to\mathbb{R}$ defined for $x=\bigl((\tfrac12)^l,\mathring x,0^k\bigr)\in\mathcal{A}_{l,k}$ by
\begin{equation*}
\Psi_m(x):=\begin{cases}\Psi^{(m)}\bigl((m^l,\lfloor 2m\mathring x\rfloor,0^k)\bigr)&\text{if}\ \lfloor 2m\mathring x\rfloor\in D_m,\\ 0&\text{otherwise}, \end{cases}
\end{equation*}
the contribution of the $\mathring\lambda$ with distinct parts to the layer $(l,k)$ reads (recall that $\hat\Delta^{\mathrm{aff}}_\lambda$ depends only on $(l,k)$ for such $\mathring\lambda$):
\begin{equation*}
(2m)^{-n}\sum_{\mathring\lambda\in D_m}\Psi^{(m)}(\lambda)\,\hat\Delta^{\mathrm{aff}}_\lambda=\tilde{\mathcal{M}}_l\mathcal{M}_k\bigl(1+O(1/m)\bigr)\int_{\mathcal{A}_{l,k}}\Psi_m(x)\,\mathrm{d}\mathring x .
\end{equation*}
For fixed $x\in\mathcal{A}_{l,k}$ one has $\lfloor 2m\mathring x\rfloor\in D_m$ for $m$ large, and $\lambda^{(m)}:=(m^l,\lfloor 2m\mathring x\rfloor,0^k)$ (which lies in $\Lambda^{(n,m)}$ for all $m$) satisfies $\lambda^{(m)}/2m\to x$, so $\Psi_m(x)\to\Psi(x)$ by hypothesis. Since moreover $|\Psi_m|\leq B$ on the bounded set $\mathcal{A}_{l,k}$, dominated convergence yields the limit $\tilde{\mathcal{M}}_l\mathcal{M}_k\int_{\mathcal{A}_{l,k}}\Psi(x)\,\mathrm{d}\mathring x$. For $d=0$ the integral is to be read as the evaluation at the vertex $\bigl((\tfrac12)^l,0^k\bigr)$, and the argument reduces to the hypothesis applied to the constant sequence $\lambda^{(m)}=(m^l,0^k)$. Summation over all layers $(l,k)\in F_{p,\tilde{p}}$ entails \eqref{weights-limit}.
\end{proof}

\begin{proof}[Proof of Theorem \ref{open-Lieb-Liniger-orthogonality:thm}]
Let us multiply both sides of the dual orthogonality relation \eqref{dual-orthogonality-affine} by $N_m^{2n}(2m)^{-n}$. On the left-hand side, we apply Lemma \ref{weights5:lem} with
\begin{equation*}
\Psi^{(m)}(\lambda):=N_m^nR_\lambda(e^{\mathrm{i}\xi^{(m)}_\mu})\,N_m^nR_\lambda(e^{\mathrm{i}\xi^{(m)}_\nu})\quad\text{and}\quad \Psi(x):=\psi(\xi_\mu,x)\psi(\xi_\nu,x).
\end{equation*}
Notice that the hypothesis of the lemma is met by Lemma \ref{limit5:lem}(iii) with $\eta^{(m)}=2m\,\xi^{(m)}_\mu$ and $\eta^{(m)}=2m\,\xi^{(m)}_\nu$ (cf.\ the paragraph following Lemma \ref{limit5:lem}). For $m\to\infty$ this produces the left-hand side of \eqref{unified}. On the right-hand side, one computes in turn
\begin{align*}
\lim_{m\to\infty} N_m^{2n}(2m)^{-n}\frac{\det H(\xi^{(m)}_\mu)}{\Delta(e^{\mathrm{i}\xi^{(m)}_\mu})}& =\lim_{m\to\infty} \bigl|N_m^nC(e^{\mathrm{i}\xi^{(m)}_\mu})\bigr|^2\,\frac{\det H(\xi^{(m)}_\mu)}{(2m)^{n}}\\
&= |C^{(\infty)}(\xi_\mu)|^2\det H^{(\infty)}(\xi_\mu),
\end{align*}
where the first equality uses $1/\Delta(z)=|C(z)|^2$ on the torus and the second hinges on Lemma \ref{limit5:lem}(i),(ii). Since $|C^{(\infty)}(\xi)|^2=C^{(\infty)}(\xi)C^{(\infty)}(-\xi)$ for real $\xi$, this recovers the right-hand side of \eqref{unified}.
\end{proof}

Corollaries \ref{robin:cor} and \ref{one:cor} are the special cases of Theorem \ref{open-Lieb-Liniger-orthogonality:thm} with $p,\tilde p\leq 1$ (where $F_{p,\tilde p}=\{(0,0)\}$) and with $(p,\tilde p)=(2,\tilde p)$, $\tilde p\leq 1$ (where $F_{p,\tilde p}=\{(0,k)\mid 0\leq k\leq n\}$), respectively. The Robin and Dirichlet conditions in these corollaries are those of Proposition \ref{bc5:prp}.

\section{Self-adjointness and completeness}\label{sec6}
\subsection{Self-adjoint extension and completeness}\label{sa:sec}
Let us write $-\nabla_g^2$ for the Laplacian $-\nabla^2$ acting on the linear span of the Bethe-Ansatz eigenfunctions $\psi(\xi_\mu,\cdot)$, $\mu\in\Lambda^{(n)}$, viewed as an operator in $\mathcal{H}$ \eqref{H5}, \eqref{dm}; the boundary conditions of Proposition \ref{bc5:prp} are thus built into its domain. In this section we show firstly that the Bethe-Ansatz eigenfunctions from Theorem \ref{open-Lieb-Liniger-orthogonality:thm} are eigenfunctions of a nonnegative self-adjoint operator $A$ in $\mathcal{H}$, associated with a quadratic form built from the Laplacians on the faces $\mathcal{A}_{l,k}$, $(l,k)\in F_{p,\tilde p}$, and secondly that these eigenfunctions are complete in the sense that they constitute an orthogonal basis for $\mathcal{H}$. As a consequence, $-\nabla_g^2$ is essentially self-adjoint in $\mathcal{H}$, with closure $A$.

For $(l,k)\in F_{p,\tilde p}$ the free coordinates $\mathring x$ of the face $\mathcal{A}_{l,k}$ \eqref{face-Alk} in $\bar{\mathcal{A}}$ are
\begin{equation*}
x_j,\quad j\in J_{l,k}:=\{l+1,\ldots ,n-k\}, 
\end{equation*}
i.e.\ $\mathring x=x_{J_{l,k}}$ (cf.\ Section \ref{graded:sec}), while the coordinates pinned at the upper and lower walls are $x_{\tilde I^{(l)}}$ and $x_{I^{(k)}}$ with $\tilde I^{(l)}:=\{1,\ldots ,l\}$ and $I^{(k)}:=\{n-k+1,\ldots ,n\}$. Its boundary consists of: the \emph{diagonal walls}
\begin{equation*}
\mathcal{W}^{(j)}_{l,k}:=\{x\in\bar{\mathcal{A}}_{l,k}\mid x_j=x_{j+1}\}\quad\text{with}\ j,j+1\in J_{l,k}, 
\end{equation*}
on which we use the Lebesgue measure $\mathrm{d}\mathring x$ in the free coordinates $x_i$, $i\in J_{l,k}\setminus\{j+1\}$; the \emph{lower wall} $\{x\in\bar{\mathcal{A}}_{l,k}\mid x_{n-k}=0\}=\bar{\mathcal{A}}_{l,k+1}$ (cf.\ \eqref{face-Alk}); and the \emph{upper wall} $\{x\in\bar{\mathcal{A}}_{l,k}\mid x_{l+1}=\frac12\}=\bar{\mathcal{A}}_{l+1,k}$. If $p=1$ (respectively $\tilde p=1$) we may and will assume that $S=\{0\}$ (respectively $\tilde S=\{0\}$), so that the single coupling parameter at the wall is $g_0$ (respectively $\tilde g_0$).

Let $\mathcal{D}(\mathfrak{q})$ denote the space of functions $\varphi\in\mathcal{H}$ \eqref{H5}, \eqref{dm} whose restrictions
\begin{equation}\label{face-restriction}
\varphi_{l,k}:=\varphi|_{\mathcal{A}_{l,k}}
\end{equation}
lie in $H^1(\mathcal{A}_{l,k})$ for all $(l,k)\in F_{p,\tilde p}$ and which are compatible in the sense that $\varphi_{l,k+1}$ coincides with the trace of $\varphi_{l,k}$ on $\mathcal{A}_{l,k+1}$ whenever $(l,k+1)\in F_{p,\tilde p}$, and $\varphi_{l+1,k}$ coincides with the trace of $\varphi_{l,k}$ on $\mathcal{A}_{l+1,k}$ whenever $(l+1,k)\in F_{p,\tilde p}$, and such that the trace of $\varphi_{l,k}$ on the lower (upper) wall vanishes if $p=0$ ($\tilde p=0$). Here $H^1(\mathcal{A}_{l,k})$ denotes the Sobolev space of $f\in L^2(\mathcal{A}_{l,k},\mathrm{d}\mathring x)$ whose weak gradient $\nabla_{\mathring x}f:=(\partial_{x_j}f)_{j\in J_{l,k}}$ in the free coordinates is square integrable, equipped with the norm
\begin{equation}\label{sobolev-norm}
\|f\|^2_{H^1(\mathcal{A}_{l,k})}:=\int_{\mathcal{A}_{l,k}}\bigl(|f|^2+|\nabla_{\mathring x}f|^2\bigr)\,\mathrm{d}\mathring x
\end{equation} (with $H^1(\mathcal{A}_{l,k}):=\mathbb{C}$ if $\mathcal{A}_{l,k}$ is a vertex). Since $\mathcal{A}_{l,k}$ is (in its free coordinates) a Weyl alcove of type $C_d$, with $d=n-l-k\geq 1$, the trace operator $\operatorname{tr}_{l,k}:H^1(\mathcal{A}_{l,k})\to L^2(\partial\mathcal{A}_{l,k},\mathrm{d}S)$ is well defined as the unique continuous extension of the restriction map $f\mapsto f|_{\partial\mathcal{A}_{l,k}}$ from functions that are smooth up to the boundary (cf.\ \cite[Theorem 7]{ems:completeness} and \cite[Theorem 1.5.1.3]{gri:elliptic}), where $\mathrm{d}S$ denotes the surface measure on $\partial\mathcal{A}_{l,k}$; for a wall $\mathcal{W}\subset\partial\mathcal{A}_{l,k}$, the restriction of $\operatorname{tr}_{l,k}f$ to $\mathcal{W}$ is referred to as the trace of $f$ on $\mathcal{W}$. Explicitly, $\mathrm{d}S=\sqrt2\,\mathrm{d}\mathring x$ on the diagonal walls $\mathcal{W}^{(j)}_{l,k}$, while $\mathrm{d}S=\mathrm{d}\mathring x$ on the lower and upper walls $\bar{\mathcal{A}}_{l,k+1}$ and $\bar{\mathcal{A}}_{l+1,k}$.

Let $\mathfrak{q}(\cdot,\cdot)$ be the sesquilinear form on $\mathcal{D}(\mathfrak{q})$ determined by
\begin{multline}\label{form}
\mathfrak{q}(\varphi,\varphi):=\sum_{(l,k)\in F_{p,\tilde p}}\tilde{\mathcal{M}}_l\mathcal{M}_k\Bigl(\int_{\mathcal{A}_{l,k}}\bigl(|\nabla_{\mathring x}\varphi_{l,k}|^2+(c_k+\tilde c_l)\,|\varphi_{l,k}|^2\bigr)\,\mathrm{d}\mathring x\\
+g\sum_{l<j<n-k}\int_{\mathcal{W}^{(j)}_{l,k}}|\operatorname{tr}_{l,k}\varphi_{l,k}|^2\,\mathrm{d}\mathring x
+\delta_{p,1}\,g_0\int_{\mathcal{A}_{l,k+1}}|\operatorname{tr}_{l,k}\varphi_{l,k}|^2\,\mathrm{d}\mathring x\\
+\delta_{\tilde p,1}\,\tilde g_0\int_{\mathcal{A}_{l+1,k}}|\operatorname{tr}_{l,k}\varphi_{l,k}|^2\,\mathrm{d}\mathring x\Bigr),
\end{multline}
where the wall terms are absent when the walls in question are empty. Notice in this connection that (a) the sum over the diagonal walls is empty if $l+k\geq n-1$, while the last two terms are absent if $\mathcal{A}_{l,k}$ is a vertex (i.e.\ $l+k=n$), and (b) in the last two terms the faces
$\mathcal{A}_{l,k+1}$ and $\mathcal{A}_{l+1,k}$ merely indicate the pertinent domains of integration, since these faces do not belong to $F_{p,\tilde p}$ when $p=1$ respectively $\tilde p=1$.
In \eqref{form} the constant $c_k+\tilde c_l$ encodes the potential induced on the face $\mathcal{A}_{l,k}$ by the second-order boundary conditions \eqref{bc5}, \eqref{bc5-affine}, as $k$ of the coordinates are pinned at the wall $x_n=0$ and $l$ of them at the wall $x_1=\frac12$ (cf.\ Proposition \ref{face:prp} below). Explicitly,
\begin{equation}\label{ck}
c_k:=k\,g_0g_1+k(k-1)(g_0+g_1)\,g+\tfrac16k(k-1)(4k-5)\,g^2\qquad(k\in\mathbb{N}_0),
\end{equation}
while $\tilde c_l$ is defined in the same way with $(g_0,g_1)$ replaced by $(\tilde g_0,\tilde g_1)$. Notice that the constants in question only enter when $p=2$ (respectively $\tilde p=2$). The values $c_k$ and $\tilde{c}_l$ are manifestly positive for $k\geq 1$ and $l\geq 1$, respectively (for a complex-conjugate pair since then $g_0g_1,\,g_0+g_1>0$).

\begin{theorem}[Self-Adjointness]\label{selfadjoint:thm}
\begin{subequations}
Let $S,\tilde S\subset\{0,1\}$ and $g,g_s,\tilde g_s>0$ (or, at a wall carrying two parameters, a complex-conjugate pair with positive real part).
\begin{itemize}
\item[(i)] The form $\mathfrak{q}$ \eqref{form} with domain $\mathcal{D}(\mathfrak{q})$ is a densely defined, closed and nonnegative sesquilinear form on $\mathcal{H}$ \eqref{H5}, \eqref{dm}. The associated self-adjoint operator $A\geq 0$ (cf.\ \cite[Theorems VI.2.1 and VI.2.6]{kat:perturbation}) has a compact resolvent.
\item[(ii)] For every $\mu\in\Lambda^{(n)}$, the eigenfunction $\psi(\xi_\mu,\cdot)\in\mathcal{H}$ belongs to the domain of $A$, and $A\psi(\xi_\mu,\cdot)=\langle \xi_\mu,\xi_\mu\rangle\,\psi(\xi_\mu,\cdot)$.
\item[(iii)] For $(l,k)\in F_{p,\tilde p}$, the restrictions $\psi_{l,k}:=\psi(\xi_\mu,\cdot)|_{\mathcal{A}_{l,k}}$ satisfy
\begin{align}\label{face-equations}
&-\nabla^2_{\mathring x}\psi_{l,k}+(c_k+\tilde c_l)\,\psi_{l,k} \nonumber\\
&\quad -r_k (1-\delta_{k,0})\,\partial_\nu \psi_{l,k-1}-\tilde r_l(1-\delta_{l,0})\,\partial_\nu\psi_{l-1,k}=\langle \xi_\mu,\xi_\mu\rangle\,\psi_{l,k}
\end{align}
on $\mathcal{A}_{l,k}$, where the flux terms involve the boundary values on $\mathcal{A}_{l,k}$ of the inward normal derivatives of $\psi_{l,k-1}$ at its lower wall and of $\psi_{l-1,k}$ at its upper wall, i.e.\ $\partial_\nu\psi_{l,k-1}=\partial_{x_{n-k+1}}\psi_{l,k-1}$ and $\partial_\nu\psi_{l-1,k}=-\partial_{x_l}\psi_{l-1,k}$, and the flux coefficients ($k,l\geq 1$) are given by the mass ratios
\begin{equation}\label{mass-recurrence}
\begin{split}
r_k &:=\frac{\mathcal{M}_{k-1}}{\mathcal{M}_k}=k\bigl(g_0+g_1+(k-1)g\bigr),\\ \tilde r_l&:=\frac{\tilde{\mathcal{M}}_{l-1}}{\tilde{\mathcal{M}}_l}=l\bigl(\tilde g_0+\tilde g_1+(l-1)g\bigr).
\end{split}
\end{equation}
For $(l,k)=(0,0)$ this is the eigenvalue equation in the bulk, while for $(l,k)\neq(0,0)$ (which occurs only if $p=2$ or $\tilde p=2$) these are dynamic boundary conditions of Wentzell type.
\end{itemize}
\end{subequations}
\end{theorem}

Theorem \ref{selfadjoint:thm} identifies the masses $\tilde{\mathcal{M}}_l\mathcal{M}_k$ in Theorem \ref{open-Lieb-Liniger-orthogonality:thm} as those for which the boundary value problem with the second-order conditions \eqref{bc5}, \eqref{bc5-affine} becomes self-adjoint: they are determined by the recurrences $\mathcal{M}_{k-1}=r_k\mathcal{M}_k$ and $\tilde{\mathcal{M}}_{l-1}=\tilde r_l\tilde{\mathcal{M}}_l$ \eqref{mass-recurrence}, which make the flux terms in \eqref{face-equations} cancel against the boundary terms arising from integration by parts on the adjacent faces. For $p=2$ or $\tilde p=2$, the equations \eqref{face-equations} thus form a hierarchy of dynamic boundary conditions of Wentzell type on the faces (cf.\ \cite{fav-gol-gol-rom:heat,are-met-pal-rom:laplacian}).

For Robin conditions with equal parameters at both walls, the completeness of the Bethe-Ansatz eigenfunctions in $L^2(\mathcal{A},\mathrm{d}x)$ follows from \cite[Theorem 1]{ems:completeness}, and its extension to unequal Robin parameters was indicated in \cite{die-ems:orthogonality} by means of a monotonicity argument (cf.\ \cite[Section 3]{dor:orthogonality}). The continuum limit of the discrete Parseval identity, combined with Theorem \ref{selfadjoint:thm}, yields completeness for all boundary conditions under consideration.

\begin{theorem}[Spectrum and Completeness]\label{completeness:thm}
For all $S,\tilde S\subset\{0,1\}$ and $g,g_s,\tilde g_s>0$ (or complex-conjugate pairs with positive real part at walls carrying two parameters), the following equivalent statements are valid.
\begin{itemize}
\item[(i)] The eigenfunctions $\psi(\xi_\mu,\cdot)$, $\mu\in\Lambda^{(n)}$, form an orthogonal basis of $\mathcal{H}=L^2(\bar{\mathcal{A}},\mathrm{d}m)$ \eqref{H5}, \eqref{dm}. In particular, for $p,\tilde p\leq 1$ they form an orthogonal basis of $L^2(\mathcal{A},\mathrm{d}x)$.
\item[(ii)] The spectrum of the self-adjoint operator $A$ in Theorem \ref{selfadjoint:thm} consists of the eigenvalues $\langle \xi_\mu,\xi_\mu\rangle$, $\mu\in\Lambda^{(n)}$, the multiplicity of an eigenvalue $E$ being the number of $\mu\in\Lambda^{(n)}$ with $\langle \xi_\mu,\xi_\mu\rangle=E$.
\item[(iii)] The Laplacian $-\nabla_g^2$ is essentially self-adjoint in $\mathcal{H}$, and its closure is $A$.
\end{itemize}
\end{theorem}

\begin{remark}\label{fourier:rem}
By Theorems \ref{open-Lieb-Liniger-orthogonality:thm} and \ref{completeness:thm} the map $f\mapsto\hat f$ with $\hat f(\mu):=\langle f,\psi(\xi_\mu,\cdot)\rangle_{\mathcal{H}}$ is a unitary isomorphism from $\mathcal{H}$ onto $\ell^2\bigl(\Lambda^{(n)},\Delta^{(\infty)}(\xi_\mu)\bigr)$, where
\begin{equation*}
\Delta^{(\infty)}(\xi):=\frac{1}{C^{(\infty)}(\xi)C^{(\infty)}(-\xi)\det H^{(\infty)}(\xi)}
\end{equation*}
(so $\Delta^{(\infty)}(\xi_\mu)=\|\psi(\xi_\mu,\cdot)\|_{\mathcal{H}}^{-2}$ by \eqref{unified}). The inverse is given by
\begin{equation*}
f=\sum_{\mu\in\Lambda^{(n)}}\hat f(\mu)\,\psi(\xi_\mu,\cdot)\,\Delta^{(\infty)}(\xi_\mu),
\end{equation*}
and the map diagonalizes $A$:
\begin{subequations}
\begin{equation}\label{fourier-diag}
\widehat{Af}(\mu)=\langle\xi_\mu,\xi_\mu\rangle\,\hat f(\mu)
\end{equation}
for $f$ in the domain of $A$, which is given by
\begin{equation}\label{fourier-domain}
\Bigl\{f\in\mathcal{H}\Bigm|\sum_{\mu\in\Lambda^{(n)}}\langle\xi_\mu,\xi_\mu\rangle^2\,|\hat f(\mu)|^2\,\Delta^{(\infty)}(\xi_\mu)<\infty\Bigr\} .
\end{equation}
\end{subequations}
\end{remark}

The remainder of this section details the proofs of Theorem \ref{selfadjoint:thm} (cf.\ Section \ref{sa-proof:sec}) and
Theorem \ref{completeness:thm} (cf.\ Section \ref{completeness-proof:sec}). Specifically, Section \ref{factorizations:sec} formulates a block factorization and a reflection symmetry obeyed by the wave function. The first separates the coordinates pinned at a wall from the others, and the second relates the two walls by reflection. In Section \ref{face-equations:sec} the value and the normal derivative of the wave function at the corner where coordinates are pinned at a wall are computed by means of the continuum limit of the hyperoctahedral Hall--Littlewood polynomials. Combined with Section \ref{factorizations:sec}, this yields the face equations \eqref{face-equations}, \eqref{mass-recurrence}, i.e.\ part (iii) of Theorem \ref{selfadjoint:thm}. Section \ref{form:sec} establishes the norm equivalence, closedness and density of the form $\mathfrak{q}$, which yield part (i). Theorem \ref{selfadjoint:thm} then follows in Section \ref{sa-proof:sec} upon integration by parts on the faces, with the mass recurrences \eqref{mass-recurrence} ensuring that the boundary terms match the flux terms. Finally, in Section \ref{completeness-proof:sec} completeness is inferred from the discrete Parseval identity for the hyperoctahedral Hall--Littlewood polynomials through a continuum limit that is controlled by a uniform tail bound.

\subsection{Block factorizations and reflection symmetry}\label{factorizations:sec}
In the remainder of this section we use the notation of Section \ref{sec4}. In particular, the Bethe-Ansatz wave function $\psi(\xi,x)$ \eqref{psi5} is built from the one-variable factor $c^{(\infty)}_\partial$ associated with the wall $x_n=0$ and the pair factor $c^{(\infty)}$, and we write $\tilde\psi(\xi,x)$ for the wave function \eqref{psi5} in which $c^{(\infty)}_\partial$ is replaced by $\tilde c^{(\infty)}_\partial$. For $1\leq k\leq n$ we denote by $C^{(\infty)}_k$ and $\psi_k(\xi,x)=\sum_{w\in W_0^{(k)}}C^{(\infty)}_k(w\xi)e^{\mathrm{i}\langle w\xi,x\rangle}$ ($\xi,x\in\mathbb{R}^k$) the corresponding objects in $k$ variables, where $W_0^{(k)}$ is the hyperoctahedral group of order $2^kk!$.
\begin{lemma}[Block Factorization]\label{block:lem}
Let $1\leq k\leq n$, and write $x=(x_{\tilde I^{(n-k)}},x_{I^{(k)}})$ and $\eta=(\eta_{\tilde I^{(n-k)}},\eta_{I^{(k)}})$ with $x_{\tilde I^{(n-k)}},\eta_{\tilde I^{(n-k)}}\in\mathbb{R}^{n-k}$ and $x_{I^{(k)}},\eta_{I^{(k)}}\in\mathbb{R}^k$. Then for all $\xi\in\mathbb{R}^n_{\mathrm{reg}}$:
\begin{multline}\label{block}
\psi(\xi,x)=\\
\frac{1}{2^kk!}\sum_{\eta\in\Wo\xi}C^{(\infty)}_{n-k}(\eta_{\tilde I^{(n-k)}})\prod_{\substack{j\in\tilde I^{(n-k)}\\ l\in I^{(k)}}}c^{(\infty)}(\eta_j,\eta_l)
\, e^{\mathrm{i}\langle \eta_{\tilde I^{(n-k)}},x_{\tilde I^{(n-k)}}\rangle}\,\psi_k(\eta_{I^{(k)}},x_{I^{(k)}}).
\end{multline}
\end{lemma}
\begin{proof}
For $w^{(k)}\in W_0^{(k)}$ acting on the last $k$ coordinates, one has
\begin{equation*}
C^{(\infty)}(w^{(k)}\eta)=C^{(\infty)}_{n-k}(\eta_{\tilde I^{(n-k)}})\,C^{(\infty)}_k(w^{(k)}\eta_{I^{(k)}})\prod_{\substack{j\in\tilde I^{(n-k)}\\ l\in I^{(k)}}}c^{(\infty)}\bigl(\eta_j,\eta_l\bigr)
\end{equation*}
(where it was used that the third product is invariant with respect to signed permutations of the components of $\eta_{I^{(k)}}$) and
\begin{equation*}
e^{\mathrm{i}\langle w^{(k)}\eta,x\rangle}=e^{\mathrm{i}\langle \eta_{\tilde I^{(n-k)}}, x_{\tilde I^{(n-k)}} \rangle} e^{\mathrm{i}\langle w^{(k)}\eta_{I^{(k)}},x_{I^{(k)}}\rangle} .
\end{equation*}
Substitution in $\psi(\xi,x)=\sum_{\eta\in\Wo\xi}C^{(\infty)}(\eta)e^{\mathrm{i}\langle\eta,x\rangle}$ (cf.\ \eqref{psi5}) and averaging over $w^{(k)}\in W_0^{(k)}$
yields \eqref{block} (where the normalization factor $1/(2^kk!)$ stems from the averaging as $w^{(k)}$ permutes $\Wo\xi$).
\end{proof}

\begin{lemma}[Reflection Symmetry]\label{reflection:lem}
Let $\mu\in\Lambda^{(n)}$, let $w_*\in\Wo$ be given by $w_*x:=(-x_n,\ldots ,-x_1)$, and let $x^*:=w_*x+\bigl((\tfrac12)^n\bigr)=(\frac12-x_n,\ldots ,\frac12-x_1)$. Then
\begin{subequations}
\begin{equation}\label{reflection}
\psi(\xi_\mu,x)=\textup{\textsc{k}}_\mu\,\tilde\psi(\xi_\mu,x^*)\qquad(x\in\mathbb{R}^n),
\end{equation}
with
\begin{equation}\label{kappa}
\textup{\textsc{k}}_\mu=(-1)^{\mu_1+\cdots+\mu_n}\prod_{1\leq j\leq n}\Biggl(\frac{\prod_{s\in S}(\xi_{\mu,j}^2+g_s^2)}{\prod_{s\in\tilde S}(\xi_{\mu,j}^2+\tilde g_s^2)}\Biggr)^{1/2}.
\end{equation}
\end{subequations}
\end{lemma}
\begin{proof}
Since $\langle \eta,x^*\rangle=\frac12\sum_j\eta_j+\langle w_*\eta,x\rangle$ and $w_*$ is an involution permuting $\Wo\xi$, replacing $\eta$ by $w_*\eta$ in the sum over $\eta\in\Wo\xi$ defining $\tilde\psi(\xi,x^*)$ gives
\begin{equation*}
\tilde\psi(\xi,x^*)=\sum_{\eta\in\Wo\xi}\tilde C^{(\infty)}(w_*\eta)\,e^{-\frac{\mathrm{i}}{2}\sum_j\eta_j}\,e^{\mathrm{i}\langle \eta,x\rangle}
\end{equation*}
(where $\tilde C^{(\infty)}$ denotes the coefficient of $\tilde\psi$). Since $c^{(\infty)}(\eta_j,\eta_l)/c^{(\infty)}(-\eta_l,-\eta_j)=(\eta_j+\eta_l-\mathrm{i}g)/(\eta_j+\eta_l+\mathrm{i}g)$, one has
that
\begin{equation}\label{K-eta}
\textup{\textsc{k}}(\eta):=\frac{C^{(\infty)}(\eta)\,e^{\frac{\mathrm{i}}{2}\sum_{j=1}^n\eta_j}}{\tilde C^{(\infty)}(w_*\eta)}=\prod_{1\leq j\leq n}\frac{c^{(\infty)}_\partial(\eta_j)\,e^{\frac{\mathrm{i}}{2}\eta_j}}{\tilde c^{(\infty)}_\partial(-\eta_j)}\prod_{1\leq j<l\leq n}\frac{\eta_j+\eta_l-\mathrm{i}g}{\eta_j+\eta_l+\mathrm{i}g},
\end{equation}
which is invariant under permutations of the components of $\eta$. Moreover, for a sign flip of one of the components one computes:
\begin{align}
&\frac{\textup{\textsc{k}}(\eta_1,\ldots,\eta_{j-1},-\eta_j,\eta_{j+1},\ldots,\eta_n)}{\textup{\textsc{k}}(\eta_1,\ldots,\eta_{j-1},\eta_j,\eta_{j+1},\ldots,\eta_n)}=\nonumber \\
&e^{-\mathrm{i}\eta_j}\,\frac{c^{(\infty)}_\partial(-\eta_j)\,\tilde c^{(\infty)}_\partial(-\eta_j)}{c^{(\infty)}_\partial(\eta_j)\,\tilde c^{(\infty)}_\partial(\eta_j)}\prod_{\substack{1\leq l\leq n\\ l\neq j}}\frac{(\eta_l-\eta_j-\mathrm{i}g)(\eta_l+\eta_j+\mathrm{i}g)}{(\eta_l-\eta_j+\mathrm{i}g)(\eta_l+\eta_j-\mathrm{i}g)} \label{K-quotient} \\
&=\exp\Bigl(-\mathrm{i}\eta_j-\mathrm{i}v^{(\infty)}_\partial(\eta_j)-\mathrm{i}\sum_{\substack{1\leq l\leq n\\ l\neq j}}\bigl(v^{(\infty)}_g(\eta_j+\eta_l)+v^{(\infty)}_g(\eta_j-\eta_l)\bigr)\Bigr) .\nonumber
\end{align}
For $\eta\in\Wo\xi_\mu$ the components of $\eta$ are a signed permutation of those of $\xi_\mu$, so in particular $\eta_j=\pm \xi_{\mu,k}$ for some $k$.
The Bethe equations \eqref{bethe5} then guarantee that the right-hand side of \eqref{K-quotient} equals $e^{\mp 2\pi\mathrm{i}(\rho_k+\mu_k)}=1$, whence
$\textup{\textsc{k}}(\eta)$ is constant on $\Wo\xi_\mu$ and \eqref{reflection} follows with $\textup{\textsc{k}}_\mu:=\textup{\textsc{k}}(\xi_\mu)$.

To compute the value of $\textup{\textsc{k}}_\mu$, we express $\textup{\textsc{k}}(\eta)^2$ in terms of the product on the right-hand side of \eqref{K-eta} and use that at $\eta=\xi_\mu$ the quotient \eqref{K-quotient} is equal to $1$ (which permits clearing the factors $e^{\mathrm{i}\eta_j}$ from the product). Subsequent cancellation of the common factors in the numerator and denominator then entails that at $\eta=\xi_\mu$
\begin{equation*}
\textup{\textsc{k}}(\eta)^2=\prod_{1\leq j\leq n} \frac{c^{(\infty)}_\partial(\eta_j)\,c^{(\infty)}_\partial(-\eta_j)}{\tilde{c}^{(\infty)}_\partial(\eta_j)\,\tilde{c}^{(\infty)}_\partial(-\eta_j)},
\end{equation*}
which verifies \eqref{kappa} up to the sign, because $c^{(\infty)}_\partial(\theta)\,c^{(\infty)}_\partial(-\theta)=\theta^{-2}\prod_{s\in S}(\theta^2+g_s^2)$ (and similarly for $\tilde c^{(\infty)}_\partial$). In particular, $\textup{\textsc{k}}_\mu$ is real and nonzero. To determine its sign, we exploit that for fixed $\mu$ the value $\textup{\textsc{k}}(\eta)$ \eqref{K-eta} at $\eta=\xi_\mu$ depends continuously on the parameters, whose domain is connected, so the sign is constant. Upon picking all parameters positive and letting $g$ and $g_s$, $\tilde g_s$ tend to $+\infty$, we see that at $\eta=\xi_\mu$: $\eta_j\to 2\pi(\rho_j+\mu_j)$ by \eqref{bethe5}, so $e^{\frac{\mathrm{i}}{2}\eta_j}$ tends to $(-1)^{\rho_j+\mu_j}$, each factor $(\eta_j+\eta_l-\mathrm{i}g)/(\eta_j+\eta_l+\mathrm{i}g)$ tends to $-1$, while the sign-preserving renormalization
$c^{(\infty)}_\partial(\eta_j)\prod_{s\in\tilde{S}} \tilde{g}_s /\bigl(\tilde c^{(\infty)}_\partial(-\eta_j)\prod_{s\in S} g_s\bigr)$ of the boundary factor tends to $-1$.
By combining the signs stemming from all factors of \eqref{K-eta}, it thus follows that the sign of $\textup{\textsc{k}}_\mu$ must be equal to $(-1)^{n+\sum_{1\leq j\leq n} (\rho_j+\mu_j)+n(n-1)/2}=(-1)^{\mu_1+\cdots+\mu_n}$ (as $\rho_j=n+1-j$).
\end{proof}

\subsection{Eigenvalue equations on the faces}\label{face-equations:sec}
We first establish identities for the value and the normal derivative of $\psi_k$ at the vertex $x=0$ (Proposition \ref{vertex:prp}), from which the face equations \eqref{face-equations} then follow (Proposition \ref{face:prp}).

\begin{proposition}[Vertex Identities]\label{vertex:prp}
Let $p=2$ and $1\leq k\leq n$. For all $\xi\in\mathbb{R}_{\text{reg}}^k$:
\begin{equation}\label{vertex}
\psi_k(\xi,0)=2^k/\mathcal{M}_k\quad\text{and}\quad
r_k\,\partial_{x_1}\psi_k(\xi,x)\big|_{x=0}=\bigl(c_k-\langle\xi,\xi\rangle\bigr)\,\psi_k(\xi,0),
\end{equation}
with $c_k$ and $r_k$ taken from \eqref{ck} and \eqref{mass-recurrence}, respectively.
\end{proposition}
\begin{proof}
Put
\begin{gather*}
\Sigma_0(\xi):=\sum_{\eta\in W_0^{(k)}\xi}C^{(\infty)}_k(\eta)=\psi_k(\xi,0),\\ \Sigma_1(\xi):=\sum_{\eta\in W_0^{(k)}\xi}C^{(\infty)}_k(\eta)\,\mathrm{i}\eta_1=\partial_{x_1}\psi_k(\xi,x)\big|_{x=0}.
\end{gather*}

\emph{Computation of $\Sigma_0$ and the leading term of $\Sigma_1(\xi)$.} Consider the hyperoctahedral Hall--Littlewood polynomials $R_\lambda(z)$ of Section \ref{sec2} in $k$ variables, at the parameter values \eqref{scaling5} with $p=2$, and put $z=e^{\mathrm{i}\xi/2m}$. By Lemma \ref{limit5:lem}(ii), $N_m^kC(wz)\to C^{(\infty)}_k(w\xi)$ for $w\in W_0^{(k)}$, where $N_m=2(2m)$. Since $R_0=1/\hat\Delta_0=(t_0t_1;t)_k[k]!$ (cf.\ Remark \ref{normalization:rem}) and $(t_0t_1;t)_k=(2m)^{-k}(1+O(1/m))/(k!\,\mathcal{M}_k)$ (cf.\ \eqref{weights5}), it follows that $\Sigma_0=\lim_{m\to\infty}N_m^kR_0=2^k/\mathcal{M}_k$, which settles the first identity in \eqref{vertex}. Next, $R_{(1,0^{k-1})}=\sum_{w\in W_0^{(k)}}C(wz)\,(wz)_1$ is a $W_0^{(k)}$-invariant Laurent polynomial with a monomial expansion of the form \cite[\S 10]{mac:orthogonal}
\begin{equation*}
R_{(1,0^{k-1})}(z)=a\,m_{(1)}(z)+b\quad\text{with}\quad m_{(1)}(z):=\sum_{1\leq j\leq k}(z_j+z_j^{-1}) ,
\end{equation*}
where the leading coefficient is $a=1/\hat\Delta_{(1,0^{k-1})}=(t_0t_1;t)_{k-1}[k-1]!$ and $b$ denotes the constant term. Since $2m\bigl((wz)_1-1\bigr)\stackrel{m\to\infty}{\longrightarrow}\mathrm{i}(w\xi)_1$, one has
\begin{multline*}
\Sigma_1(\xi)=\lim_{m\to\infty}2m\,N_m^k\bigl(R_{(1,0^{k-1})}(z)-R_0\bigr)\\
=\lim_{m\to\infty}\Bigl(2m\,N_m^k\,a\,\bigl(m_{(1)}(z)-2k\bigr)+2m\,N_m^k\,(2ka+b-R_0)\Bigr).
\end{multline*}
With the aid of the asymptotics $m_{(1)}(z)-2k=-\langle\xi,\xi\rangle/(4m^2)+O(m^{-4})$ and the limit $\lim_{m\to\infty} N_m^k\,a/(2m)= 2^k/\mathcal{M}_{k-1}=\Sigma_0/r_k$, the first term is seen to converge to $-\langle\xi,\xi\rangle \Sigma_0/r_k$. Hence the second (constant) term converges as well, to a limit $\sigma_1$ independent of $\xi$. Both sides of the resulting identity
\begin{equation}\label{Sigma1}
\Sigma_1(\xi)=\sigma_1-\langle\xi,\xi\rangle \Sigma_0/r_k
\end{equation}
are rational in $\xi$, so the equality extends to all complex regular $\xi$.

\emph{Computation of the constant term of $\Sigma_1(\xi)$.} Let $\rho^{(g)}:=(\rho^{(g)}_1,\ldots ,\rho^{(g)}_k)$ with $\rho^{(g)}_j:=g_0+(k-j)g$, so that $-\mathrm{i}\rho^{(g)}$ is regular.
The value of $\sigma_1$ can be readily deduced from the fact that
\begin{equation}\label{vanishing}
C^{(\infty)}_k(\eta)=0\quad\text{for}\quad \eta\in\mathrm{i}W_0^{(k)}\rho^{(g)}\quad\text{with}\quad \eta\neq-\mathrm{i}\rho^{(g)}.
\end{equation}
Indeed, it follows from this vanishing property that $\Sigma_0=C^{(\infty)}_k(-\mathrm{i}\rho^{(g)})$ and that $\Sigma_1(-\mathrm{i}\rho^{(g)})=\rho^{(g)}_1\Sigma_0=\bigl(g_0+(k-1)g\bigr)\Sigma_0$, so by evaluating \eqref{Sigma1} at $\xi=-\mathrm{i}\rho^{(g)}$:
\begin{align*}
\sigma_1&= \Sigma_1(-\mathrm{i}\rho^{(g)})- \langle \rho^{(g)},\rho^{(g)}\rangle \Sigma_0/r_k \\
&=\Sigma_0\Bigl(g_0+(k-1)g-\frac{1}{r_k}\sum_{j=0}^{k-1}(g_0+jg)^2\Bigr)=\frac{\Sigma_0\,c_k}{r_k},
\end{align*}
where the last equality hinges on \eqref{ck} and \eqref{mass-recurrence} upon computing the quadratic sum. Together with \eqref{Sigma1} this settles the second identity in \eqref{vertex}. It remains to verify the vanishing property \eqref{vanishing}. Suppose that $\eta\in\mathrm{i}W_0^{(k)}\rho^{(g)}$ contains a component equal to $\mathrm{i}\rho^{(g)}_j$ for some $j$, and let $j$ be maximal with this property. If $j=k$, then $C^{(\infty)}_k(\eta)$ contains the factor $c^{(\infty)}_\partial(\mathrm{i}\rho^{(g)}_k)=c^{(\infty)}_\partial(\mathrm{i}g_0)=0$. If $j<k$, then $\eta$ also contains the component $-\mathrm{i}\rho^{(g)}_{j+1}$, so $C^{(\infty)}_k(\eta)$ includes a factor
$c^{(\infty)}(\mathrm{i}\rho^{(g)}_{j},-\mathrm{i}\rho^{(g)}_{j+1})=0$ or $c^{(\infty)}(-\mathrm{i}\rho^{(g)}_{j+1},\mathrm{i}\rho^{(g)}_{j})=0$
(as $\rho^{(g)}_j-\rho^{(g)}_{j+1}=g$). Hence, if $C^{(\infty)}_k(\eta)\neq 0$, then $\eta$ must be a permutation of $-\mathrm{i}\rho^{(g)}$. Suppose in this situation that $-\mathrm{i}\rho^{(g)}_{j+1}$ precedes $-\mathrm{i}\rho^{(g)}_j$ in $\eta$ for some $j\in\{1,\ldots,k-1\}$. Then $C^{(\infty)}_k(\eta)$ picks up a zero from the factor $c^{(\infty)}(-\mathrm{i}\rho^{(g)}_{j+1},-\mathrm{i}\rho^{(g)}_{j})$. So $C^{(\infty)}_k(\eta)\neq0$ forces that $\eta=-\mathrm{i}\rho^{(g)}$ within the orbit, which confirms \eqref{vanishing}.
\end{proof}

\begin{proposition}[Face Equations]\label{face:prp}
Let $\mu\in\Lambda^{(n)}$ and $(l,k)\in F_{p,\tilde p}$. Then the restrictions $\psi_{l,k}=\psi(\xi_\mu,\cdot)|_{\mathcal{A}_{l,k}}$ satisfy \eqref{face-equations}, \eqref{mass-recurrence}.
\end{proposition}
\begin{proof}
Let $\psi=\psi(\xi_\mu,\cdot)$, $E=\langle \xi_\mu,\xi_\mu\rangle$, and write $x=(x_{\tilde I^{(l)}},\mathring x,x_{I^{(k)}})$. Then the Laplacian separates in terms of the Laplacians in these blocks of coordinates:
$\nabla^2=\nabla^2_{x_{\tilde I^{(l)}}}+\nabla^2_{\mathring x}+\nabla^2_{x_{I^{(k)}}}$. If $k\geq 1$ (so $p=2$), then we see from Lemma \ref{block:lem} that the function $\psi$ is a linear combination of products of functions of $x_{\tilde I^{(n-k)}}$ with functions $\psi_k(\eta,x_{I^{(k)}})$, and since $-\nabla^2_{x_{I^{(k)}}}\psi_k(\eta,x_{I^{(k)}})=\langle\eta,\eta\rangle\psi_k(\eta,x_{I^{(k)}})$, Proposition \ref{vertex:prp} yields that
\begin{equation*}
r_k\,\partial_{x_{n-k+1}}\psi=c_k\,\psi+\nabla^2_{x_{I^{(k)}}}\psi\qquad\text{at }x_{n-k+1}=\cdots=x_n=0 .
\end{equation*}
If $l\geq 1$ (so $\tilde p=2$), the same argument applied to $\tilde\psi$ in the variables $x^*$, combined with the reflection symmetry in Lemma \ref{reflection:lem}, entails that
\begin{equation*}
-\tilde r_l\,\partial_{x_l}\psi=\tilde c_l\,\psi+\nabla^2_{x_{\tilde I^{(l)}}}\psi\qquad\text{at } x_1=\cdots=x_l=\frac12. 
\end{equation*}
Upon adding these relations on $\mathcal{A}_{l,k}$ and using that $\nabla^2\psi=-E\psi$, one arrives at \eqref{face-equations}, because the restriction to $\mathcal{A}_{l,k}$ of $\partial_{x_{n-k+1}}\psi$ is $\partial_\nu \psi_{l,k-1}$, that of $-\partial_{x_l}\psi$ is $\partial_\nu\psi_{l-1,k}$, while $\nabla^2_{\mathring x}$ commutes with the restriction to $\mathcal{A}_{l,k}$.
\end{proof}

\subsection{Properties of the form \texorpdfstring{$\mathfrak{q}$}{q}}\label{form:sec}
We establish three crucial properties of the form $\mathfrak{q}$ \eqref{form} on which part (i) of Theorem \ref{selfadjoint:thm} rests.

\begin{lemma}[Norm Equivalence]\label{norm-equivalence:lem}
There exist constants $0<C_1\leq C_2$ such that for all $\varphi\in\mathcal{D}(\mathfrak{q})$
\begin{equation*}
C_1\sum_{(l,k)\in F_{p,\tilde p}}\|\varphi_{l,k}\|^2_{H^1(\mathcal{A}_{l,k})}\leq \mathfrak{q}(\varphi,\varphi)+\|\varphi\|^2_{\mathcal{H}}\leq C_2\sum_{(l,k)\in F_{p,\tilde p}}\|\varphi_{l,k}\|^2_{H^1(\mathcal{A}_{l,k})}.
\end{equation*}
\end{lemma}
\begin{proof}
By \eqref{form} and \eqref{H5}, \eqref{dm},
\begin{multline*}
\mathfrak{q}(\varphi,\varphi)+\|\varphi\|^2_{\mathcal{H}}=\sum_{(l,k)\in F_{p,\tilde p}}\tilde{\mathcal{M}}_l\mathcal{M}_k\Bigl(\int_{\mathcal{A}_{l,k}}\bigl(|\nabla_{\mathring x}\varphi_{l,k}|^2+(1+c_k+\tilde c_l)\,|\varphi_{l,k}|^2\bigr)\,\mathrm{d}\mathring x\\
+g\sum_{l<j<n-k}\int_{\mathcal{W}^{(j)}_{l,k}}|\operatorname{tr}_{l,k}\varphi_{l,k}|^2\,\mathrm{d}\mathring x
+\delta_{p,1}\,g_0\int_{\mathcal{A}_{l,k+1}}|\operatorname{tr}_{l,k}\varphi_{l,k}|^2\,\mathrm{d}\mathring x\\
+\delta_{\tilde p,1}\,\tilde g_0\int_{\mathcal{A}_{l+1,k}}|\operatorname{tr}_{l,k}\varphi_{l,k}|^2\,\mathrm{d}\mathring x\Bigr).
\end{multline*}
Since $\tilde{\mathcal{M}}_l\mathcal{M}_k>0$, $c_k+\tilde c_l\geq 0$ and $g,g_0\delta_{p,1},\tilde g_0\delta_{\tilde{p},1}\geq 0$, all terms are nonnegative, and in view of \eqref{sobolev-norm} the lower bound holds with $C_1:=\min_{(l,k)\in F_{p,\tilde p}}\tilde{\mathcal{M}}_l\mathcal{M}_k$. For the upper bound, we use that the wall integrals are bounded by $\int_{\partial\mathcal{A}_{l,k}}|\operatorname{tr}_{l,k}\varphi_{l,k}|^2\,\mathrm{d}S\leq C_{l,k}\|\varphi_{l,k}\|^2_{H^1(\mathcal{A}_{l,k})}$ by the continuity of the trace operator on the simplex $\mathcal{A}_{l,k}$ (as $\mathrm{d}S=\sqrt2\,\mathrm{d}\mathring x$ on the diagonal walls and $\mathrm{d}S=\mathrm{d}\mathring x$ on the lower and upper walls, so that $\mathrm{d}\mathring x\leq \mathrm{d}S$). Since $F_{p,\tilde p}$ is finite, the upper bound thus follows with
\begin{equation*}
C_2:=\max_{(l,k)\in F_{p,\tilde p}}\tilde{\mathcal{M}}_l\mathcal{M}_k\bigl(1+c_k+\tilde c_l+(g+g_0\delta_{p,1}+\tilde g_0\delta_{\tilde p,1})\,C_{l,k}\bigr).
\end{equation*}
\end{proof}

The following two lemmas rest on standard arguments for Wentzell boundary conditions on a single domain (closedness via the continuity of the trace, density via lifting boundary data into a thin collar), cf.\ \cite[proof of Theorem 2.3]{are-met-pal-rom:laplacian} (see also \cite{fav-gol-gol-rom:heat}), which we apply here to our finite system of faces.

\begin{lemma}[Closedness]\label{closedness:lem}
The space $\mathcal{D}(\mathfrak{q})$ is complete with respect to the norm $\bigl(\mathfrak{q}(\varphi,\varphi)+\|\varphi\|^2_{\mathcal{H}}\bigr)^{1/2}$, i.e.\ the form $\mathfrak{q}$ is closed \cite[Theorem VI.1.11]{kat:perturbation}.
\end{lemma}
\begin{proof}
Since the faces $\mathcal{A}_{l,k}$, $(l,k)\in F_{p,\tilde p}$, are pairwise disjoint, the map $\varphi\mapsto(\varphi_{l,k})$ identifies $\mathcal{D}(\mathfrak{q})$ with the subspace of the Hilbert space $\bigoplus_{(l,k)\in F_{p,\tilde p}}H^1(\mathcal{A}_{l,k})$ cut out by the compatibility conditions $\varphi_{l,k+1}=\operatorname{tr}_{l,k}\varphi_{l,k}$ on $\mathcal{A}_{l,k+1}$ and $\varphi_{l+1,k}=\operatorname{tr}_{l,k}\varphi_{l,k}$ on $\mathcal{A}_{l+1,k}$ (whenever the faces in question belong to $F_{p,\tilde p}$), together with the Dirichlet conditions $\operatorname{tr}_{l,k}\varphi_{l,k}=0$ on the lower (upper) wall if $p=0$ ($\tilde p=0$). Each of these conditions requires the vanishing of a linear map from $\bigoplus_{(l,k)\in F_{p,\tilde p}}H^1(\mathcal{A}_{l,k})$ to an $L^2$-space on a face, which is continuous by the continuity of the trace operators $\operatorname{tr}_{l,k}$. Hence $\mathcal{D}(\mathfrak{q})$ corresponds to a closed subspace of $\bigoplus_{(l,k)\in F_{p,\tilde p}}H^1(\mathcal{A}_{l,k})$, which is complete. By Lemma \ref{norm-equivalence:lem}, completeness with respect to the norm of $\bigoplus_{(l,k)\in F_{p,\tilde p}}H^1(\mathcal{A}_{l,k})$ (cf.\ \eqref{sobolev-norm}) is equivalent to completeness with respect to the form norm. 
\end{proof}

\begin{lemma}[Density]\label{density:lem}
The space $\mathcal{D}(\mathfrak{q})$ is dense in $\mathcal{H}$, i.e.\ the form $\mathfrak{q}$ is densely defined.
\end{lemma}
\begin{proof}
Let $f_{l,k}\in C^\infty_c(\mathcal{A}_{l,k})$, $(l,k)\in F_{p,\tilde p}$ (a number if $\mathcal{A}_{l,k}$ is a vertex), extended by zero to a smooth function on the affine span
\begin{equation*}
E_{l,k}:=\{x\in\mathbb{R}^n\mid x_1=\cdots=x_l=\frac12,\ x_{n-k+1}=\cdots=x_n=0\}
\end{equation*}
of $\mathcal{A}_{l,k}$. Let $\pi_{l,k}$ be the orthogonal projection of $\mathbb{R}^n$ onto $E_{l,k}$ (which sets $x_1=\cdots=x_l=\frac12$ and $x_{n-k+1}=\cdots=x_n=0$), fix $\chi\in C^\infty_c(\mathbb{R})$ with $\chi=1$ near $0$, and put
\begin{equation*}
U_\delta(x):=\sum_{(l,k)\in F_{p,\tilde p}}f_{l,k}(\pi_{l,k}x)\,\chi\bigl(|x-\pi_{l,k}x|/\delta\bigr)\qquad(\delta>0).
\end{equation*}
The term labeled by $(l,k)$ equals $f_{l,k}$ on $\mathcal{A}_{l,k}$. It vanishes on the faces $\mathcal{A}_{l',k'}$ with $l'>l$ or $k'>k$, because for $x$ in such a face the point $\pi_{l,k}x$ lies on the relative boundary of $\mathcal{A}_{l,k}$, outside $\operatorname{supp}f_{l,k}$. On the remaining faces $\mathcal{A}_{l',k'}$ ($l'\leq l$, $k'\leq k$, $(l',k')\neq(l,k)$) it is bounded and, for $\delta$ small, supported in a set of measure $O(\delta)$, so that its norm in $L^2(\mathcal{A}_{l',k'})$ is $O(\delta^{1/2})$. Moreover, for $\delta$ small all supports stay away from walls with Dirichlet conditions. Hence the restriction of $U_\delta$ to $\bar{\mathcal{A}}$ belongs to $\mathcal{D}(\mathfrak{q})$ and converges in $\mathcal{H}$, as $\delta\to 0$, to the function on $\bar{\mathcal{A}}$ that equals $f_{l,k}$ on $\mathcal{A}_{l,k}$ for $(l,k)\in F_{p,\tilde p}$. As $C^\infty_c(\mathcal{A}_{l,k})$ is dense in $L^2(\mathcal{A}_{l,k},\tilde{\mathcal{M}}_l\mathcal{M}_k\,\mathrm{d}\mathring x)$, it follows that $\mathcal{D}(\mathfrak{q})$ is dense in $\mathcal{H}$.
\end{proof}

\subsection{Proof of Theorem \ref{selfadjoint:thm}}\label{sa-proof:sec}
(i) The form $\mathfrak{q}$ \eqref{form} is hermitian and nonnegative because $\tilde{\mathcal{M}}_l\mathcal{M}_k>0$, $c_k+\tilde c_l\geq 0$, and $g,g_0\delta_{p,1},\tilde g_0\delta_{\tilde{p},1}\geq 0$. By Lemmas \ref{closedness:lem} and \ref{density:lem}, it is moreover closed and densely defined. Finally, let $\mathcal{B}\subset\mathcal{D}(\mathfrak{q})$ be bounded in the form norm. By Lemma \ref{norm-equivalence:lem}, the restriction $\mathcal{B}_{l,k}:=\{\varphi_{l,k}\mid\varphi\in \mathcal{B}\}$ is then bounded in $H^1(\mathcal{A}_{l,k})$, and therefore relatively compact in $L^2(\mathcal{A}_{l,k})$ by virtue of Rellich's theorem \cite[Theorem 6.3]{ada-fou:sobolev} (for each $(l,k)\in F_{p,\tilde p}$). Since $F_{p,\tilde p}$ is finite, $\mathcal{B}$ is thus relatively compact in $\mathcal{H}$ \eqref{H5}, \eqref{dm}. In other words, the embedding of $\mathcal{D}(\mathfrak{q})$, equipped with the form norm, into $\mathcal{H}$ is a compact operator. Hence the self-adjoint operator $A\geq 0$ associated with $\mathfrak{q}$ has a compact resolvent \cite[Theorem XIII.64, (iv)$\Rightarrow$(i)]{ree-sim:methods-IV}.

(ii), (iii) The function $\psi=\psi(\xi_\mu,\cdot)$ is smooth on $\mathbb{R}^n$, so $\psi\in\mathcal{D}(\mathfrak{q})$ (where the Dirichlet conditions for $p=0$ or $\tilde p=0$ hold by Proposition \ref{bc5:prp}), and the face equations \eqref{face-equations}, \eqref{mass-recurrence} hold by Proposition \ref{face:prp}. For $\varphi\in\mathcal{D}(\mathfrak{q})$, integration by parts on each simplex $\mathcal{A}_{l,k}$ gives
\begin{equation*}
\int_{\mathcal{A}_{l,k}}\nabla_{\mathring x}\psi_{l,k}\cdot\overline{\nabla_{\mathring x}\varphi_{l,k}}\,\mathrm{d}\mathring x=-\int_{\mathcal{A}_{l,k}}(\nabla^2_{\mathring x}\psi_{l,k})\,\overline{\varphi_{l,k}}\,\mathrm{d}\mathring x-\int_{\partial \mathcal{A}_{l,k}}\partial_\nu\psi_{l,k}\,\overline{\operatorname{tr}_{l,k}\varphi_{l,k}}\,\mathrm{d}S ,
\end{equation*}
where $\partial_\nu$ denotes the inward normal derivative. On a diagonal wall $\mathcal{W}^{(j)}_{l,k}$ one has $\partial_\nu \psi_{l,k}\,\mathrm{d}S=(\partial_{x_j}-\partial_{x_{j+1}})\psi_{l,k}\,\mathrm{d}\mathring x=g\,\psi_{l,k}\,\mathrm{d}\mathring x$ by the Robin conditions at the interior walls in Proposition \ref{bc5:prp}, which cancels against the corresponding term of \eqref{form}. The contributions of lower and upper walls carrying a first-order condition cancel in the same way against the terms with $g_0$ and $\tilde g_0$ in \eqref{form} (and they vanish at walls with Dirichlet conditions). The remaining boundary contributions stem from the lower walls $\mathcal{A}_{l,k+1}$ and the upper walls $\mathcal{A}_{l+1,k}$ with $(l,k+1),(l+1,k)\in F_{p,\tilde p}$; by the compatibility conditions $\operatorname{tr}_{l,k}\varphi_{l,k}=\varphi_{l,k+1}$ on $\mathcal{A}_{l,k+1}$ and $\operatorname{tr}_{l,k}\varphi_{l,k}=\varphi_{l+1,k}$ on $\mathcal{A}_{l+1,k}$, they read $-\tilde{\mathcal{M}}_l\mathcal{M}_k\int_{\mathcal{A}_{l,k+1}}\partial_\nu \psi_{l,k}\,\overline{\varphi_{l,k+1}}\,\mathrm{d}\mathring x$ and $-\tilde{\mathcal{M}}_l\mathcal{M}_k\int_{\mathcal{A}_{l+1,k}}\partial_\nu\psi_{l,k}\,\overline{\varphi_{l+1,k}}\,\mathrm{d}\mathring x$, respectively. By the recurrences \eqref{mass-recurrence} these combine into
\begin{multline*}
\mathfrak{q}(\psi,\varphi)=\sum_{(l,k)\in F_{p,\tilde p}}\tilde{\mathcal{M}}_l\mathcal{M}_k\int_{\mathcal{A}_{l,k}}\Bigl(-\nabla^2_{\mathring x}\psi_{l,k}+(c_k+\tilde c_l)\,\psi_{l,k}\\-r_k(1-\delta_{k,0})\,\partial_\nu \psi_{l,k-1}-\tilde r_l(1-\delta_{l,0})\,\partial_\nu\psi_{l-1,k}\Bigr)\overline{\varphi_{l,k}}\,\mathrm{d}\mathring x\\
\qquad\qquad=\langle \xi_\mu,\xi_\mu\rangle\,\langle\psi,\varphi\rangle_{\mathcal{H}},
\end{multline*}
where the last equality hinges on \eqref{face-equations}. The representation theorem for closed forms \cite[Theorem VI.2.1(iii)]{kat:perturbation} now guarantees that $\psi$ belongs to the domain of $A$ and that $A\psi=\langle \xi_\mu,\xi_\mu\rangle\psi$. \qed

\subsection{Proof of Theorem \ref{completeness:thm}}\label{completeness-proof:sec}
The proof hinges on the following Parseval identity, which holds for all $S,\tilde S\subset\{0,1\}$: \emph{for every $f\in C^\infty_c(\mathcal{A})$, viewed as an element of $\mathcal{H}$ that vanishes on the faces of positive codimension, one has that}
\begin{equation}\label{parseval-interior}
\int_{\mathcal{A}}|f(x)|^2\,\mathrm{d}x=\sum_{\mu\in\Lambda^{(n)}}|\hat f(\mu)|^2\,\Delta^{(\infty)}(\xi_\mu),\qquad \hat f(\mu)=\int_{\mathcal{A}}f(x)\,\psi(\xi_\mu,x)\,\mathrm{d}x .
\end{equation}
We first confirm that \eqref{parseval-interior} implies Theorem \ref{completeness:thm}. Let $\mathcal{V}\subset\mathcal{H}$ denote the closed span of the pairwise orthogonal eigenfunctions $\psi(\xi_\mu,\cdot)$, $\mu\in\Lambda^{(n)}$. Since $\Delta^{(\infty)}(\xi_\mu)=\|\psi(\xi_\mu,\cdot)\|_{\mathcal{H}}^{-2}$ by \eqref{unified}, it follows from \eqref{parseval-interior} that the orthogonal projection onto $\mathcal{V}$ is isometric on these $f\in C^\infty_c(\mathcal{A})$, which therefore belong to $\mathcal{V}$. Since $C^\infty_c(\mathcal{A})$ is dense in $L^2(\mathcal{A},\mathrm{d}x)$, it follows that $\mathcal{V}$ contains $L^2(\mathcal{A},\mathrm{d}x)$, viewed as the subspace of functions in $\mathcal{H}$ that vanish on the faces of positive codimension. For $p,\tilde p\leq 1$ this implies part (i) of the theorem, since then $\mathcal{H}=L^2(\mathcal{A},\mathrm{d}x)$. More generally, since the $\psi(\xi_\mu,\cdot)$ are eigenvectors of the self-adjoint operator $A$ (Theorem \ref{selfadjoint:thm}(ii)), we have that the orthogonal complement $\mathcal{V}^\perp$ is invariant under the compact self-adjoint operator $(A+1)^{-1}$: 
\begin{equation*}
\forall\varphi\in \mathcal{V}^\perp:\qquad  \langle(A+1)^{-1}\varphi,\psi(\xi_\mu,\cdot)\rangle_{\mathcal{H}}=(\langle \xi_\mu,\xi_\mu\rangle+1)^{-1}\langle \varphi,\psi(\xi_\mu,\cdot)\rangle_{\mathcal{H}}=0.
\end{equation*}
 If $\mathcal{V}^\perp\neq\{0\}$, the restriction of $(A+1)^{-1}$ to $\mathcal{V}^\perp$ would thus possess an eigenvector $\varphi\neq 0$ with a nonzero eigenvalue, so that $\varphi\in \mathcal{V}^\perp$ belongs to the domain of $A$, and in particular to the form domain $\mathcal{D}(\mathfrak{q})$. But $\varphi\perp L^2(\mathcal{A},\mathrm{d}x)$ means that its restriction $\varphi_{0,0}$ to the bulk $\mathcal{A}$ vanishes, and as all other restrictions $\varphi_{l,k}$ of an element of $\mathcal{D}(\mathfrak{q})$ are obtained from $\varphi_{0,0}$ by successively taking traces (along the chain $(0,0)\to(0,1)\to\cdots\to(0,k)\to(1,k)\to\cdots\to(l,k)$ of faces in $F_{p,\tilde p}$), we arrive at $\varphi=0$, a contradiction. Hence $\mathcal{V}=\mathcal{H}$, which implies (i) for general $(p,\tilde{p})$. 
 
 The equivalence of (i), (ii), and (iii) is elementary. Indeed, (i) and (ii) are equivalent because the $\psi(\xi_\mu,\cdot)$ are pairwise orthogonal eigenvectors of $A$ (Theorem \ref{selfadjoint:thm}(ii)), while the compactness of the resolvent of $A$ guarantees that the Hilbert space $\mathcal{H}$ decomposes as the orthogonal direct sum of the (finite-dimensional) eigenspaces of $A$ \cite[Theorem XIII.64]{ree-sim:methods-IV}. As for (iii), we have $A\psi(\xi_\mu,\cdot)=\langle \xi_\mu,\xi_\mu\rangle\psi(\xi_\mu,\cdot)=-\nabla^2\psi(\xi_\mu,\cdot)$, so that $A$ extends $-\nabla_g^2$. If (i) holds, then the linear span of the $\psi(\xi_\mu,\cdot)$ is a core for $A$, which gives (iii). Conversely, if (iii) holds and $\varphi\in\mathcal{H}$ is orthogonal to all $\psi(\xi_\mu,\cdot)$, then $\varphi$ is orthogonal to the domain of the closure of $-\nabla_g^2$, i.e.\ to the dense domain of $A$, so $\varphi=0$ and (i) follows.

It remains to prove \eqref{parseval-interior}. To this end we will resort to the scaling \eqref{scaling5} and the notation of Section \ref{sec5}. By Theorem \ref{affine-HL-orthogonality:thm} and Corollary \ref{dual-affine-HL-orthogonality:cor}, the real matrix $\bigl[R_\lambda(e^{\mathrm{i}\xi^{(m)}_\mu})\sqrt{\hat\Delta^{\mathrm{aff}}_\lambda\Delta^{\mathrm{aff}}(\xi^{(m)}_\mu)}\,\bigr]_{\lambda,\mu\in\Lambda^{(n,m)}}$ is orthogonal, which entails the discrete Parseval identity
\begin{subequations}\label{parseval-discrete}
\begin{gather}
\sum_{\lambda\in\Lambda^{(n,m)}}|h(\lambda)|^2\,\hat\Delta^{\mathrm{aff}}_\lambda=\sum_{\mu\in\Lambda^{(n,m)}}|\hat h(\mu)|^2\,\Delta^{\mathrm{aff}}(\xi^{(m)}_\mu),\\
\text{with}\quad\hat h(\mu):=\sum_{\lambda\in\Lambda^{(n,m)}}h(\lambda)\,R_\lambda\bigl(e^{\mathrm{i}\xi^{(m)}_\mu}\bigr)\,\hat\Delta^{\mathrm{aff}}_\lambda ,
\end{gather}
\end{subequations}
for all $h:\Lambda^{(n,m)}\to\mathbb{C}$. Let $f\in C^\infty_c(\mathcal{A})$ and $f_m(\lambda):=f(\lambda/2m)$. For $m$ sufficiently large, every $\lambda\in\Lambda^{(n,m)}$ at lattice distance at most one from the support of $f_m$ has pairwise distinct parts in $\{1,\ldots ,m-1\}$, so that $\hat\Delta^{\mathrm{aff}}_\lambda=1$ \eqref{dual-wf-affine}.

\emph{Termwise limits.} For fixed $\mu\in\Lambda^{(n)}$,
\begin{equation*}
\lim_{m\to\infty} (2m)^{-n}\sum_{\lambda \in\Lambda^{(n,m)}} |f_m(\lambda)|^2= \int_{\mathcal{A}}|f|^2\,\mathrm{d}x\quad\text{and}\quad\lim_{m\to\infty} (2m)^{-n}N_m^n\hat f_m(\mu)=\hat f(\mu),
\end{equation*}
by Riemann summation and by Lemma \ref{limit5:lem}(iii) and dominated convergence, respectively, while
\begin{equation*}
\begin{split}
\lim_{m\to\infty} (2m)^{n}N_m^{-2n}\Delta^{\mathrm{aff}}(\xi^{(m)}_\mu)&=\lim_{m\to\infty} \frac{1}{|N_m^nC(e^{\mathrm{i}\xi^{(m)}_\mu})|^2\,(2m)^{-n}\det H(\xi^{(m)}_\mu)}\\
&=\frac{1}{|C^{(\infty)}(\xi_\mu)|^2\det H^{(\infty)}(\xi_\mu)}=\Delta^{(\infty)}(\xi_\mu),
\end{split}
\end{equation*}
by Lemma \ref{limit5:lem}(i),(ii) and the definition of $\Delta^{(\infty)}$ in Remark \ref{fourier:rem} (as $|C^{(\infty)}(\xi)|^2=C^{(\infty)}(\xi)C^{(\infty)}(-\xi)$ for real $\xi$). Hence, after multiplication by $(2m)^{-n}$, each term on the right-hand side of \eqref{parseval-discrete} with $h=f_m$ converges to the corresponding term $|\hat f(\mu)|^2\,\Delta^{(\infty)}(\xi_\mu)$ of \eqref{parseval-interior}.

\emph{A uniform tail bound.} The formulas \eqref{BCHL}, \eqref{C} define $R_\lambda(z)$ for all $\lambda\in\mathbb{Z}^n$, and since $\sum_{1\leq j\leq n}\bigl((wz)^{\lambda+e_j}+(wz)^{\lambda-e_j}\bigr)=(wz)^\lambda\,m_{(1)}(z)$ with $m_{(1)}(z)=\sum_{1\leq j\leq n} (z_j+z_j^{-1})$ for all $w\in\Wo$, one has
\begin{equation*}
\sum_{1\leq j\leq n}\bigl(R_{\lambda+e_j}(z)+R_{\lambda-e_j}(z)\bigr)=m_{(1)}(z)\,R_\lambda(z)\qquad(\lambda\in\mathbb{Z}^n).
\end{equation*}
Let $(\mathcal{L}h)(\lambda):=\sum_{1\leq j\leq n}\bigl(h(\lambda+e_j)+h(\lambda-e_j)\bigr)-2nh(\lambda)$. As noted above, the relevant lattice points have pairwise distinct parts in $\{1,\ldots ,m-1\}$, so a shift of the summation variable yields $\widehat{\mathcal{L}f_m}(\mu)=-\varepsilon(\xi^{(m)}_\mu)\,\hat f_m(\mu)$ with $\varepsilon(\xi):=2n-m_{(1)}(e^{\mathrm{i}\xi})=\sum_{1\leq j\leq n}4\sin^2(\xi_j/2)$. Since $(2m)^2(\mathcal{L}f_m)(\lambda)=(\nabla^2 f)(\lambda/2m)+O(m^{-2})$, where by Taylor's theorem the error term is bounded uniformly in $\lambda$ in terms of the fourth derivatives of $f$, we see from \eqref{parseval-discrete} that
\begin{align*}
&(2m)^{-n}\sum_{\mu\in\Lambda^{(n,m)}}\bigl((2m)^2\varepsilon(\xi^{(m)}_\mu)\bigr)^2\,|\hat f_m(\mu)|^2\,\Delta^{\mathrm{aff}}(\xi^{(m)}_\mu)\\
&= (2m)^{-n}\sum_{\lambda\in\Lambda^{(n,m)}}\bigl| (2m)^2 (\mathcal{L}f_m)(\lambda) \bigr|^2\, \hat\Delta^{\mathrm{aff}}_\lambda \\
&=
(2m)^{-n}\sum_{\lambda\in\Lambda^{(n,m)}}\bigl| (\nabla^2 f)(\lambda/2m)+O(m^{-2}) \bigr|^2 \leq M_f.
\end{align*}
Here $M_f$ depends on the support of $f$ and on bounds for its second and fourth derivatives, but is independent of $m$. To bound $\varepsilon$ from below, recall from Remark \ref{nodes-bounds:rem} that $\xi^{(m)}_\mu\in2\pi\mathcal{A}$, i.e.\ $\pi>\xi^{(m)}_{\mu,1}>\cdots>\xi^{(m)}_{\mu,n}>0$ (as the parameters \eqref{scaling5} lie in the domain \eqref{parameters-all}). Since $v_a$ is odd and increasing with $v_a(\pi)=\pi$ and $v_a(2\pi)=2\pi$, the critical equation \eqref{crit} with $j=1$ immediately implies that $2m\,\xi^{(m)}_{\mu,1}\geq 2\pi(n+\mu_1)-4\pi-3\pi(n-1)=2\pi\mu_1-\pi(n+1)$. With $4\sin^2(\theta/2)\geq 4\theta^2/\pi^2$ for $|\theta|\leq\pi$, it then follows that $(2m)^2\varepsilon(\xi^{(m)}_\mu)\geq 4\mu_1^2$ whenever $\mu_1\geq n+1$. Consequently, for $K\geq n+1$ one has that
\begin{equation}\label{tail-bound}
(2m)^{-n}\sum_{\substack{\mu\in\Lambda^{(n,m)}\\ \mu_1\geq K}}|\hat f_m(\mu)|^2\,\Delta^{\mathrm{aff}}(\xi^{(m)}_\mu)\leq\frac{M_f}{16K^4}\qquad\text{for all }m .
\end{equation}

\emph{Convergence of the Parseval identity.} Applying \eqref{parseval-discrete} to $f_m$, multiplying by $(2m)^{-n}$, and splitting the sum over $\mu$ into the finitely many $\mu$ with $\mu_1<K$ and the tail leads---via the tail bound \eqref{tail-bound} and the termwise limits for $m\to\infty$---to the following estimate:
\begin{equation*}
\Bigl|\int_{\mathcal{A}}|f|^2\,\mathrm{d}x-\sum_{\mu_1<K}|\hat f(\mu)|^2\,\Delta^{(\infty)}(\xi_\mu)\Bigr|\leq M_f/(16K^4). 
\end{equation*}
For $K\to\infty$ this yields \eqref{parseval-interior}. \qed

\bibliographystyle{amsplain}

\end{document}